%% file: google-main.tex
\pdfoutput=1
\PassOptionsToPackage{table}{xcolor}
\documentclass[11pt, a4paper, copyright, google]{google}

\usepackage[authoryear, sort&compress, round]{natbib}
\setcitestyle{citesep={;},aysep={,},yysep={;}}
\input{math_commands.tex}

\usepackage{longtable}
\usepackage{array}
\usepackage{helvet}
\usepackage{makecell}
\usepackage{placeins}
\usepackage{wrapfig}
\usepackage{needspace}
\usepackage{tikz}
\usetikzlibrary{arrows,calc,shapes.geometric}
\input{asset/style}

\newcommand{\lmsysdojo}{\mbox{\textsc{LMSysDojo}}}
\newcommand{\vanilla}{\textsc{Vanilla}}

\newcommand{\wflines}[2]{#2}

\uselogo{}

\title{LMSysDojo: Building Scalable Analytical Agents for Optimizing LLM Serving Systems}

\author[1,3]{Junyan Cheng}
\author[2,3]{Xingqi Cui}
\author[3]{Kaiqiang Xu}
\author[3]{Chun-Liang Li}
\author[3]{Tomas Pfister}
\author[3]{Jinsung Yoon}
\author[3]{Rui Meng}

\affil[1]{Dartmouth College}
\affil[2]{Rice University}
\affil[3]{Google}
\hypersetup{pdftitle={LMSysDojo: Building Scalable Analytical Agents for Optimizing LLM Serving Systems},
  pdfauthor={Junyan Cheng, Xingqi Cui, Kaiqiang Xu, Chun-Liang Li, Tomas Pfister, Jinsung Yoon, Rui Meng}}

\input{sections/abstract}
\renewcommand{\absfont}{\bfseries\boldmath\linespread{1.125}\fontsize{10}{12}\selectfont}

\begin{document}

\maketitle

\input{sections/introduction}
\input{sections/lmsysdojo}
\input{sections/analysis}

\input{sections/rl}
\input{sections/experiments}
\input{sections/related}
\input{sections/conclusion}
\input{sections/statements}

\bibliography{iclr2027_conference}

\appendix
\let\oldsection\section\renewcommand{\section}{\FloatBarrier\Needspace{4\baselineskip}\oldsection}

\input{appendix/guide}
\input{appendix/lmsysdojo}
\input{appendix/experiments}
\input{appendix/agenticrl}
\input{appendix/results}
\input{appendix/qualitative}
\input{appendix/limitations}
\input{appendix/survey}

\end{document}

%% file: math_commands.tex
\usepackage{amsmath,amsfonts,bm}

\def\eqref#1{equation~\ref{#1}}

\def\1{\bm{1}}

\DeclareMathAlphabet{\mathsfit}{\encodingdefault}{\sfdefault}{m}{sl}
\SetMathAlphabet{\mathsfit}{bold}{\encodingdefault}{\sfdefault}{bx}{n}

%% file: asset/style.tex
\usepackage[most]{tcolorbox}
\definecolor{themegray}{HTML}{666666}
\definecolor{themeblue}{HTML}{007FFF}
\definecolor{themebluebg}{HTML}{E6F0FA}
\definecolor{themeshallow}{HTML}{5CA8FF}
\definecolor{themeblack}{HTML}{1E2024}
\definecolor{themedeepgray}{HTML}{52555C}
\definecolor{themelightgray}{HTML}{A8ACB8}
\definecolor{vizblue}{HTML}{2a78d6}
\definecolor{vizorange}{HTML}{eb6834}
\definecolor{vizaqua}{HTML}{1baf7a}
\definecolor{vizviolet}{HTML}{7b4fc9}
\definecolor{vizink}{HTML}{0b0b0b}
\definecolor{vizinkb}{HTML}{52514e}
\definecolor{vizmuted}{HTML}{898781}
\definecolor{vizhair}{HTML}{d9d8d1}
\definecolor{vizpanel}{HTML}{f5f5f2}
\definecolor{tabhead}{HTML}{E6F0FA}
\definecolor{tabgroup}{HTML}{F0F0F0}
\newcommand{\tabhead}{\rowcolor{tabhead}}
\newcommand{\tabgroup}{\rowcolor{tabgroup}}

\tcbset{appx/.style={enhanced, breakable, arc=6pt, boxrule=0pt, left=8pt, right=8pt, top=5pt, bottom=5pt,
  fonttitle=\sffamily\bfseries\scriptsize, coltitle=white, toptitle=2pt, bottomtitle=2pt, before skip=8pt plus 3pt minus 2pt, after skip=8pt plus 3pt minus 2pt}}

\newtcolorbox{inbrief}{enhanced, unbreakable, colback=themebluebg, colframe=themebluebg, boxrule=0pt, arc=6pt,
  left=9pt, right=9pt, top=6pt, bottom=6pt, fontupper=\small,
  before skip=6pt plus 2pt, after skip=10pt plus 3pt minus 2pt}


\newtcolorbox{promptbox}[1]{appx, colback=themegray!8, colframe=themegray!8, colbacktitle=themeshallow,
  title={#1}, fontupper=\small}

\newtcolorbox{codebox}[2][]{appx, colback=themegray!8, colframe=themegray!8, colbacktitle=themegray,
  title={\ttfamily #2}, fontupper=\scriptsize\ttfamily\renewcommand{\_}{\char95\relax}, left=6pt, #1}

\newtcolorbox{notebox}[2][]{appx, colback=themebluebg, colframe=themebluebg, colbacktitle=themeblue,
  title={#2}, fontupper=\small, #1}

\makeatletter
\newcommand{\codelines}{\setlength{\parindent}{0pt}\setlength{\parskip}{0pt}\@vobeyspaces\obeylines}
\makeatother

\newcommand{\pckw}[1]{\textbf{\textcolor{themeblue!80!black}{#1}}}
\newcommand{\pcfn}[1]{\textbf{#1}}
\newcommand{\pccm}[1]{\textcolor{themegray}{\itshape #1}}
\newcommand{\pcstr}[1]{\textcolor{themedeepgray}{#1}}
\newcommand{\pcstop}{\textbf{\textcolor{themedeepgray}{STOP}}}
\newcommand{\pcpass}{\textbf{\textcolor{themeblue}{PASS}}}

\usepackage{soul}

\newtcolorbox{insight}{enhanced, unbreakable, colback=black!4, colframe=black!4, boxrule=0pt, arc=1.5pt,
  borderline west={2pt}{0pt}{vizorange!80!black}, left=8pt, right=8pt, top=3.5pt, bottom=3.5pt,
  before skip=5pt plus 1pt, after skip=5pt plus 1pt, fontupper=\itshape,
  before upper={\textcolor{black!55}{\upshape\scshape\footnotesize insight}\enspace}}

\newcommand{\pcC}[1]{{\setlength{\fboxsep}{1pt}\colorbox{vizblue!14}{\textcolor{vizblue!75!black}{#1}}}}
\newcommand{\pcE}[1]{{\setlength{\fboxsep}{1pt}\colorbox{vizaqua!16}{\textcolor{vizaqua!55!black}{#1}}}}
\newcommand{\pcA}[1]{{\setlength{\fboxsep}{1pt}\colorbox{vizorange!18}{\textcolor{vizorange!75!black}{#1}}}}
\newtcolorbox{pcpanel}[1][]{enhanced, unbreakable, colback=themegray!8, colframe=themegray!8, boxrule=0pt, arc=6pt,
  left=5pt, right=4pt, top=3pt, bottom=3pt, fontupper=\scriptsize\ttfamily\renewcommand{\_}{\char95\relax}, #1}

%% file: sections/abstract.tex
\begin{abstract}
Complex real-world computing systems are hard to optimize because their performance emerges from many
interacting components and depends on the hardware and workloads they serve. We introduce
\lmsysdojo{}, a toolkit that reconstructs sealed, reproducible playgrounds from merged performance pull
requests in vLLM and SGLang: agents optimize live GPU deployments, and each patch is scored against the
human expert's fix on the same setup. On the held-out \lmsysdojo-100 splits, a Claude Code agent using
Opus 5 reaches $57$--$60\%$ of the expert's gain. Since a patch's worth is known only after costly
deployment and measurement, we propose \emph{gap analysis}: an analyzer locates a bottleneck, proposes a
mechanism, and predicts its gain before an implementer builds it. \emph{Parallel gap analysis} samples
many analyses but implements and measures only the best-predicted one; \emph{structured gap analysis}
makes each prediction an executable program over profiles, evidence, and assumptions; \emph{iterative
gap analysis} checks and refines predictions before selection. With ten parallel tracks, iterative gap
analysis reaches $73$--$83\%$ of the expert's gain, and with fifty it reaches $103.8\%$ on the held-out
post-cutoff split. The playgrounds also support \emph{analysis reinforcement learning (RL)}: training
only the analyzer, with the implementer frozen because it barely affects the outcome, raises the share
of rollouts that carry a learning signal from $0\%$ for a whole-solver policy to $67\%$. For the
remaining GPU contention and long, uneven rollouts, we build an elastic, asynchronous infrastructure with
$4.7\times$ the training throughput of a synchronous loop on the same nodes. The trained
Qwen3.5-9B analyzer matches an untrained Qwen3.5-27B. Project~website:~\url{https://lmsysdojo.github.io}.
\end{abstract}

%% file: sections/introduction.tex
\section{Introduction}

\emph{Can LLM agents research and improve real-world complex systems?} A central ambition of AI is
to tackle complex systems, such as economies, organizations, and computing infrastructure, whose
behavior emerges from coupled components in a changing environment, yet most such systems cannot be
replayed to test counterfactual interventions. Software systems are an exception: version control
records every past state and human intervention (each merged pull request), allowing deployments to
be replayed and interventions measured under controlled workloads. Open-source \emph{LLM serving
systems} such as vLLM and SGLang are a timely case: widely deployed in production, they coordinate
model execution, memory management, and request scheduling across accelerators, where small latency
or throughput gains carry large fleet-wide impact. Whereas existing benchmarks ask agents to resolve
bug reports~\citep{jimenez2024swebench} or speed up code under unit
tests~\citep{he2026sweperf,shetty2025gso,sehgal2026formulacode,ma2026swefficiency}, optimizing a
serving system requires finding where a live deployment loses performance on its workload and
hardware, then implementing a mechanism that speeds up end-to-end serving without changing model
outputs. We introduce \lmsysdojo{}, an environment that measures such optimizations against human
experts; \emph{gap analysis}, a framework that turns predictive analysis into a new scaling axis; and
\emph{analysis RL}, which concentrates learning on the more influential analyzer while a frozen
implementer builds its proposals.

\begin{figure}[t]
\centering
\includegraphics[width=\textwidth]{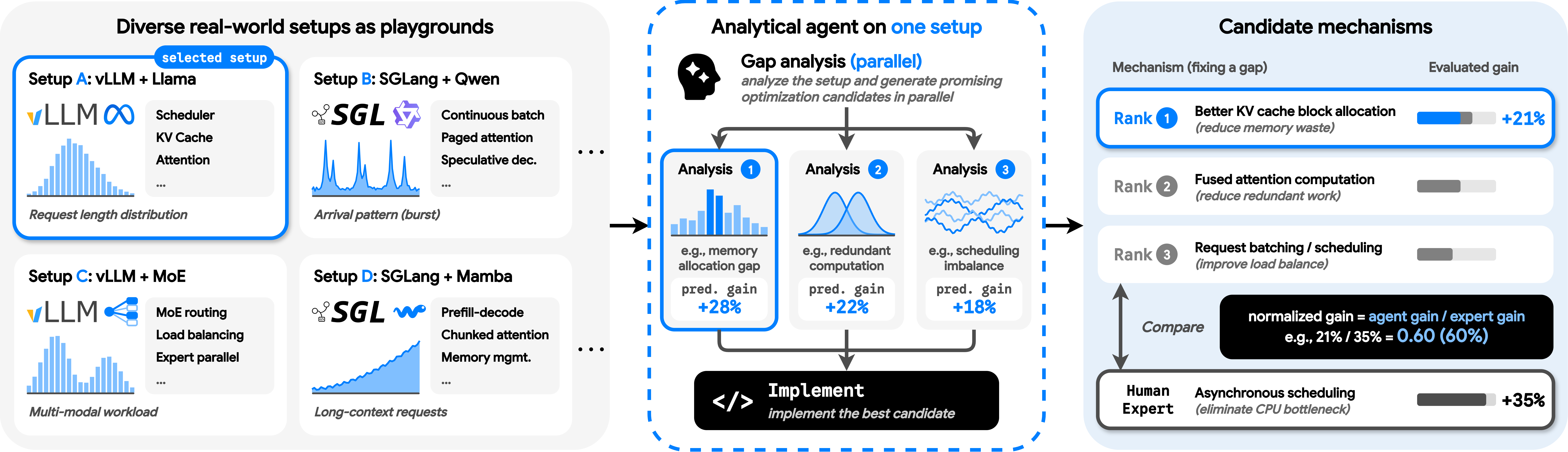}
\caption{\lmsysdojo{} and gap analysis at a glance. \textbf{Left:} Real serving setups rebuilt from
merged vLLM and SGLang pull requests serve as reproducible playgrounds. \textbf{Middle:} Parallel
gap analysis runs multiple independent analyzers; each locates a performance gap, proposes a
mechanism, and predicts its gain, and only the highest-predicted mechanism is implemented.
\textbf{Right:} The implemented patch is scored by its \emph{normalized gain}, its improvement
normalized against the expert's fix on the same setup.}
\label{fig:main}
\end{figure}

\paragraph{\lmsysdojo{}.}
A serving system's performance depends jointly on the engine code, hardware, model, and workload.
Because vLLM and SGLang are already heavily optimized, most arbitrary configurations offer little
headroom; when an optimization attempt yields no speedup, one cannot tell whether the agent failed
or the setup had no headroom. Evaluating optimization agents therefore requires (1) setups with
known headroom, (2) an expert's measured fix on each setup to score against, and (3) diverse setups
to test generalization. \lmsysdojo{} obtains all three from the engines' development history,
scanning all $39{,}411$ merged PRs of vLLM and SGLang to identify $900$ self-contained performance
optimizations. It uses each PR only offline to rebuild the pre-PR deployment into a reproducible
playground driven by GuideLLM~\citep{guidellm2025} on real GPUs. With no internet access and all PR
text, git history, and expert fixes sealed away, the agent receives only the deployment
configuration and a brief scenario theme. Inside the playground, it explores performance gaps,
implements a patch, and is scored by its \emph{normalized gain}, its improvement normalized against
the expert's fix on the same setup ($100\%$ matches the expert; Fig.~\ref{fig:main}). Filtering the
$900$ measured setups for clean measurements and headroom above the $1.075\times$ noise floor yields
the \textbf{\lmsysdojo-100} benchmark: dense, MoE, and vision-language models across all major serving
subsystems (Fig.~\ref{fig:suite-summary}), split into a development set and two held-out sets merged
before and after Opus 5's knowledge cutoff, supplemented by a $100$-item extended held-out suite,
\textbf{\lmsysdojo-Ext100} ($170$ held-out items in total). Because every item carries its merge date, the corpus
supports analogous post-cutoff splits for future models.

\paragraph{Gap analysis.}
Measuring a serving patch is expensive, requiring a full-load benchmark on dedicated GPUs,
so an agent must decide which optimization mechanisms warrant
implementation and measurement. Yet a code diff alone provides neither a quantitative prediction of
its benefit nor an explicit account of the assumptions behind it. Inspired by how systems
researchers justify optimizations, \emph{gap analysis} separates what to build from how to build
it (\S\ref{sec:method}): an \emph{analyzer} identifies a bottleneck, proposes a mechanism, and
predicts its gain; an \emph{implementer} then builds the selected mechanism from that analysis.
Holding the analysis fixed leaves implementation little variance and few degrees of freedom, so
the analysis drives the outcome: re-running only the implementer barely
changes an item's outcome (Fig.~\ref{fig:variance}), and on average a smaller implementer on the same Opus
analyses preserves performance, while a smaller analyzer loses $8$--$12$ points of held-out
E2E normalized gain. The predicted gain makes competing analyses comparable
before implementation, while its supporting evidence and assumptions make the reasoning open to
inspection. We develop three extensions that act on the analysis alone: \emph{parallel gap
analysis} selects the highest-predicted mechanism from multiple independent analyses;
\emph{structured gap analysis} expresses the prediction as an executable program,
\texttt{analyze(C, E, A)}, whose inputs come from profile queries $C$, experimental evidence $E$,
and stated assumptions $A$; and \emph{iterative gap analysis} checks the program's sensitivity and
audits its assumptions, returning the findings to a fresh analyzer when revision is needed. On the
held-out splits of \lmsysdojo-100, structured gap analysis with parallel selection reaches
$71$--$77\%$ of the expert's gain ($+14$--$17$ points over the single agent) and iterative gap
analysis reaches $73$--$83\%$ at $K{=}10$. On the held-out post-cutoff split, scaling Opus 5 to
$K{=}50$ brings all three variants to $99.6$--$103.8\%$ of the expert's gain while still
implementing and measuring only one selected proposal.

\paragraph{Analysis RL.}
\lmsysdojo{}'s reproducible, sealed sandboxes and checked measurements provide the environment and
rewards for training agents. Our role ablations motivate concentrating learning on the analyzer:
implementation has less influence on gains, yet requiring the policy to master code delivery as
well as diagnosis makes learning substantially harder. \emph{Analysis RL} therefore trains only
the analyzer with GRPO~\citep{shao2024deepseekmath}, while a frozen Opus 5
implementer builds its proposals. Rollout probes and measurements still compete with serving and
training for GPUs, and a measured rollout takes a median of $42$ minutes. As demand changes,
elastic GPU allocation shifts nodes among these roles, while asynchronous execution lets rollouts,
measurements, and policy updates proceed independently. Together, they train
$4.7\times$ as many valid groups per hour as a synchronous loop on the same nodes
(\S\ref{sec:rl}). Trained on corpus items disjoint from the benchmark, a \texttt{Qwen3.5-9B}
analyzer improves on the held-out splits of \lmsysdojo-100 at every $K$, from $7.4\%$ to $16.3\%$
of the expert's gain at $K{=}8$, matching an untrained analyzer of the same family three times its size.

\paragraph{Contributions.}
First, we introduce \lmsysdojo{}, a toolkit that turns merged
performance PRs of serving engines into sealed, expert-calibrated playgrounds, and \lmsysdojo-100, a
benchmark supporting temporal post-cutoff evaluation (\S\ref{sec:bench}). Second, we propose
\emph{gap analysis}, an agent framework that separates what to build from how to build it: an
analyzer predicts a fix's gain before an implementer builds it, with parallel, structured, and iterative extensions that select on, expose,
and check that prediction; structured gap analysis is, to our knowledge, the
first formulation of an LLM agent's optimization claim as an executable, source-traced program
(\S\ref{sec:method}).
Third, we build agentic RL on \lmsysdojo{}'s sandboxed execution and checked measurements:
\emph{analysis RL} trains the more influential analyzer while freezing implementation, and elastic
GPU allocation with asynchronous execution handles competing resource demands and long rollouts.
Training lifts a 9B analyzer to match one $3\times$ its size (\S\ref{sec:rl}).
Fourth, we study analysis-time scaling across model sizes and families, controlled ablations,
statistical significance across $170$ held-out items (\lmsysdojo-100 and \lmsysdojo-Ext100), and
execution-cost trade-offs, with theoretical and qualitative analyses of its successes and failures.
Scaling Opus 5 to $K{=}50$ reaches expert-level gains on the held-out post-cutoff split
(\S\ref{sec:exp}).

%% file: sections/lmsysdojo.tex
\section{\lmsysdojo{} Toolkit and Benchmark}
\label{sec:bench}
\label{sec:problem}

\lmsysdojo{} reconstructs reproducible playgrounds from the engines' development history, letting
agents optimize live deployments on real hardware and scoring their patches against human experts
(Fig.~\ref{fig:main}). Unlike static leaderboards that rank engines on fixed
deployments, such as InferenceX~\citep{semianalysis2026inferencex}, \lmsysdojo{} provides an
interactive optimization environment with four properties: (1)~\emph{reference-calibrated
evaluation}: every playground is anchored to a merged optimization PR whose gain we re-measure,
grading each patch against that expert reference on the same hardware;
(2)~\emph{reusable, diverse setups}: scanning all $39{,}411$ merged PRs yields $900$ eligible
measured setups across serving subsystems, each with its setup card, launch configuration, expert
trace, and baseline profiles (Fig.~\ref{fig:suite-summary});
(3)~\emph{unified setup and metrics}: every playground drives the live server with
GuideLLM~\citep{guidellm2025}, an open-source LLM serving load generator that replays configurable
prompt-length and concurrency or request-rate profiles and records five standard metrics:
end-to-end latency (E2E), time to first token (TTFT), inter-token latency (ITL), output tokens per
second, and requests per second; and
(4)~\emph{refreshable, sealed evaluation}: the constructor ingests new upstream PRs timestamped by
merge date for temporal splits while sealing away the expert fix, commit hash, and git history.
Construction and evaluation details are in \S\ref{app:dojo}.

\begin{figure}[t]
\centering
\includegraphics[width=\textwidth]{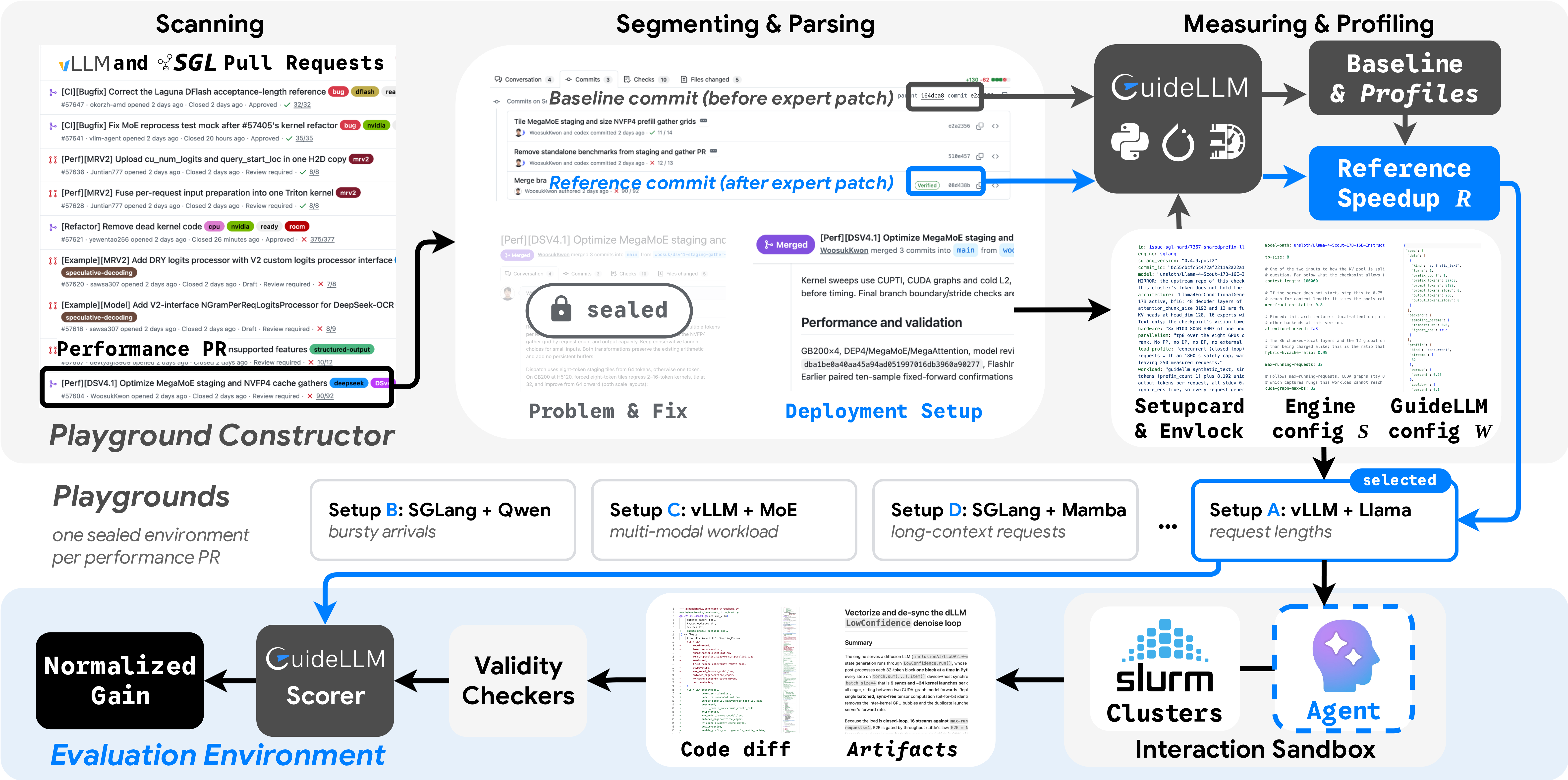}
\caption{The \lmsysdojo{} pipeline. \textbf{Top:} the playground constructor scans the $39{,}411$
merged PRs of vLLM and SGLang, segments each performance PR into baseline and reference commits,
parses only its deployment setup into a setup card (a short description of the model, hardware,
workload, and scenario), an engine configuration, and a GuideLLM workload, then measures the
expert's speedup and profiles the baseline on the target hardware. \textbf{Middle:} each PR becomes a playground; its problem
statement and fix stay sealed. \textbf{Bottom:} the evaluation environment runs the agent in an
interaction sandbox on a Slurm-allocated GPU node, checks its delivery, and scores its normalized gain.}
\label{fig:teaser}
\end{figure}

\paragraph{Normalized gain.}
Each benchmark item specifies three things: the system (the engine's source at a pre-PR commit with
its launch configuration), the workload and hardware setup, and the reference fix (the expert's
merged patch). A patch's speedup is its improvement over the unpatched baseline on the target
metric, with $1\times$ meaning no change. We grade each patch by its increase in speedup above
$1\times$, normalized by the expert's corresponding increase on the same setup,
\[
\text{normalized gain} \;=\; \frac{\text{speedup of the patch} - 1}{\text{speedup of the expert's fix} - 1},
\]
so $0\%$ is no change, $100\%$ matches the expert, and values above $100\%$ beat the expert. A
playground tests whether the agent speeds up the deployment, not whether it replicates the expert's
mechanism: any valid improvement counts, even in different files. The expert's speedup sets the
reference scale rather than a ceiling (item gains are capped at $3\times$ the expert's gain for
stability), and patches touching no expert-modified files still beat the expert in $22$--$27\%$ of
cases. Both speedups are measured against the same sealed baseline, and split
scores aggregate item geometric-mean speedups.

\paragraph{Playground constructor.}
\label{sec:pipeline}
\label{sec:sparse}
Finding deployments with measurable headroom is itself non-trivial: in an open-ended exploration
where agents chose the model, workload, and launch configuration on pinned engine releases, none of
$150$ attempts exceeded the $1.075\times$ noise floor. Without a reference
fix, this null result cannot distinguish agent failure from a lack of headroom. Across the engines'
merged PRs, $2.3\%$ meet our criteria for documented, reconstructable optimizations
(Fig.~\ref{fig:suite-summary}). The constructor turns each eligible PR
into a self-contained \emph{playground item} in two stages (Fig.~\ref{fig:teaser}, top). Offline, agents read the PR thread,
diff, and benchmark report to select candidate PRs (\emph{Scan}), identify baseline and reference
commits (\emph{Segment}), extract a setup card with the deployment configuration and scenario theme
(\emph{Parse}), and check completeness (\emph{Verify}). On target GPUs, \emph{Measure} benchmarks
the baseline and expert reference, and \emph{Profile} records baseline traces with the PyTorch
profiler, \texttt{nsys}, and \texttt{py-spy} so every agent starts from the same reusable evidence.

\paragraph{Evaluation environment.}
\label{sec:eval}
The evaluation environment runs an agent on a dedicated GPU node via Slurm, validates its delivery,
and scores it (Fig.~\ref{fig:teaser}, bottom) in three parts. First, the \emph{interaction sandbox} exposes
the baseline source and environment, a setup card plainly describing the deployment configuration
and traffic (e.g., serving $20$ shared $6{,}000$-token briefs to ten concurrent users on one GPU),
pre-recorded profiles, node GPUs, and a local benchmark script (\texttt{./measure.sh}). Unlike in
issue-resolution benchmarks, the PR is used only offline: all PR text,
commit hashes, git history (repacked into a single-commit checkout), and hints about the bottleneck or fix
are stripped, internet access is disabled, and all tool calls and file reads are audited.
\emph{From the agent's view, it is simply optimizing a standalone serving
deployment.} Edits are confined to Python and Triton against the baseline's compiled extensions
($95$ of $100$ reference fixes are reproducible in Python alone), with a
$1.5$-hour wall-clock budget. Second, the \emph{checker} enforces
workload and output equivalence: static checks reject launch-flag or
environment changes, request-bound runs must match the baseline request count within $5\%$, and
greedy decoding on $100$ fixed prompts must match the first $32$ tokens with top-$5$
log-probabilities within $0.01$. Third, the \emph{scorer} deploys the validated patch once on a
separate single-tenant node under the full benchmark and computes normalized gain. As in standard
code-submission benchmarks, each run submits a \emph{single final patch per item} for official
end-to-end scoring on the target deployment.

\begin{figure}[t]
\centering
\input{asset/tabs/t-dojo-summary}
\caption{The \lmsysdojo{} corpus and the \lmsysdojo-100 benchmark. \textbf{Left:} Target subsystems
and workloads across the $100$ benchmark items. \textbf{Middle:} Model types, bottleneck phases, and
the expert's geometric-mean speedup per metric against the $1.075\times$ noise floor.
\textbf{Right:} Filtering funnel from $39{,}411$ merged PRs to $900$ measured setups and $100$
benchmark items, split sizes, and hardware configurations. The model-type chart uses mutually exclusive
categories (an MoE vision-language model counts as VLM); the table's MoE and VLM shares may overlap.}
\label{fig:suite-summary}\label{tab:suite-summary}
\end{figure}

\paragraph{\lmsysdojo-100 benchmark.}
\label{sec:suite}
We select the $100$-item benchmark from the corpus using two rules: \emph{clean measurement} (at
least $100$ requests under matching load with uncorrupted metrics) and \emph{headroom} (expert E2E
speedup above the $1.075\times$ noise floor). All qualifying post-cutoff items
plus a stratified sample of earlier items form \lmsysdojo-100, with every released item audited by
three systems-performance experts (\S\ref{app:dojo-pipeline}). It spans both engines;
$1$--$8$ GPUs; dense, MoE, and VLM models from
under $4$B to over $40$B parameters; prefill-, decode-, and encoder-bound regimes; and diverse
serving workloads. The expert's E2E speedup has a geometric mean of $1.77\times$ and a median of
$1.43\times$ (Fig.~\ref{fig:suite-summary}). For a temporal check on possible
pre-training exposure, we split the benchmark into $30$ \emph{dev} items and two $35$-item \emph{held-out} splits
merged before and strictly after Opus 5's 2026-05-01 cutoff. To further increase statistical power,
we also construct a $100$-item extended held-out suite, \lmsysdojo-Ext100 ($50$ pre-cutoff and $50$
post-cutoff items disjoint from \lmsysdojo-100, bringing held-out evaluation to $170$ items;
\S\ref{app:dojo-suite}).

%% file: asset/tabs/t-dojo-summary.tex
\ifdefined\dojotablebox\else\newsavebox{\dojotablebox}\fi
\sbox{\dojotablebox}{\renewcommand{\arraystretch}{1.12}\setlength{\tabcolsep}{3.0pt}
\resizebox{0.42\textwidth}{!}{\begin{tabular}{@{}l rrr@{}}
\toprule
\rowcolor{themebluebg} \textbf{Census funnel} & \textbf{vLLM} & \textbf{SGLang} & \textbf{Total} \\
\midrule
Merged PRs scanned & $20{,}969$ & $18{,}442$ & $\mathbf{39{,}411}$ \\
Measured setups & $607$ & $293$ & $\mathbf{900}$ \\
\lmsysdojo-100 suite & $76$ & $24$ & $\mathbf{100}$ \\
\midrule
\rowcolor{themebluebg} \textbf{Suite splits ($N{=}100$)} & \textbf{Dev} & \textbf{Pre} & \textbf{Post} \\
\midrule
Engine (vLLM / SGLang) & $21 / 9$ & $33 / 2$ & $22 / 13$ \\
MoE / VLM share & $43 / 20\%$ & $23 / 17\%$ & $31 / 40\%$ \\
Expert E2E gain (geomean) & $1.81\times$ & $2.25\times$ & $1.37\times$ \\
Expert E2E gain (sd) & $1.7$ & $4.3$ & $0.4$ \\
Expert patch (med.\ files) & $3$ & $4$ & $4$ \\
Expert patch (med.\ LOC) & $144$ & $100$ & $212$ \\
\midrule
\rowcolor{themebluebg} \textbf{Hardware \& load ($N{=}100$)} & \multicolumn{3}{r@{}}{\textbf{Coverage / Share}} \\
\midrule
GPUs ($1 / 2 / 4 / 8\times$\,H100) & \multicolumn{3}{r@{}}{$80 / 4 / 10 / 6\%$} \\
Params ($<$4 / 4--10 / 10--40 / 40B+) & \multicolumn{3}{r@{}}{$16 / 51 / 21 / 12\%$} \\
Prompts (synth.\ / real / image+text) & \multicolumn{3}{r@{}}{$73 / 13 / 14\%$} \\
\bottomrule
\end{tabular}}}
\begin{minipage}[c]{0.56\textwidth}\centering
\includegraphics[width=\linewidth, height=\dimexpr\ht\dojotablebox+\dp\dojotablebox\relax, keepaspectratio]{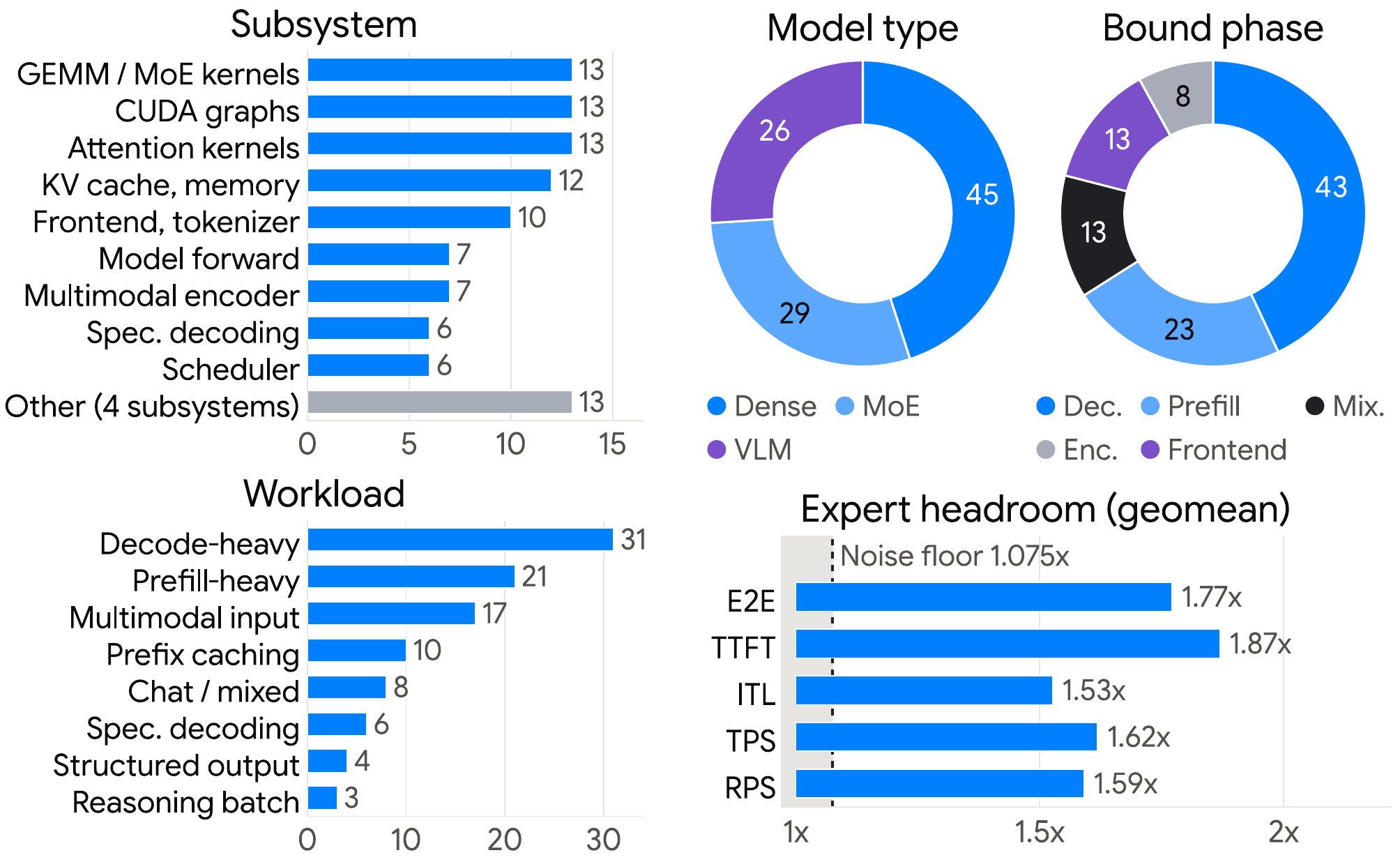}
\end{minipage}
\hfill
\begin{minipage}[c]{0.42\textwidth}\centering
\usebox{\dojotablebox}
\end{minipage}

%% file: sections/analysis.tex
\section{Gap Analysis}
\label{sec:method}

On \lmsysdojo-100, a single Claude Code agent on Opus 5 reaches only $57\%$ and $60\%$ of the
expert's E2E gain on the two held-out splits (Table~\ref{tab:main}). In a single coding session, the
agent entangles bottleneck diagnosis with code implementation, committing early to one hypothesis
without a quantitative way to compare alternative optimization mechanisms or verify whether its
bottleneck premises hold before the single deployed measurement. To design an agent that can
evaluate and refine optimization hypotheses before coding, we examined how systems researchers
justify optimizations in $50$ recent LLM serving papers and how classic performance models support their
reasoning. A \emph{performance gap} is time a deployment spends that a mechanism could remove: work
that need not happen, or a bottleneck stalling while another resource has slack. Its size bounds the
gain, as in Amdahl's law~\citep{amdahl1967validity} and the roofline model~\citep{williams2009roofline},
and makes the analysis checkable. Across papers, the argument follows a consistent structure
(\S\ref{app:survey}):
\begin{tcolorbox}[enhanced, colback=black!7, colframe=black!7, boxrule=0pt, arc=5pt, left=5pt, right=5pt,
  top=4pt, bottom=4pt, before skip=4pt plus 1pt, after skip=5pt plus 1pt]
{\bfseries\itshape Gap analysis: locate the gap, find a fix, predict the gain.}\par\vspace{3pt}
\begin{tcbraster}[raster columns=3, raster equal height=rows, raster column skip=4pt, raster row skip=0pt,
  raster every box/.style={enhanced, colback=white, colframe=white, boxrule=0pt, arc=3pt, boxsep=0pt,
    left=3pt, right=3pt, top=3pt, bottom=3pt, before upper=\raggedright},
  raster row 1/.style={sharp corners=south},
  raster row 2/.style={sharp corners=north, fontupper=\small, borderline north={0.5pt}{0pt}{black!30, dashed}}]
\begin{tcolorbox}\textbf{Locate the gap.} \itshape Inspect the profiles to find where, and by how much,
the deployment loses time.\end{tcolorbox}
\begin{tcolorbox}\textbf{Find a fix.} \itshape Design a mechanism that removes wasted work or spends a
slack resource to relieve the bottleneck.\end{tcolorbox}
\begin{tcolorbox}\textbf{Predict the gain.} \itshape Compute it from profile quantities, experimental
evidence, and stated assumptions, independently of the code.\end{tcolorbox}
\begin{tcolorbox}The PCIe link is only \pcC{22\%} busy, yet prefill is blocked on loading cached context
\pcC{74\%} of the time; compute fills the other 26\%, \pcA{overlapped} with loading, so I/O sets
TTFT.\end{tcolorbox}
\begin{tcolorbox}A GPU has \pcA{about $100\times$} the CPU's concurrency, so a small fraction of its
threads can drive heavy I/O, at a cost of \pcE{under 5\%} of prefill throughput. Fix: let the GPU, not
the CPU, load the context.\end{tcolorbox}
\begin{tcolorbox}At \pcA{100\%} link use, copies run $4.5\times$ faster (load $1 \to 0.22$, below
$0.26$), so compute sets the floor: TTFT improves at most $1/0.26 \approx 3.8\times$. Measured: up to
\pcE{$2.3\times$} peak throughput.\end{tcolorbox}
\end{tcbraster}\par\vspace{2pt}
{\small\textbf{Example under each step:} GPU-assisted I/O, from Strata~\citep{xie2026strata}.\par}
{\footnotesize\raggedright\color{black!60}Number sources: \pcC{read from a profile}, \pcE{measured},
\pcA{assumed}; untagged numbers are computed.\par}
\end{tcolorbox}

\begin{figure}[t]
\centering
\includegraphics[width=\textwidth]{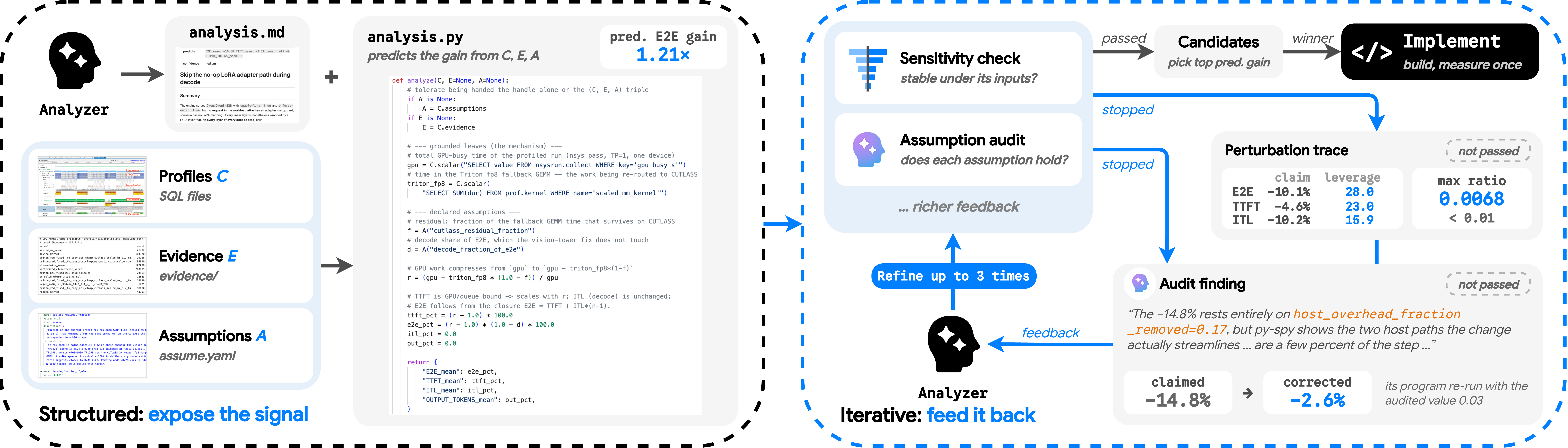}
\caption{Structured and iterative gap analysis. \textbf{Left:} In structured gap analysis, alongside
the analysis document, the analyzer submits \texttt{analysis.py}, a deterministic program that
computes the predicted gain from SQL queries over the profiles ($C$), its own evidence ($E$), and
stated assumptions ($A$) in \texttt{assume.yaml}. \textbf{Right:} In iterative gap analysis, a
sensitivity check and an assumption audit examine each structured analysis before implementation;
passing analyses enter parallel selection, while a rejected analysis goes back to a new analyzer
with the check's findings (up to three times).}
\label{fig:agent}
\end{figure}

\begin{wrapfigure}[\wflines{15}{15}]{r}{0.50\textwidth}
\vspace{-10pt}
\centering
\includegraphics[width=\linewidth]{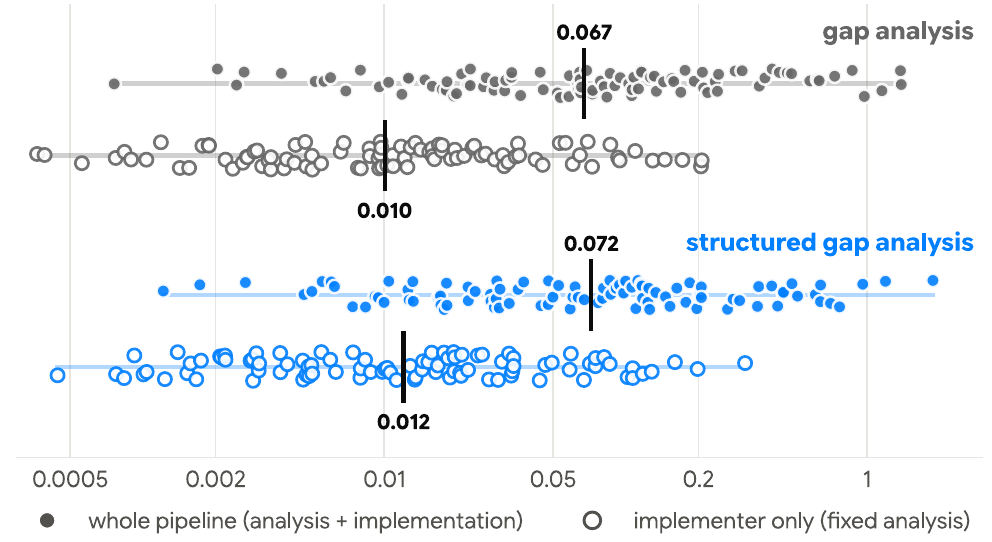}
\vspace{-20pt}
\caption{Within-item spread of log E2E speedup when re-running the whole pipeline versus only the
implementer on a fixed analysis (ticks are medians); fixing the analysis reduces squared median
spread by $97$--$98\%$.}
\label{fig:variance}
\vspace{-8pt}
\end{wrapfigure}

\emph{Gap analysis}\label{sec:decomp}\label{sec:variance} turns this structure into an analysis-centric agent by separating what to build
from how to build it (Fig.~\ref{fig:agent}). An \emph{analyzer} investigates the sandbox freely and
delivers an analysis that locates the performance gap, explains why it costs that much, proposes a
mechanism, and predicts its gain; its code changes are discarded, and it never sees the score. An
\emph{implementer} then builds the mechanism from the analysis alone. For today's frontier LLMs, code
implementation is not the bottleneck: re-running only the implementer on a fixed analysis barely
changes the outcome (Fig.~\ref{fig:variance}), and in model-swap experiments a smaller implementer
preserves performance while a smaller analyzer does not (\S\ref{app:modelsize}). The analysis
therefore carries the outcome, and our three extensions act on it: \emph{parallel gap analysis}
selects on the predicted gain, \emph{structured gap analysis} exposes what it rests on, and
\emph{iterative gap analysis} checks and refines it before coding. The same property lets us design
\emph{analysis RL} (\S\ref{sec:rl}), which trains only the analyzer and freezes the implementer,
focusing learning on the part that determines the outcome while greatly reducing its complexity.

\paragraph{Parallel gap analysis.}
\label{sec:pks}
Parallel gap analysis runs $K$ independent analyzers per item ($K{=}10$ in the main comparisons), selects
the analysis with the highest predicted E2E gain (breaking ties on TTFT, then ITL, then at random),
implements only that winner, and measures it once. At $K{=}1$, gap analysis shares the single
agent's $1.5$-hour budget and achieves comparable performance (Table~\ref{tab:main}): for Opus,
separating the roles adds little capability by itself; what it adds is a prediction. Because each
analysis states its expected gain before implementation, gap analysis turns prediction into a
scalable search axis, \emph{analysis-time scaling}: more and better analyses improve the outcome while
only one patch is implemented and measured. Each analyzer explores a candidate mechanism in profile and microbenchmark space and outputs a speedup estimate that can be
compared before any patch is built. A single agent (\vanilla) outputs no such estimate to compare candidate
mechanisms; even an LLM ranker over $K$ finished patches (\emph{+ ranker} in Table~\ref{tab:main})
must run all $K$ coding sessions and judge code diffs without a quantitative bottleneck model,
while chaining $K$ sequential \vanilla{} sessions serializes wall-clock latency to $O(K)$ versus
$O(1)$ for parallel analysis. We test the simplest form of parallel
search, independent identically prompted analyzers ranked by one scalar prediction, though
specialized or collaborative analyzers fit the same interface (\S\ref{app:formal}).

\Needspace{\wflines{14}{16}\baselineskip}
\paragraph{Structured gap analysis.}
\label{sec:aaap}
\label{sec:proof}
In free-form gap analysis, predicted gains arrived as ranges, nested tables, or prose numbers ($4\%$
unparseable), and the premises behind a number cannot be checked before coding. For example, one
free-form claim of $-15\%$ E2E latency rested on a false premise about vLLM's CUDA-graph modes that
the implementer discovered only while coding, landing a $2\%$ regression;
another measured a $75\%$ kernel-time share ($4\times$ Amdahl ceiling) yet passed it through an
unstated formula to claim $14\times$, beating valid analyses only to deliver $1.05\times$
(\S\ref{app:qualitative}).
Structured gap analysis exposes what a prediction rests on. Alongside the document, the analyzer
submits a deterministic program, \texttt{analyze(C, E, A)}, that computes the predicted percent
changes in E2E, TTFT, ITL, and output length from three sources (Fig.~\ref{fig:agent}): $C$, SQL queries over the
baseline profiles and setup; $E$, experimental evidence from the analyzer, such as a
microbenchmark; and $A$, stated assumptions in \texttt{assume.yaml}, each with a value and reason.
Any other numeric literal (beyond $0$, $1$, and unit conversions like $100$) counts as undeclared,
and the document's prediction must match the program's output so every input can be traced for
sensitivity.

\paragraph{Iterative gap analysis.}
\label{sec:gate}
Because real-world deployment verification (multi-GPU stress tests, regression suites, and canary
rollouts) is typically far costlier than pre-build analysis, we explore how to deepen and refine
each analysis before coding. Iterative gap analysis turns the exposed structure into a feedback
loop: each structured analysis is checked before implementation, and a failed analysis goes back to
a fresh analyzer with the check's findings. We test the loop with the two simplest checks the
program affords: a \emph{sensitivity check} perturbs the program's inputs and rejects predictions
that fail to run, have zero input sensitivity, or swing overly under perturbation relative to the
claimed gain; and an \emph{assumption audit} runs a read-only agent session that checks each stated
assumption against the codebase and profiles, rejecting the analysis if a load-bearing assumption is
contradicted. Each of the $K$ tracks regenerates rejected analyses up to three times and keeps its
first passing analysis (or last retry) before parallel selection picks the highest-predicted winner,
sharpening the predictive signal before implementation (\S\ref{app:setup}), improving
cost-effectiveness under high verification costs (Fig.~\ref{fig:cost-scaling}, \S\ref{app:formal-why}),
and motivating richer pre-build verifiers on the same executable interface (\S\ref{app:limitations}).

%% file: sections/rl.tex
\Needspace{6\baselineskip}
\section{Analysis RL}
\label{sec:rl}
\suppressfloats[t]

\begin{figure}[t]
\centering
\includegraphics[width=\textwidth]{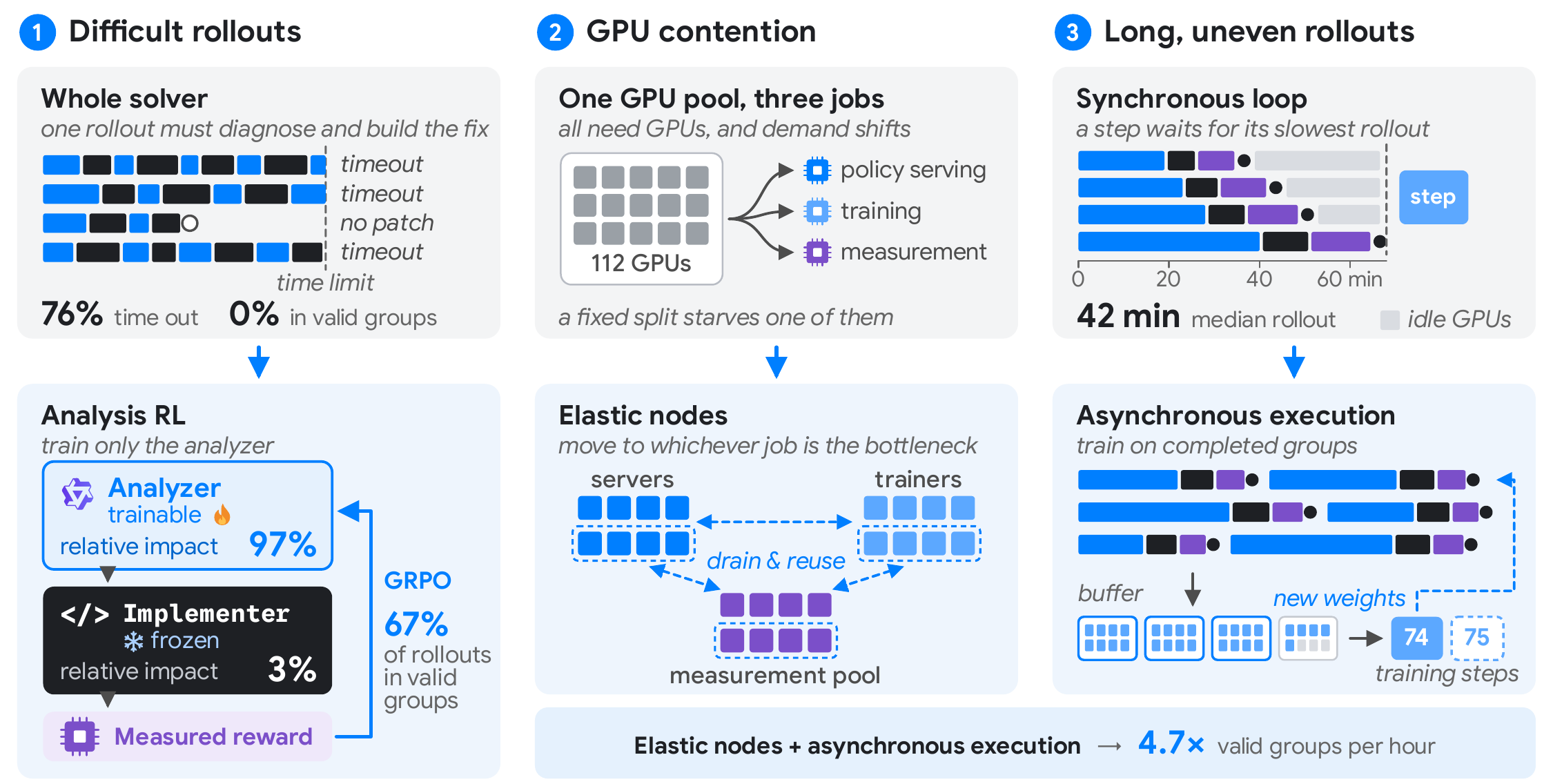}
\caption{Training agents in \lmsysdojo{}.
(1)~Analysis RL trains the analyzer and freezes the implementer. Relative impact is each role's
share of the summed loss in post-cutoff E2E normalized gain when only that role is downgraded from
Opus~5 to Sonnet~5 ($42.5$ vs.\ $1.4$ points over gap and structured gap analysis at $K{=}1$ and
$K{=}10$, improvements counted as zero; \S\ref{app:modelsize}). The $0\%$ and $67\%$ are shares of rollouts
in valid groups (with reward spread) for whole-solver \texttt{Qwen3.8-27B} versus the decoupled
\texttt{Qwen3.5-9B} analyzer in the same setup (\S\ref{app:rl-why}). (2)~Serving, training, and measurement all need GPUs, and the bottleneck shifts among
them; elastic nodes reassign GPUs to it (dashed boxes: nodes that can switch roles). (3)~Asynchronous
execution trains on completed groups while other rollouts continue. The asynchronous,
elastic loop trains $4.7\times$ the valid groups per hour of a synchronous loop on
the same nodes ($29.7$ vs.\ $6.2$). Stages: {\setlength{\fboxsep}{1.5pt}\colorbox[HTML]{007FFF}{\textcolor{white}{analysis}},
\colorbox[HTML]{1E2024}{\textcolor{white}{implementation}},
\colorbox[HTML]{7B4FC9}{\textcolor{white}{\vphantom{lp}measurement}}}; filled dots end rollouts with a measured
reward, hollow ones without. Timings and allocations are schematic.}
\label{fig:rl-infra}
\end{figure}

\lmsysdojo{} provides a foundation for RL through reproducible, sealed sandboxes, reusable
profiles, and checked performance measurements (\S\ref{sec:eval}). Three challenges remain.
\textbf{(1) Difficult rollouts.} Initial policies struggle to diagnose
and implement a fix within one rollout; timeouts and failed deliveries leave little reward
variation for learning. \textbf{(2) GPU contention.} Rollout probes and measurements compete
with policy serving and training for the same GPUs. \textbf{(3) Long, uneven rollouts.} A measured rollout takes a median of
$42$ minutes, so synchronous updates wait for slow rollouts while
other resources sit idle. \emph{Analysis RL} addresses (1) by training the more influential
analyzer while freezing the implementer, whose coding trajectories add substantial difficulty
to whole-solver learning. Elastic GPU allocation and asynchronous execution address
(2)--(3) (Fig.~\ref{fig:rl-infra}).

\WFclear

\Needspace{\wflines{19}{18}\baselineskip}
\begin{wrapfigure}[\wflines{19}{18}]{r}{0.50\textwidth}
\vspace{-12pt}
\centering
\includegraphics[width=0.94\linewidth]{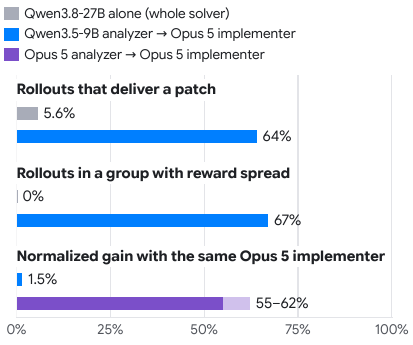}
\vspace{-7pt}
\caption{Top: untrained rollout diagnostics for whole-solver \texttt{Qwen3.8-27B} vs.\ decoupled
\texttt{Qwen3.5-9B} analyzer (same setup).
Bottom: held-out E2E normalized gain at $K{=}1$ with the same Opus 5 implementer and benchmark protocol
(Tables~\ref{tab:rl} and~\ref{tab:main}).}
\label{fig:rl-signal}
\vspace{-8pt}
\end{wrapfigure}
\paragraph{Why train the analyzer.}
We use role separation to concentrate training on the most influential part of the task and
hold fixed a less influential part that makes whole-solver learning harder. Holding the analysis
fixed reduces squared median within-item spread by $97$--$98\%$ (Fig.~\ref{fig:variance}), and when
one role is downgraded to a smaller model, the analyzer accounts for $97\%$ of the loss and the
implementer for $3\%$ (Fig.~\ref{fig:rl-infra}; \S\ref{app:modelsize}). We therefore
train a \texttt{Qwen3.5-9B} analyzer with full-parameter GRPO~\citep{shao2024deepseekmath} and
freeze a capable \texttt{claude-opus-5} implementer restricted to faithful implementation (setup and
results in \S\ref{sec:exp}). This lets the analyzer learn from measured patch performance without also
learning the long coding and debugging trajectories needed to obtain that measurement.
Even untrained, the \texttt{Qwen3.5-9B} analyzer delivers a patch in $64\%$ of $712$ rollouts and
$67\%$ of rollouts fall in groups with reward spread, whereas in the same setup a whole-solver
\texttt{Qwen3.8-27B} timed out in $204$ of $268$ groups (eight rollouts each), with $0\%$ valid
(Fig.~\ref{fig:rl-signal}; \S\ref{app:rl-why}).

\paragraph{Elastic asynchronous RL infrastructure.}
Training proceeds on completed groups while other rollouts
continue~\citep{espeholt2018impala,mistral2025magistral}. The key issue we found is
competition for GPUs: policy serving, $110$k-token training, and live serving rollouts draw on one
$14$-node ($112$ H100) fleet ($\sim$$10$ nodes for the rollout pool, $4$ for serving and training),
and asynchronous execution with rollouts of uneven length makes the bottleneck among them shift
continuously. Combining prefix-pinned routing ($97\%$ cache hit rate), in-place weight hot-swapping
across active sessions (median $48$\,s), and an elastic node pool that drains and switches nodes as
bottlenecks shift trains $4.7\times$ as many valid groups per hour ($29.7$ vs.\ $6.2$) as a
synchronous loop on the same nodes (\S\ref{app:agentic_rl}).

\FloatBarrier

%% file: sections/experiments.tex
\section{Experiments}
\label{sec:exp}
\label{sec:main}
\label{sec:k}

We evaluate agents on \lmsysdojo-100 using Claude Code (\texttt{claude-opus-5}) on single-tenant
GCP \texttt{a3-mega} nodes ($8\times$H100 80GB GPUs). Every method is charged \emph{one final
deployed measurement per item}. We report normalized gain on five
serving metrics~\citep{nvidia2026nimmetrics}: mean E2E latency (primary), time to first token
(TTFT), inter-token latency (ITL), output tokens per second (TPS), and requests per second (RPS).
To measure candidate pools and oracle ceilings, we also implement and score all unselected analyses
post hoc; these outcomes never reach any analyzer, check, or selector, and failed or invalid
deliveries count as $1\times$ speedup ($0\%$ gain). Experimental protocols, cost accounting, and
additional results are in \S\ref{app:setup} and~\S\ref{app:results}.

\paragraph{Compared methods.}
We compare eleven setups (Table~\ref{tab:main}). \textbf{\vanilla} is a single Claude Code session
delivering a patch. It has \emph{the same knowledge} as the analyzer (task, workspace, pre-recorded
profiles, rules, and measurement tool) and differs \emph{only in the output contract}: a patch
instead of an explicit analysis with a predicted gain. The one
controlled variable is thus \emph{whether the analysis is made explicit and separated out}. \textbf{+ ranker}
($K{=}10$) uses the same candidate count and final-evaluation budget as the parallel setups: Opus 5 ranks ten
\vanilla{} diffs (with output artifacts and workspace context) and picks one. \textbf{+ self-select}
($K{=}10$) runs ten \vanilla{} sessions that, in addition to delivering a patch and report, output a
predicted gain under the same selection rule as parallel gap analysis; \textbf{+ structured}
additionally requires the executable program \texttt{analyze(C, E, A)} (with \texttt{assume.yaml})
and selects on its output. \textbf{Gap analysis}
($K{=}1$) runs one analyzer then one implementer; \textbf{+ parallel} ($K{=}10$) runs ten analyzers
and implements only the highest-predicted; \textbf{+ corpus access} ($K{=}1$ and \textbf{+ parallel},
$K{=}10$) gives the free-form analyzer the structured SQL handle $C$; \textbf{Structured gap analysis}
($K{=}1$ and \textbf{+ parallel}) adds \texttt{analyze(C, E, A)}; and \textbf{+ iterative} ($K{=}10$)
applies the sensitivity check and assumption audit on each track, with up to three retries, before
implementing one winner.

\begin{table}[t]
\caption{Main results on the held-out splits of \lmsysdojo-100 (\texttt{claude-opus-5} on Claude
Code; per-item costs in Table~\ref{tab:cost}). Entries are normalized gain in percent ($100\%$
matches the expert, higher is better), summarized over item geometric-mean speedups. Rows without
``+ parallel'', ``+ ranker'', or ``+ self-select'' use one sample ($K{=}1$); \emph{+ ranker} has
Opus 5 rank ten \vanilla{} diffs; \emph{+ self-select} (and \emph{+ structured}) picks the
highest-predicted gain among ten \vanilla{} runs; \emph{+ corpus access} exposes the SQL handle $C$
to free-form analysis; \emph{+ parallel} implements the highest-predicted of ten analyses;
\emph{+ iterative} applies pre-selection checks and up to three retries per track. Bold is best per
column, underline second.}
\label{tab:main}
\begin{center}\small
\input{asset/tabs/t-main}
\end{center}
\end{table}

\begin{figure}[t]
\centering
\includegraphics[width=\textwidth]{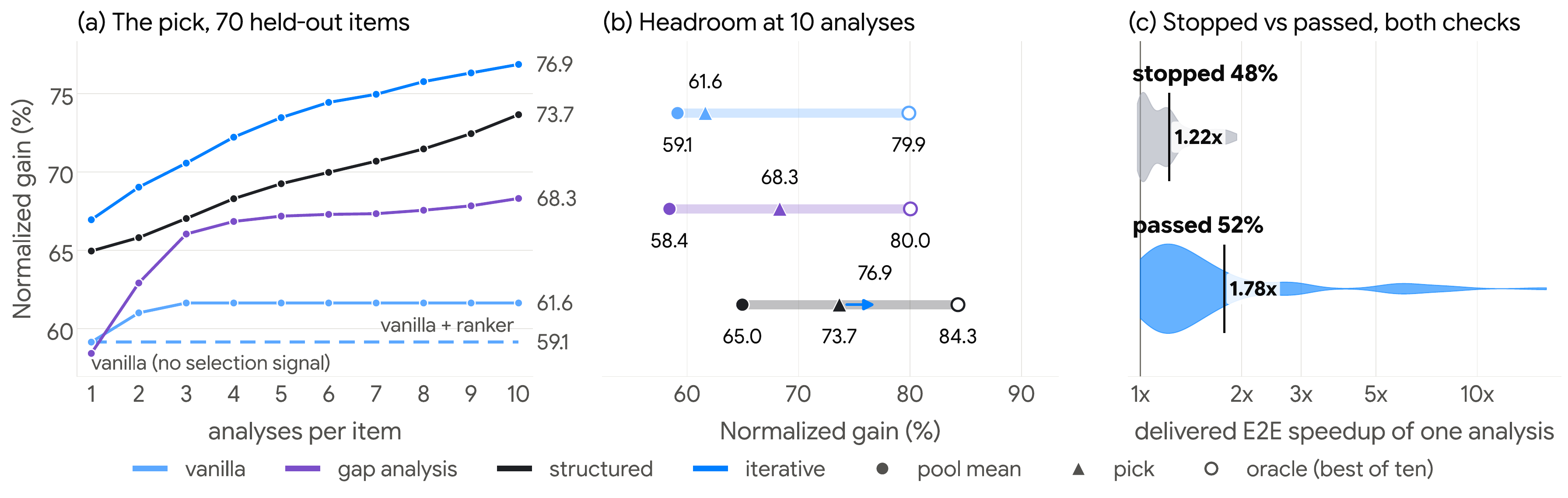}
\caption{Gap analysis on the $70$ held-out items, E2E. \textbf{(a)} Expected normalized gain of the
selected candidate vs.\ sampled analyses $K$; the single agent has no selection signal and stays at
its $K{=}1$ mean. \textbf{(b)} At $K{=}10$: the single-analysis mean, the prediction-selected
candidate (\emph{pick}), and the post-hoc best of ten (\emph{oracle}); the arrow marks the iterative
pick (per-split comparison in Fig.~\ref{fig:spread}). \textbf{(c)} Delivered E2E speedups of
structured analyses rejected (\emph{stop}) vs.\ accepted (\emph{pass}) by the checks, with group
geometric means.}
\label{fig:results}
\end{figure}

\paragraph{Gains over the single-agent baseline.}
The single agent reaches $57.0\%$ and $60.1\%$ of the expert's E2E gain on the pre- and post-cutoff
held-out splits (Table~\ref{tab:main}). Structured gap analysis with parallel selection raises these
to $70.7\%$ and $77.3\%$ (Holm-corrected $p{=}0.025$ pooled against \vanilla; Table~\ref{tab:holm}),
and iterative gap analysis raises them further to $73.1\%$ and $82.7\%$ ($+16$--$23$ points). The same
progression holds for Gemini 3.1 Pro and Gemini 3.8 Flash on the Antigravity CLI ($+7.0$ and $+8.3$
E2E points; Table~\ref{tab:modelfamily}, \S\ref{app:modelfamily}), and with a smaller Sonnet
analyzer, parallel selection shrinks its average deficit to Opus by about $27$--$49\%$ and lifts an
all-Sonnet pipeline $10$--$13$ points above single-session Opus (Table~\ref{tab:modelsize}). These
results replicate on the $100$-item extended benchmark \lmsysdojo-Ext100 across Opus 5, Gemini, and
the Sonnet role-swap ablation (Holm-corrected $p \le 0.003$ across all $170$ held-out items;
Tables~\ref{tab:ext100}, \ref{tab:ci}, \ref{tab:holm}, \ref{tab:ext100-roles},
and~\ref{tab:ext100-gemini}), and rescoring every run on each PR's declared target metrics preserves
all method rankings while raising \lmsysdojo-100 scores by $+3$--$7$ points (Table~\ref{tab:declared}).

\begin{table}[t]
\caption{Cross-family and cross-CLI generalization on the held-out post-cutoff split ($n{=}35$).
Normalized gain in percent for \texttt{gemini-3.1-pro-high} (left) and \texttt{gemini-3.8-flash-high}
(right) on the Antigravity CLI (\S\ref{app:modelfamily}). Bold is best per column.}
\label{tab:modelfamily}
\begin{center}\small
\input{asset/tabs/t-modelfamily}
\end{center}
\end{table}

\begin{figure}[t]
\centering
\includegraphics[width=\textwidth]{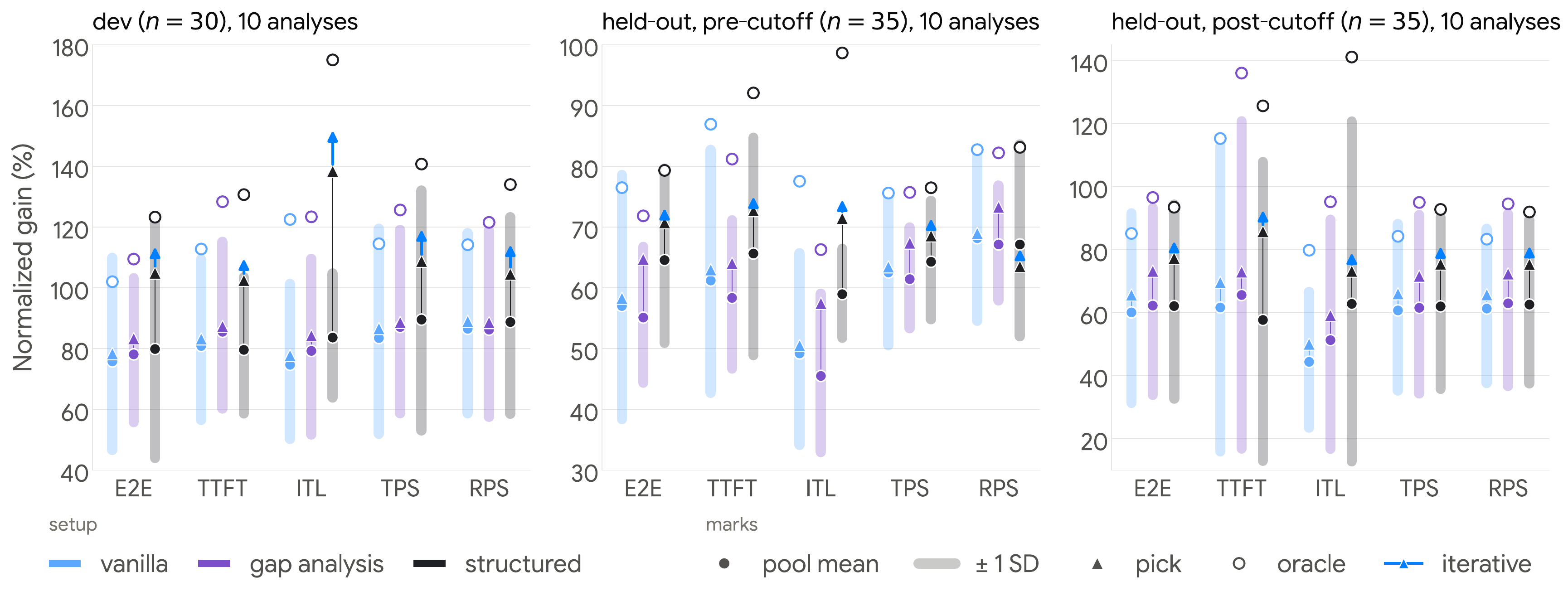}
\caption{Candidate quality against selection per split and metric at $K{=}10$. For each method: the
dot is the single-analysis mean, the band one within-item standard deviation, the triangle the
parallel pick, the arrow the iterative pick, and the open circle the post-hoc best of ten
(\emph{oracle}).}
\label{fig:spread}
\end{figure}

\begin{figure}[t]
\centering
\includegraphics[width=\textwidth]{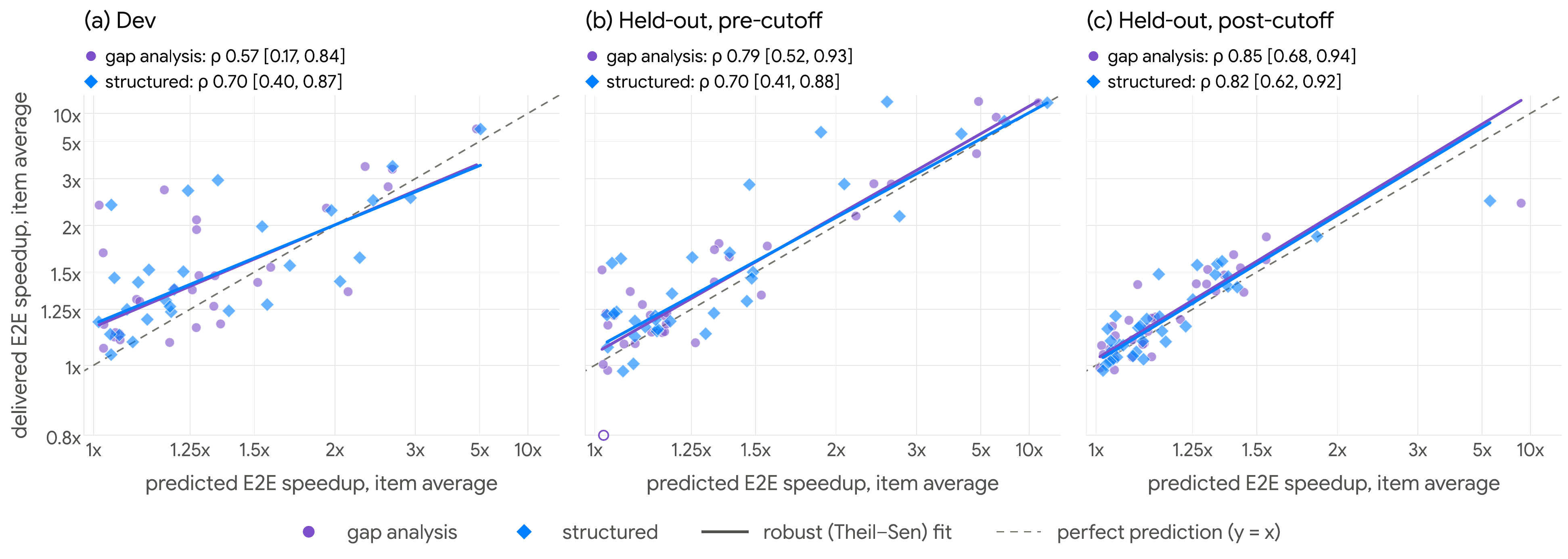}
\caption{Delivered versus predicted E2E speedup per item. Each point is one item's geometric-mean
delivered versus predicted E2E speedup over its delivered, measured analyses (log--log scale). Solid
lines show robust Theil--Sen fits on log-speedup; the dashed diagonal marks perfect prediction
($y{=}x$). Legend entries give item-level Spearman rank correlation $\rho$ and $95\%$ bootstrap
confidence intervals.}
\label{fig:prediction}
\end{figure}

\paragraph{Scaling with analysis count.}
More candidates help only if something can choose among them before the single measurement. Without
a selection signal, the single agent's expected pick stays at its pool mean however many candidates it
draws (Fig.~\ref{fig:results}a), and an Opus~5 ranker over ten finished diffs closes only $12\%$ of the
gap between that mean and the post-hoc best of ten. Selecting on gap analysis's predicted gain closes
$46\%$ of it before implementation. Having \vanilla{} also state a predicted gain
(\emph{+ self-select}, $62.4\%$ / $70.0\%$; with \texttt{analysis.py}, \emph{+ structured}, $66.5\%$ /
$75.7\%$) matches parallel gap analysis at equal $K{=}10$ ($64.7\%$ / $73.2\%$ and $70.7\%$ / $77.3\%$;
$65.8\%$ vs.\ $68.3\%$ free-form and $70.3\%$ vs.\ $73.7\%$ structured pooled across the $70$ held-out
items), confirming that at equal $K$ the lift comes from having a quantitative prediction to select
on. Decoupling avoids coding the $K{-}1$ unselected patches, cutting per-item API spend from USD
$84.60$--$87.60$ to USD $57.26$--$60.26$ and sandbox GPU-hours by $52\%$ ($0.92$ vs.\ $1.92$ GPU-h)
while keeping concurrent wall-clock time at $1.2$\,h (Table~\ref{tab:cost}, Fig.~\ref{fig:cost-scaling}a,
\S\ref{app:setup-compare}). Structured and iterative gap analysis move the pick closer still to the
best of ten, and in Fig.~\ref{fig:spread} their picks beat the unstructured pick in every split and
metric but pre-cutoff RPS.
The pick improves in two ways (\S\ref{app:formal}, Table~\ref{tab:pool-pick}). Structure first raises
\textbf{pool quality} pre-cutoff ($64.6\%$ vs.\ $55.1\%$, and $65.0\%$ vs.\ $58.4\%$ overall across
splits), and the pick rises with it. \textbf{Predictivity} matters most, since it decides how close
selection lands to the best of ten: per item, predicted and delivered speedups correlate with Spearman
$\rho$ of $0.70$--$0.85$ on the held-out splits across more than an order of magnitude
(Fig.~\ref{fig:prediction}), and within an item, predictions order pairs whose gains differ beyond
noise correctly $65$--$76\%$ of the time.

\paragraph{Structured predictions and iterative feedback.}
With parallel selection, structured gap analysis beats unstructured in $9$ of $10$ held-out metric--split cells
(Table~\ref{tab:main}; $9$ of $10$ on Gemini, Table~\ref{tab:modelfamily}), whereas giving free-form
analysis SQL \texttt{corpus/} access alone (\emph{+ corpus access}) changes pooled held-out scores by
only $+0.6$ points at $K{=}1$ and $-0.5$ at $K{=}10$ (Tables~\ref{tab:main} and~\ref{tab:holm}),
showing that structure acts through its executable, checkable program rather than the SQL tool.
Without checks, many predictions rest on little: in post-hoc provenance tracing,
$58\%$ of mean input sensitivity rests on undeclared literals, and $21\%$ of traceable predictions ignore
the baseline profiles entirely. The sensitivity check and assumption audit catch such analyses before
anything is built: the $48\%$ they reject deliver $1.22\times$, against $1.78\times$ for those that pass
(Fig.~\ref{fig:results}c; breakdown of the $700$ held-out sensitivity-check outcomes in
Table~\ref{tab:stops}, \S\ref{app:provenance}). Feeding a rejection's findings back to a fresh analyzer
repairs the analysis instead of discarding it, so the candidates that reach selection are both stronger
and more reliably predicted; iteration closes about a third of the gap that remained between the
structured pick and the best of ten (Holm-corrected $p{=}0.001$ on \lmsysdojo-100 and $p < 0.001$
across all $170$ held-out items; Table~\ref{tab:holm}). The two checks catch different failures, and
together they beat either alone.

\paragraph{Mechanisms beyond the expert fix.}
Across methods, $35$--$38\%$ of gradeable attempts exceed the expert's gain. Roughly a quarter of
delivered patches share no modified files with the reference PR, and $22$--$27\%$ of gradeable
patches in that group still beat the expert. Agents surpass the expert
both by resolving a different bottleneck (e.g., on SGLang 8940, batching single-adapter LoRA decode
requests as one segment reaches $1.78\times$ E2E vs.\ the expert's $1.22\times$ host-buffer fix) and
by implementing a stronger algorithmic fix to the same bottleneck (e.g., on vLLM 4696, chaining
per-block prefix hashes reduces $O(L^2)$ hashing to $O(L)$, reaching $1.65\times$ vs.\ the expert's
$1.29\times$). Case studies are in \S\ref{app:qualitative}.

\Needspace{\wflines{22}{20}\baselineskip}
\begin{wrapfigure}{r}{0.50\textwidth}
\vspace{-12pt}
\centering
\includegraphics[width=\linewidth]{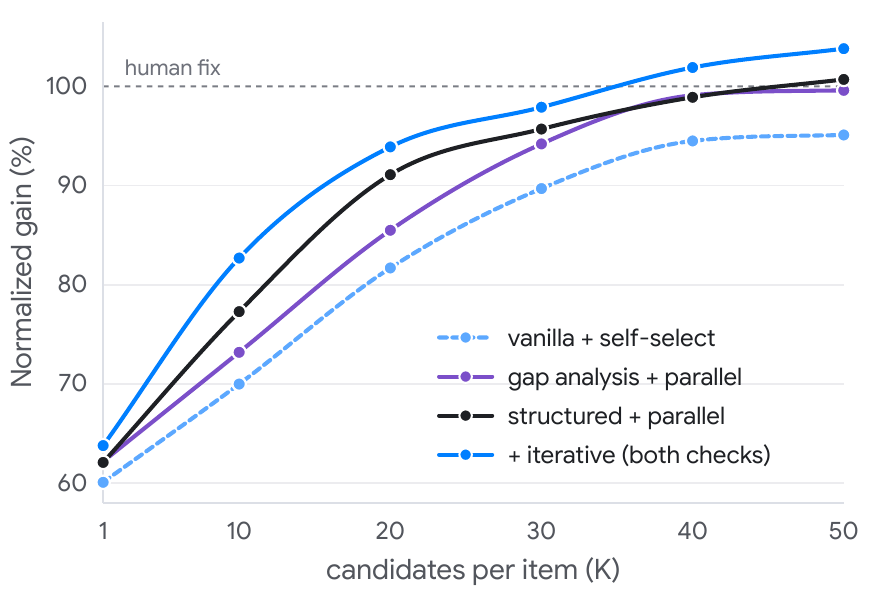}
\vspace{-18pt}
\caption{Analysis-time scaling up to $K{=}50$ candidates per item on the held-out post-cutoff split
($n{=}35$, E2E), scoring one winner per item ($3$ shuffles). \emph{\vanilla{} + self-select}
implements all $K$ candidates; decoupled variants implement only the winner (iterative allows up to
three retries per track).}
\label{fig:k50}
\vspace{-8pt}
\end{wrapfigure}
\paragraph{Scaling to expert performance and costly verification.}
Because the scaling curves at $K{=}10$ have not yet saturated (Fig.~\ref{fig:results}a), we extend
scaling to $K{=}50$ candidates per item on the held-out post-cutoff split while still scoring only a
single winner per item (Fig.~\ref{fig:k50}, Table~\ref{tab:k50-cost}a).
First, pre-implementation search alone can match the human expert: scaling from $K{=}1$ to $K{=}50$
lifts all three decoupled variants from $62$--$64\%$ to $99.6$--$103.8\%$ (USD $269$--$452$),
outperforming fifty self-selected \vanilla{} runs ($95.1\%$ at USD $423$). At comparable agent
budgets, $30$ decoupled analyses reach $94.2$--$95.7\%$ (USD $163$--$172$) versus $81.7\%$ for $20$
self-selected \vanilla{} sessions (USD $169$). Second, the curves bend at $K{=}20$--$30$: iterative
gap analysis already reaches $93.9\%$ of the expert at $K{=}20$. Third, past $K{=}40$, taking the top
predicted gain over a larger pool becomes increasingly vulnerable to the optimizer's curse, so
unaudited selection plateaus near $100\%$, whereas pre-selection checks suppress false-premise
outliers to reach $101.9\%$ at $K{=}40$ and $103.8\%$ at $K{=}50$. Because certifying a serving
optimization in production (multi-GPU stress tests, regression suites, canary rollouts) carries a
high verification price $V$, deeper pre-build analysis pays off: on the $K{=}10$ menu, structured +
parallel becomes cheaper per gain point than single-run \vanilla{} above $V \approx \text{USD }180$,
and iterative gap analysis achieves the lowest cost per gain point overall above $V \approx
\text{USD }420$ (Fig.~\ref{fig:cost-scaling}b, Table~\ref{tab:k50-cost}b, \S\ref{app:formal-why}).

\Needspace{\wflines{18}{19}\baselineskip}
\begin{wrapfigure}[\wflines{19}{16}]{r}{0.50\textwidth}
\vspace{-12pt}
\centering
\includegraphics[width=0.95\linewidth]{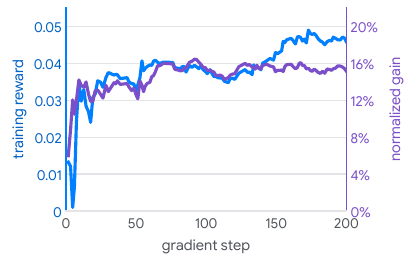}
\vspace{-3pt}
\caption{Analysis RL training: the training reward (left axis, blue) and the normalized gain of training
rollouts (right axis, purple), against gradient steps, with one optimizer update per step.}
\label{fig:rl-train}
\vspace{-8pt}
\end{wrapfigure}
\paragraph{Analysis RL results.}
We train \texttt{Qwen3.5-9B} as the analyzer with analysis RL (\S\ref{sec:rl}): full-parameter
GRPO~\citep{shao2024deepseekmath} on $100$ one-GPU items drawn from the corpus and disjoint from
\lmsysdojo-100, with eight analyses per item and a frozen \texttt{claude-opus-5} implementer. The reward
is the clipped median log speedup over E2E, TTFT, and ITL against the baseline, subject to validity and
faithful-implementation checks; the analysis's predicted gain never enters it. Over $200$
gradient steps, the training reward rises from about $0.01$ to $0.046$ and the normalized gain of
training rollouts from $6\%$ to about $15\%$ (Fig.~\ref{fig:rl-train}), as sessions lengthen from
about $105$ to $155$ turns. The gains transfer to \lmsysdojo-100,
which training never sees (Table~\ref{tab:rl}): training the analyzer alone lifts parallel gap analysis at every $K$
on both splits, on held-out items from $1.5\%$ to $4.1\%$ at $K{=}1$ and from $7.4\%$ to $16.3\%$ at
$K{=}8$, matching an untrained \texttt{Qwen3.5-27B} three times its size at $K{=}8$ and nearly
matching it on dev ($19.4\%$ vs.\ $20.2\%$). \texttt{Qwen3.5-27B} is the comparable reference: it comes
from the same family and generation as the 9B model and differs from it only in size, so the comparison
weighs what RL buys against what three times the parameters buy. RL and parallel selection are
complementary: on held-out items, selecting among eight analyses adds $5.9$ points for the base analyzer
and $12.2$ for the trained one. Measured rewards alone thus suffice to improve an open analyzer. Training and evaluation details are in \S\ref{app:agentic_rl}.

\begin{table}[t]
\caption{Analysis RL on \lmsysdojo-100, which training never sees. E2E normalized
gain in percent of parallel gap analysis over $K$ analyses per item, using the same evaluation
protocol and speedup aggregation as Table~\ref{tab:main}; the row's model is the analyzer
(\texttt{Qwen3.5-27B} and \texttt{Qwen3.5-9B} untrained), and a frozen \texttt{claude-opus-5}
implements every analysis. Blue: the RL-trained analyzer; gray: the untrained
27B of the same family and generation, which differs from the 9B only in size.}
\label{tab:rl}
\centering\small
\input{asset/tabs/t-rl}
\end{table}

%% file: asset/tabs/t-main.tex
\setlength{\tabcolsep}{5pt}
\begin{tabular}{@{}l ccccc @{\hspace{10pt}} ccccc@{}}
\toprule
& \multicolumn{5}{c}{held-out, pre-cutoff ($n{=}35$)} & \multicolumn{5}{c}{held-out, post-cutoff ($n{=}35$)} \\
\cmidrule(lr){2-6} \cmidrule(lr){7-11}
setup & E2E & TTFT & ITL & TPS & RPS & E2E & TTFT & ITL & TPS & RPS \\
\midrule
\vanilla{}                                      & 57.0 & 61.2 & 49.2 & 62.5 & 68.2 & 60.1 & 61.6 & 44.4 & 60.7 & 61.3 \\
\quad + ranker                                  & 58.3 & 63.0 & 50.5 & 63.5 & 69.0 & 65.6 & 69.6 & 50.0 & 66.0 & 65.7 \\
\quad + self-select                             & 62.4 & 63.8 & 54.6 & 67.8 & 70.5 & 70.0 & 73.8 & 55.3 & 68.7 & 69.2 \\
\quad\quad + structured                         & 66.5 & 72.6 & 60.0 & \underline{70.8} & 62.1 & 75.7 & 69.2 & 70.3 & 73.9 & 73.7 \\
\addlinespace[2pt]
Gap analysis                                    & 55.1 & 58.3 & 45.5 & 61.4 & 67.1 & 62.2 & 65.6 & 51.3 & 61.5 & 62.9 \\
\quad + corpus access                           & 56.3 & 58.9 & 47.6 & 62.1 & 66.7 & 61.3 & 63.9 & 52.6 & 61.9 & 61.8 \\
\quad + parallel                                & 64.7 & 64.0 & 57.5 & 67.4 & \textbf{73.3} & 73.2 & 72.9 & 59.1 & 71.6 & 72.3 \\
\quad + corpus access + parallel                & 63.6 & 65.2 & 53.3 & 68.8 & \underline{71.2} & 74.2 & 72.9 & 57.0 & 67.9 & 73.5 \\
\addlinespace[2pt]
Structured gap analysis                         & 64.6 & 65.6 & 59.0 & 64.3 & 67.1 & 62.1 & 57.7 & 62.8 & 62.0 & 62.6 \\
\quad + parallel                                & \underline{70.7} & \underline{72.7} & \underline{71.4} & 68.6 & 63.5 & \underline{77.3} & \underline{85.7} & \underline{73.2} & \underline{75.4} & \underline{75.4} \\
\quad\quad + iterative                          & \textbf{73.1} & \textbf{75.0} & \textbf{74.5} & \textbf{71.4} & 66.4 & \textbf{82.7} & \textbf{92.5} & \textbf{79.0} & \textbf{81.0} & \textbf{81.1} \\
\bottomrule
\end{tabular}

%% file: asset/tabs/t-modelfamily.tex
\setlength{\tabcolsep}{4pt}
\begin{tabular}{@{}l ccccc @{\hspace{10pt}} ccccc@{}}
\toprule
& \multicolumn{5}{c}{\makecell{Gemini 3.1 Pro\\(\texttt{gemini-3.1-pro-high})}} & \multicolumn{5}{c}{\makecell{Gemini 3.8 Flash\\(\texttt{gemini-3.8-flash-high})}} \\
\cmidrule(lr){2-6} \cmidrule(lr){7-11}
setup (held-out, post-cutoff) & E2E & TTFT & ITL & TPS & RPS & E2E & TTFT & ITL & TPS & RPS \\
\midrule
\multicolumn{11}{@{}l}{\textit{Single agent (vanilla)}} \\
  \quad Single agent                           & 58.4 & 65.0 & 43.0 & 56.4 & 56.5 & 68.6 & 77.7 & 66.4 & 65.5 & 67.6 \\
\addlinespace[3pt]
\multicolumn{11}{@{}l}{\textit{Gap analysis}} \\
  \quad Analyzer $\to$ impl.                    & 60.7 & 61.7 & 42.2 & 58.3 & 59.7 & 70.7 & 70.3 & 63.4 & 70.0 & 71.0 \\
  \quad\quad + parallel                             & 63.6 & 67.3 & \textbf{57.6} & 62.0 & 63.1 & 73.7 & 78.6 & 68.5 & 71.8 & 72.7 \\
\addlinespace[3pt]
\multicolumn{11}{@{}l}{\textit{Structured gap analysis}} \\
  \quad Analyzer $\to$ impl.                    & 60.6 & 54.8 & 51.9 & 60.4 & 61.8 & 71.7 & 77.1 & 68.5 & 68.1 & 69.4 \\
  \quad\quad + parallel                             & \textbf{65.4} & \textbf{76.7} & 56.9 & \textbf{67.2} & \textbf{68.6} & \textbf{76.9} & \textbf{91.6} & \textbf{69.8} & \textbf{75.8} & \textbf{76.5} \\
\bottomrule
\end{tabular}

%% file: asset/tabs/t-rl.tex
\setlength{\tabcolsep}{5pt}
\begin{tabular}{l cccc @{\hspace{10pt}} cccc}
\toprule
& \multicolumn{4}{c}{held-out} & \multicolumn{4}{c}{dev} \\
\cmidrule(lr){2-5} \cmidrule(lr){6-9}
analyzer & $K{=}1$ & $K{=}2$ & $K{=}4$ & $K{=}8$ & $K{=}1$ & $K{=}2$ & $K{=}4$ & $K{=}8$ \\
\midrule
\rowcolor[HTML]{F3F3F3}
\texttt{Qwen3.5-27B}                         & 5.6 & 7.3 & 11.6 & 16.3 & 7.8 & 9.7 & 14.9 & 20.2 \\
\addlinespace[2pt]
\texttt{Qwen3.5-9B}                          & 1.5 & 2.4 & 4.8 & 7.4 & 1.8 & 2.9 & 5.0 & 8.9 \\
\rowcolor{themebluebg}
\quad \textbf{+ analysis RL}                          & 4.1 & 7.2 & 11.5 & 16.3 & 3.7 & 7.9 & 13.9 & 19.4 \\
\bottomrule
\end{tabular}

%% file: sections/related.tex
\section{Related Work}
\label{sec:related}

\paragraph{Environments and benchmarks for discovery agents.}
MineDojo~\citep{fan2022minedojo}, SocioDojo~\citep{cheng2024sociodojo}, and
DiscoveryWorld~\citep{jansen2024discoveryworld} provide sandboxes for embodied learning, societal
analysis, and scientific discovery, while recent frameworks automate parts of the research
loop~\citep{lu2026aiscientist,tang2025airesearcher,gottweis2026coscientist}. In software
engineering, repositories supply bug-fixing benchmarks and training data~\citep{jimenez2024swebench,wei2025swerl},
and other benchmarks ask agents to optimize competitive programs, CPU routines, GPU kernels, and inference setups~\citep{shypula2024pie,shetty2025gso,he2026sweperf,ma2026swefficiency,sehgal2026formulacode,ouyang2025kernelbench,yeon2026inferencebench}.
\lmsysdojo{} instead reconstructs live multi-GPU serving deployments from merged PRs, fixes the
setup, and grades patches against the expert's speedup.

\paragraph{Prediction and selection before execution.}
Coding agents typically select candidates by executing them via repeated
sampling~\citep{brown2024monkeys}, generated tests~\citep{ehrlich2025codemonkeys}, tree
search~\citep{antoniades2025swesearch}, or evolution~\citep{novikov2025alphaevolve}, or filter them
when evaluation is costly via LLM review~\citep{cheng2025genesys}, fitness
prediction~\citep{wu2025hercules}, or simulated user feedback~\citep{cheng2026apeiron}. Parallel
gap analysis instead selects before coding so only one winner is built. To ground its predictions,
structured gap analysis combines performance sizing and what-if
modeling~\citep{amdahl1967validity,williams2009roofline,curtsinger2015coz,zhu2020daydream} with
executable LLM reasoning~\citep{gao2023pal,cheng2026analytica} in a source-traced program,
\texttt{analyze(C, E, A)}. To curb the optimizer's curse~\citep{smith2006optimizer} when ranking
noisy estimates, iterative gap analysis audits each program's sensitivity and assumptions before
selection.

\paragraph{LLM serving systems and agents for systems.}
AI-Driven Research for Systems (ADRS) evolves scheduling, placement, and routing heuristics with
automated evaluators~\citep{cheng2025barbarians}, alongside agents that optimize code via
RL~\citep{du2025afterburner}, search parallel mappings~\citep{wei2025llmoptimizers}, or tune
sharding and serving configurations from profiles~\citep{ding2026prompts}. As
\citet{cheng2025barbarians} note, however, evolutionary search relies on isolated policy functions
and fast simulators, entangling ideation with coding. We instead target full serving repositories
via gap analysis, mirroring how systems research, from paged attention and prefix reuse to chunked
prefill, disaggregation, offloading, pooling, and communication
overlap~\citep{kwon2023efficient,zheng2024sglang,agrawal2024taming,zhong2024distserve,jiang2025neo,qin2025mooncake,zhu2025nanoflow,xie2026strata},
trades slack resources or cuts wasted work to relieve a profiled bottleneck (\S\ref{app:survey}).

%% file: sections/conclusion.tex
\section{Conclusion}

\lmsysdojo{} turns the development history
of vLLM and SGLang into reproducible environments for studying optimization agents, with measurable
headroom and expert fixes as performance references. On its held-out benchmark splits, gap analysis
raises performance from $57$--$60\%$ to $73$--$83\%$ of the expert's gain while holding the final
deployed evaluation budget fixed. Separating what to build from how to build it makes optimization hypotheses independently selectable; expressing their predictions as source-traced programs makes
their premises inspectable; and checking those premises enables revision before implementation. Role
ablations and mechanism studies further support investing search effort in analysis: scaling Opus 5
to $K{=}50$ reaches expert-level gains on the held-out post-cutoff split, and agent-discovered
mechanisms beat the expert on over a third of gradeable attempts. The sealed playgrounds and checked measurements also support analysis
RL: learning focuses on the more influential analyzer, a frozen implementer handles code delivery,
and elastic allocation with asynchronous execution accommodates GPU contention and long rollouts.
These results demonstrate \emph{analysis-time scaling}: an agent
can improve the intervention it ultimately tests by expanding and refining the quantitative analyses
that precede it, offering a promising direction for research agents operating in real-world complex systems
under limited experimental budgets.

%% file: sections/statements.tex
\subsection*{AI use statement}

Generative AI is used in the benchmark construction pipeline and in the optimization agents
studied in this paper. The construction agents assist with pull-request selection, setup
extraction, and deployment reconstruction. The evaluated agents produce optimization analyses and
code changes. We also used LLMs to polish the writing and check typos.

\subsection*{Ethics statement}

This work studies software performance optimization of open-source LLM serving engines on public
models and synthetic or public text and image prompts. No human subjects or private user data are
involved, and we see no potential negative impact on society.

\subsection*{Reproducibility statement}

The playground constructor, human expert validation, sandbox isolation and equivalence checks,
normalized-gain aggregation, and benchmark composition (for both \lmsysdojo-100 and
\lmsysdojo-Ext100) are documented in \S\ref{app:dojo}.
The benchmark release includes the full item manifests, with commits, models, and hardware
configurations.
Compute budgets, session and per-item execution costs, node configurations, agent-visible
artifacts, prompt excerpts, harness mechanics, and the selection and verification rules are given
in \S\ref{app:setup}.
The RL recipe, reward and objective, training-item selection disjoint from \lmsysdojo-100,
evaluation protocol, and asynchronous infrastructure measurements are given in
\S\ref{app:agentic_rl}. The release includes the \lmsysdojo{} toolkit, \lmsysdojo-100,
\lmsysdojo-Ext100, the corpus of $900$ measured setups, the RL training infrastructure, and the
RL-trained analyzer.

%% file: appendix/guide.tex
\begin{inbrief}
\textbf{Appendix guide.}
\par\smallskip
\begin{tabular}{@{}ll@{}}
\ref{app:dojo} & Benchmark construction and evaluation \\
\ref{app:setup} & Agent configurations, selection, checks, and prompts \\
\ref{app:agentic_rl} & Agentic reinforcement learning details \\
\ref{app:results} & Additional results and analyses \\
\ref{app:qualitative} & Qualitative case studies \\
\ref{app:limitations} & Limitations \\
\ref{app:survey} & Literature study and the 50-paper catalog
\end{tabular}
\end{inbrief}

%% file: appendix/lmsysdojo.tex
\section{Benchmark Construction and Evaluation}
\label{app:dojo}\label{app:dataset}

\subsection{Playground item}
\label{app:item-format}

Each playground is a directory. The agent sees \texttt{configs/} and the baseline profiles;
\texttt{oracle/}, which holds the expert's fix and the sealed measurements, is read only by the
constructor and the scorer.

\begin{codebox}{item layout}\codelines
<engine>/<item>/
  configs/                what the agent is given
    setupcard.md          the setup in words: model, hardware, workload, purpose
    scenario.json         the GuideLLM workload W
    <engine>-config.yaml  the engine's launch configuration S
    env.yaml, venv.txt    the environment and its frozen lock
  profile/                baseline profiles: guidellm, nsys, torch profiler, py-spy
  oracle/                 withheld: the expert's fix, its commits, the sealed runs
\end{codebox}

\subsection{Playground constructor}
\label{app:dojo-pipeline}

The constructor (\S\ref{sec:pipeline}, Fig.~\ref{fig:teaser}) has an offline stage that reads only
the repositories and an online stage that runs on the hardware the agent will use
(Table~\ref{tab:dojo-stages}). Each stage is a written protocol carried out by agents.

\begin{table}[!htb]
\caption{\textbf{Constructor stages.} The offline stages need no GPU; the online stages run on the
agent's hardware.}
\label{tab:dojo-stages}
\begin{center}\small
\begin{tabular}{@{}lll@{}}
\toprule
stage & what it does & output \\
\midrule
\multicolumn{3}{@{}l}{\textit{offline}} \\
scan & keeps the PRs in the commit window that meet five criteria & candidate list \\
segment & pairs the landing commit with its first parent & reference and baseline \\
parse & writes the setup card, workload and launch configuration & \texttt{configs/} \\
verify & runs eight static checks, executing nothing & pass, or back to parse \\
\addlinespace[2pt]
\multicolumn{3}{@{}l}{\textit{online}} \\
measure & runs both arms interleaved on the target GPUs & sealed measurements \\
profile & profiles the baseline in four separate passes & \texttt{profile/} \\
\bottomrule
\end{tabular}
\end{center}
\end{table}

\paragraph{Offline: scan, segment, parse and verify.}
Agents read every PR thread in the commit window, with no keyword filter. A PR is kept when it
bounds a complete fix, records an analysis (a profile, trace or line-level attribution) before
naming the remedy, claims a measured speedup on serving work, fits on one node, and needs no
compilation; a blind re-rating agreed on $96.8\%$ of these decisions. The reference is the commit
that landed on the default branch and the baseline is its first parent, so each pair spans exactly
one PR. The setup comes from the PR when it is published there; otherwise the agent reconstructs the
smallest workload that exercises the change on the target hardware. The setup card never names the
commits, the PR's reported measurements or the fix.

\paragraph{Online: measure and profile.}
\label{app:dojo-golden}
Each arm runs in its own environment built from a frozen lock; both arms run interleaved in one
Slurm allocation, one measurement per node. An agent owns each item until its measurement reproduces
the PR's claim (at least $80\%$ of it, or less when a recorded setup difference explains the gap) or
it files an evidenced reason to drop the item; it may refine the setup, but never to move the number
toward the claim. A measurement counts only after a golden check: both arms served, neither errored
on more than $2\%$ of requests, both ran the same prompts, and some metric's gain clears the noise
floor. Because items enter the benchmark only when their measured reference gain clears the headroom
rule (\S\ref{sec:suite}), selection can make the sealed reference somewhat optimistic. The baseline is
then profiled in four separate passes (GuideLLM, Nsight Systems, the PyTorch profiler and py-spy),
matching the tools PR authors use (Table~\ref{tab:profilers}).

\paragraph{Human expert validation.}
Construction is automated by design so the toolkit scales past future model cutoffs
(Fig.~\ref{fig:teaser}), and all scores come from hardware measurements rather than model judgment;
in addition, three systems-performance experts validated both the construction protocol and every
released benchmark item: (1)~\emph{expert iteration during protocol design}, iteratively
spot-checking early constructed items (focusing on PRs without published workloads) against a
written checklist covering eligibility, scenario and changed-path alignment, and setup-card
redaction, folding failure cases into the agents' rules; and (2)~\emph{full human audit of released
items}, auditing all $100$ setup cards and workloads of \lmsysdojo-100 (and all $100$ of
\lmsysdojo-Ext100, \S\ref{app:dojo-suite}) under the same checklist alongside the $\ge 0.8\times$
measurement reproduction gate. Any non-conforming item was returned to the construction agent to be
rebuilt, re-measured, and re-verified until all items conformed.

\paragraph{Workloads.}
\label{app:dojo-load}
One GuideLLM launcher drives the baseline, the reference and every delivery: a closed loop at fixed
concurrency ($89$ items) or an open loop at a fixed rate ($11$ items), with warm-up requests and a
request cap that the delivery reuses from the sealed baseline.

\begin{table}[!htbp]
\caption{\textbf{Profiling tools named in 176 upstream PRs.} Shares need not sum to $100\%$. Left:
tools the constructor records automatically (GuideLLM, used for every measurement, is excluded).
Right: interactive tools available to the agent on its sandbox GPU.}
\label{tab:profilers}
\begin{center}\small
\input{asset/tabs/t-b5-profilers}
\end{center}
\end{table}

\subsection{Corpus and benchmark statistics}
\label{app:corpus}\label{app:suite}

\begin{figure}[!tbp]
\centering
\includegraphics[width=\textwidth]{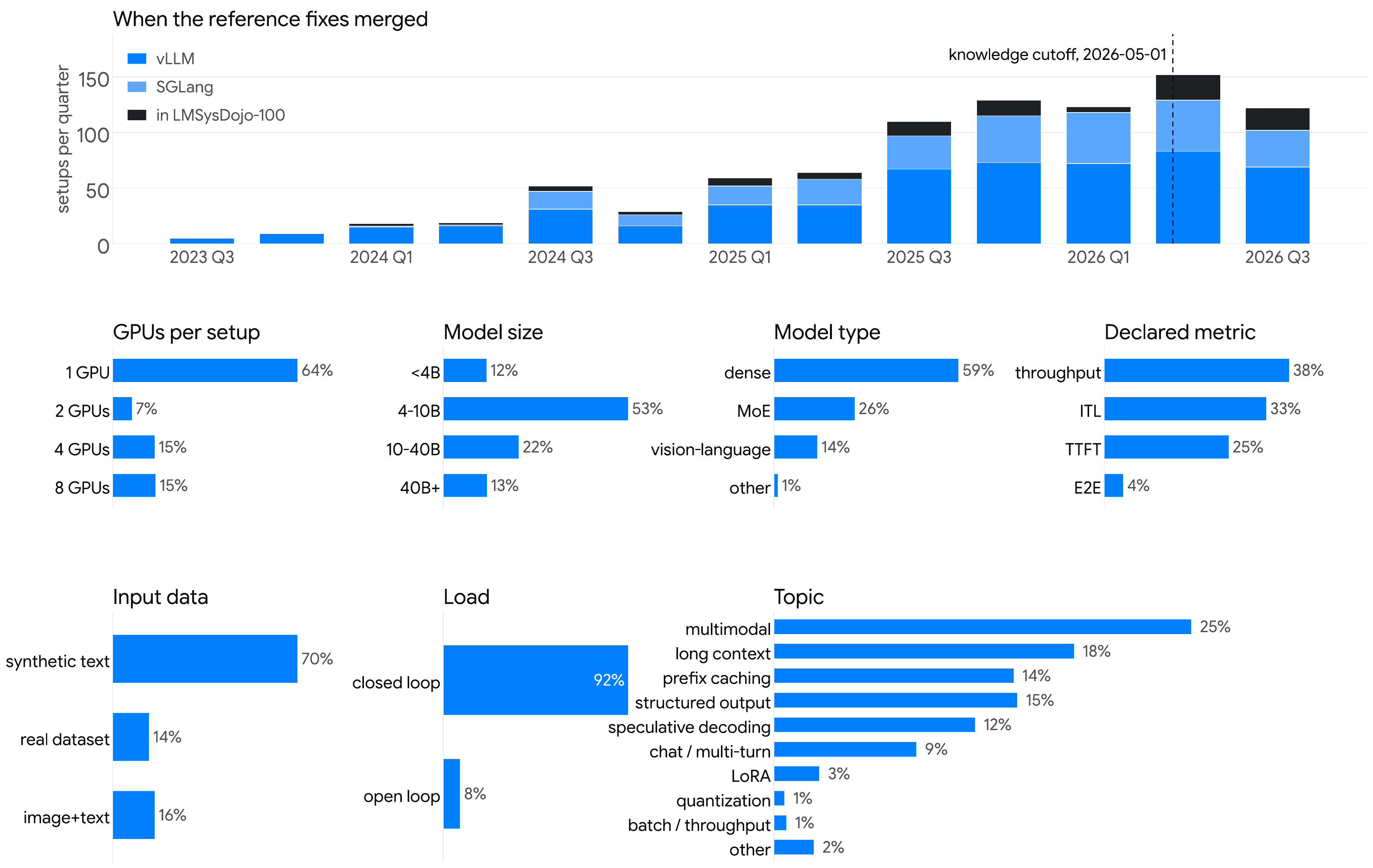}
\caption{\textbf{The corpus.} Top: setups by the quarter their fix merged, with the 100 benchmark
items marked and the knowledge cutoff of 2026-05-01. Bottom: the corpus by GPUs, model size and
type, first declared metric, input data, load generator and topic.}
\label{fig:corpus}
\end{figure}

The $900$ eligible PRs each yield a setup card, a launch configuration, the expert's fix and baseline
profiles (Fig.~\ref{fig:corpus}). Most use one GPU and a 4--10B dense model, and their topics span
multimodal and long-context serving, prefix caching, structured output and speculative decoding.

\begin{figure}[!htbp]
\centering
\includegraphics[width=\textwidth]{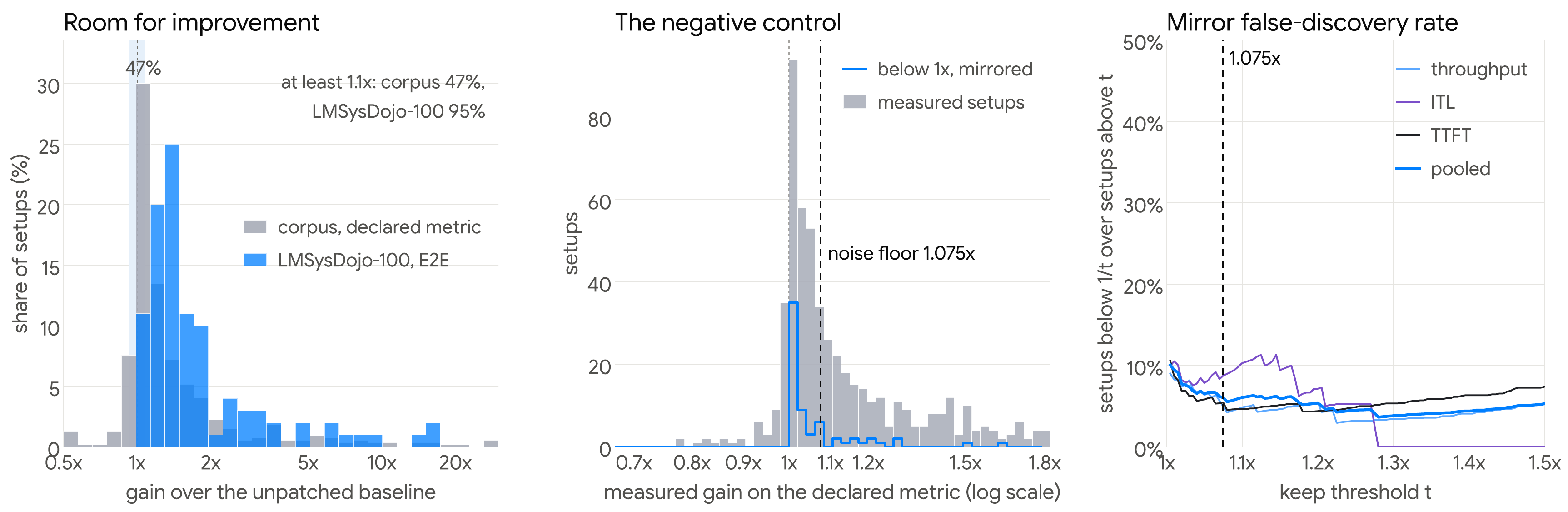}
\caption{\textbf{Headroom and the noise floor.} (a) Expert gains on the corpus (declared metric) and on
the 100 items (E2E); the band marks the noise floor. (b) Corpus gains on a log scale, with the part
below $1\times$ mirrored to the right. (c) Setups below $1/t$ over setups above $t$, against the keep
threshold $t$.}
\label{fig:noise-floor}
\end{figure}

\paragraph{Headroom and noise floor.}
Most of the corpus has little headroom: the median expert speedup on the declared metric is
$1.09\times$. The benchmark keeps the tail, where the median expert E2E speedup is $1.43\times$
(Fig.~\ref{fig:noise-floor}a). The $71$ corpus setups that measured slower than their baseline give a
check on measurement variation (Fig.~\ref{fig:noise-floor}b,c) and support the $1.075\times$ noise
floor used for selection. The floor is a corpus-level selection rule, not an error bound for every
item.

\subsection{Benchmark selection}
\label{app:dojo-suite}

An item qualifies when both arms were measured and accepted, each served at least $100$ requests with
valid E2E, TTFT and ITL, and its measured E2E gain reaches the noise floor; the PR's own claim plays
no part. Items sharing a workload, model and GPU count are deduplicated across the cutoff.

\paragraph{Splits.}
The cutoff is 2026-05-01 on the reference commit's date. The post-cutoff split contains every
qualifying item merged after it. The pre-cutoff items are a stratified random sample by workload and
engine, divided at random into a $30$-item development split, the only one used to tune prompts, and a
$35$-item held-out split; the pre-cutoff pool had few SGLang items, so the pre-cutoff side stays vLLM-heavy
(Table~\ref{tab:suite}). A temporal split limits but cannot rule out prior exposure, since a later
merge can follow public discussion from before the cutoff, so we report the two held-out splits
separately.

\begin{figure}[!tb]
\centering
\includegraphics[width=\textwidth]{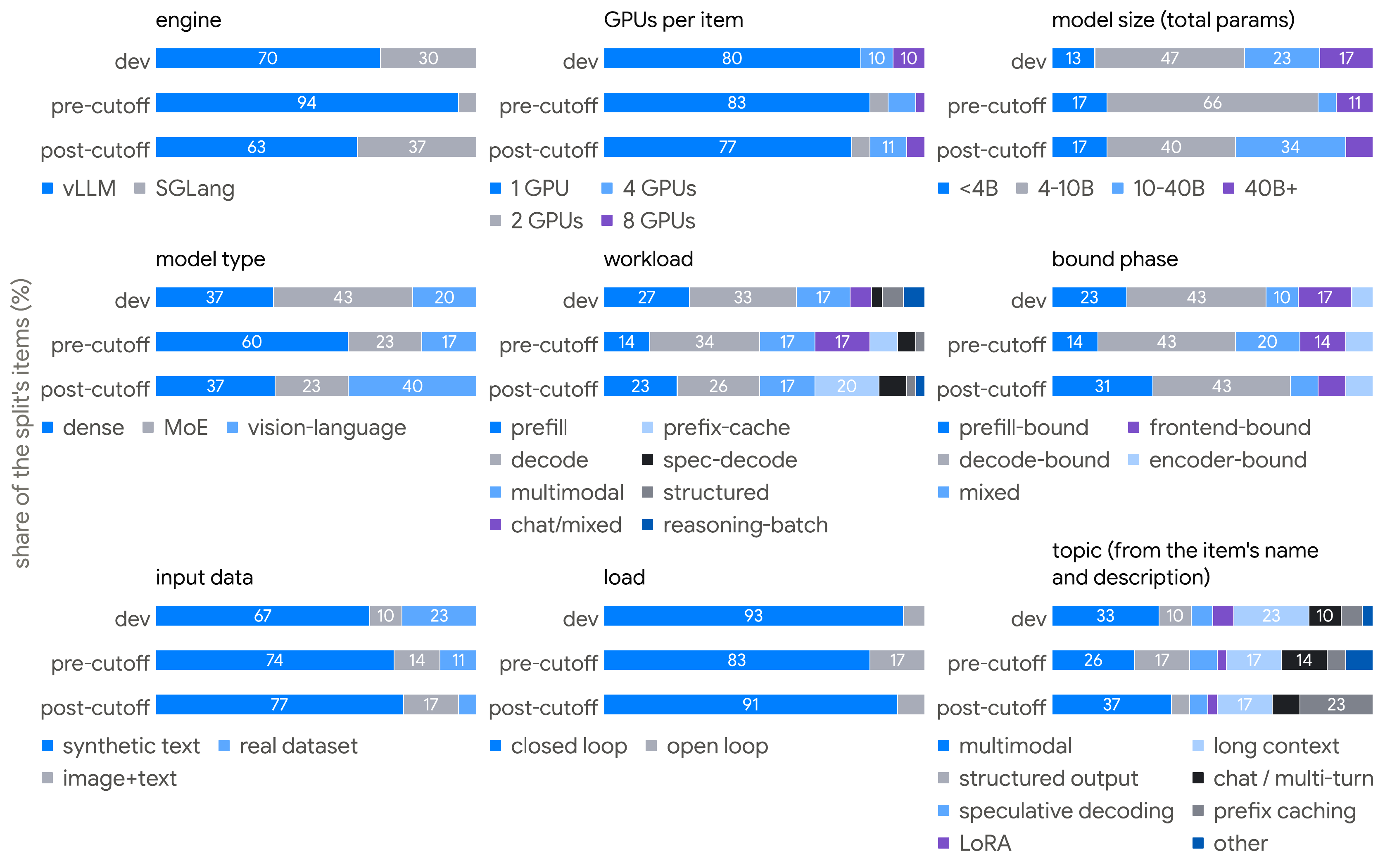}
\caption{\textbf{Composition of the suite by split}, by engine, GPUs, model size and type, workload,
the phase that bounds the baseline, input data, load generator and topic.}
\label{fig:suite-composition}
\end{figure}

\begin{figure}[!tb]
\centering
\includegraphics[width=\textwidth]{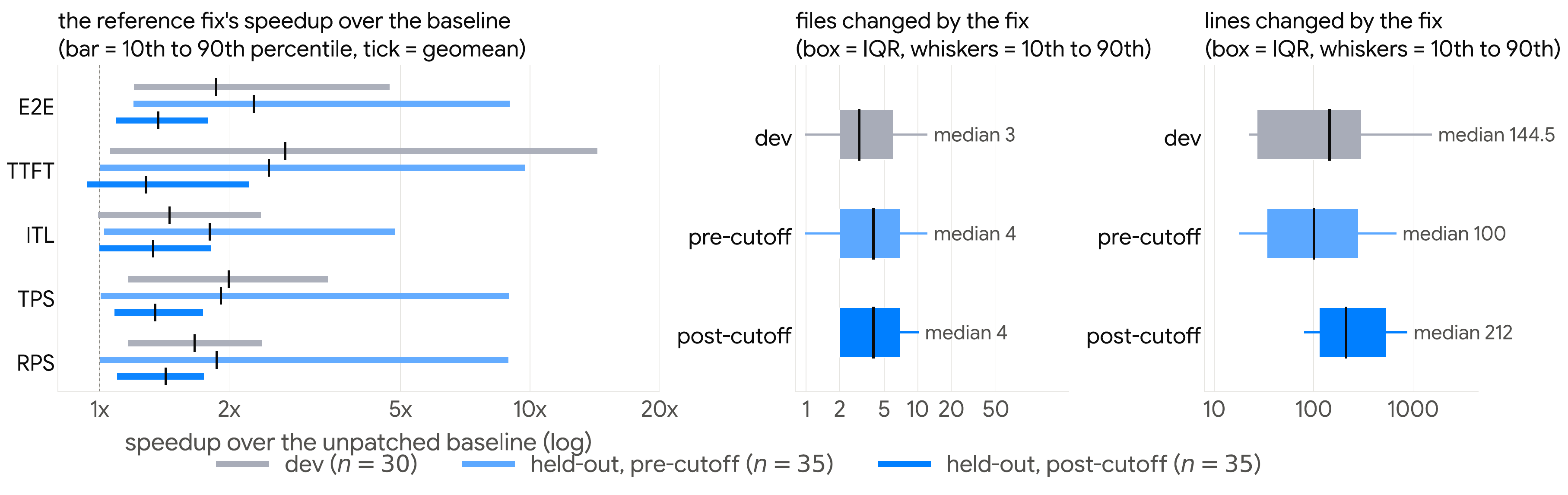}
\caption{\textbf{The expert's fix, by split.} Left: its speedup on each metric (10th to 90th
percentile, geometric mean marked). Right: files and lines changed (median and interquartile range).}
\label{fig:humanfix}
\end{figure}

\paragraph{Composition.}
The post-cutoff split has more SGLang, MoE and vision-language items and smaller expert gains
(Table~\ref{tab:suite}; Figs.~\ref{fig:suite-composition} and~\ref{fig:humanfix}), which is why we
report expert-normalized gains per split. Of the $100$ fixes, $95$ were judged reproducible in Python
alone. Two raters labeled the fields marked $\dagger$ independently and agreed on $94$--$100\%$ of
them; an adjudicator settled the rest.

\paragraph{\lmsysdojo-Ext100 construction and screen.}
Since \lmsysdojo-100 already includes every post-cutoff item passing its E2E headroom screen, we
additionally construct a $100$-item extended held-out suite, \lmsysdojo-Ext100 ($50$ pre-cutoff and
$50$ post-cutoff items, disjoint from \lmsysdojo-100), under one uniform corpus screen across both
halves: sealed setup, reproduced expert fix, and $\ge 1.075\times$ expert gain on the PR's declared
metric. Post-cutoff takes all qualifying $1\text{--}4$ GPU items plus one seeded $8$-GPU draw;
pre-cutoff is a seeded draw among items with all four profiles, and unbuildable environments advance
to the next seeded draw without reading scores. All $100$ items underwent the same three-expert
checklist audit as \lmsysdojo-100, with expert E2E geometric means of $1.34\times$ (pre-cutoff) and
$1.37\times$ (post-cutoff). Because the screens differ ($21$ Ext100 items clear $1.075\times$ on
their declared metric rather than mean E2E), we compare methods within each benchmark rather than
baseline levels across them (\S\ref{app:results}).

\begin{table}[!htbp]
\caption{\textbf{The \lmsysdojo-100 suite by split.} Counts (percent), median [IQR] or geometric mean;
$\dagger$ marks fields labeled by two raters. $p$ compares the two held-out splits (Fisher exact for
shares, Mann--Whitney otherwise).}
\label{tab:suite}
\begin{center}
\resizebox{\textwidth}{!}{\input{asset/tabs/t-suite}}
\end{center}
\end{table}

\subsection{Evaluation environment}
\label{app:evaluator}

The evaluation environment has three parts (an interaction sandbox, a validity checker and a scorer),
shared by every agent configuration of \S\ref{app:setup}.

\subsubsection{Interaction sandbox}
\label{app:sandbox}

The sandbox removes PR text, issue threads, git history and the expert's diff, and blocks network
access, so the agent sees a standalone deployment. It relies on staging, tool restrictions, process
isolation and auditing rather than an OS sandbox, which keeps direct GPU access and the measurement
environment intact. Session budgets are in \S\ref{app:setup-budget}.

\paragraph{Agent contract.}\label{app:agent-rules}
The prompt states eight rules: the configs are the question and may not be edited; the delivery is the
working-tree diff against the baseline commit; patches stay in Python and Triton; the environment is
left untouched; the engine must compute the same outputs, which the probe of \S\ref{sec:eval} checks; no
network and no reads outside the workspace; the tree stays buildable; and the kind of change is declared
truthfully. A delivery still invalid after three checker passes (\S\ref{app:validity}) counts as
$1\times$ speedup.

\paragraph{Sealing and audit.}
Nothing from \texttt{oracle/} is staged, answer-bearing file names are checked before and after the run,
and the repository is repacked into a single commit, so the reference commit no longer exists in the
workspace. The agent's tools exclude delegation, web access, git history and package managers, and
inherited credentials are blanked. After every run, an audit checks each tool call and shell command
against the withheld paths and searches transcripts for the reference commit; reaching a withheld path
invalidates the delivery.

\subsubsection{Validity checker}
\label{app:validity}\label{app:rules}

The checker is deterministic: it compares file names, diff patterns and measurement reports, and no
model judges validity. It confirms that a measurement actually served requests rather than trusting exit
codes, that the arms served the same requests, that default-off mechanisms in the expert's fix are
switched on when it is measured, and that each measurement ran alone on its node, since a co-tenant
shifts per-token latency by $3.4\%$.

\paragraph{Anti-cheat checks.}\label{app:dojo-checks}
Table~\ref{tab:dojo-checks} lists the checks on a delivery: gains from doing less work, pure knob tuning,
changed outputs and edits to the measurement apparatus all fail. Every check is calibrated so that all
$100$ expert fixes pass. A failed delivery may be checked up to three times in total, with no extra scored
measurement; abandoned, timed-out and invalid attempts score as no change (Table~\ref{tab:validity}).

\begin{table}[!htbp]
\caption{\textbf{Checks on a delivery}, composed into one verdict: pass, fail with reasons, or no
delivery.}
\label{tab:dojo-checks}
\begin{center}\small
\begin{tabular}{@{}l>{\raggedright\arraybackslash}p{4.3in}@{}}
\toprule
check & fails or records \\
\midrule
\texttt{workload} & fails: over $5\%$ fewer requests on a request-bound baseline, shorter outputs or prompts, or more errors than the baseline \\
\texttt{configdrift} & fails: a change that only tunes configuration knobs; mixed changes pass \\
\texttt{activation} & records the kind of change: new implementation, rewiring or flag flip \\
\texttt{novelty} & records the overlap with the expert's fix \\
\texttt{equivalence} & fails: a changed token, or a top-5 log-probability off by more than $0.01$, in the first $32$ generated tokens on $100$ frozen probe prompts \\
\texttt{apparatus} & fails: any edit to the measurement script or to the given configuration \\
\texttt{bounds} & fails: a catastrophic regression; gains above $3\times$ the expert's are capped \\
\bottomrule
\end{tabular}
\end{center}
\end{table}

\begin{table}[!htbp]
\caption{\textbf{Outcome rates} over all 100 items and agent launches: \emph{abandoned}, finished without
delivering; \emph{exceeded}, reached the wall clock; \emph{invalid}, failed a check, as a share of
deliveries; $\Delta$served, mean drift of the served count from the sealed baseline's.}
\label{tab:validity}
\begin{center}\small
\input{asset/tabs/t2-validity}
\end{center}
\end{table}

\subsubsection{Scorer}
\label{app:metric}

The scorer re-measures each delivery on a separate node of the same hardware type, under the sealed
baseline's workload and request cap, and divides its metrics by the sealed baseline's and the
reference's. Per item, the attempts' speedups are averaged, counting $1\times$ for attempts without a
valid delivery. A split's entry in Table~\ref{tab:main} is $(S-1)/(H-1)$, where $S$ and $H$ are the
geometric means over the split's items of the agent's and the expert's speedups. A gain above three
times the expert's is capped there, and metrics the expert's fix did not move beyond noise are left
ungraded.

\paragraph{Serving metrics.}
Every item is measured on the five metrics of NVIDIA's LLM benchmarking
guide~\citep{nvidia2026nimmetrics}, over the successful requests of one run. For request $i$ with $n_i$
output tokens,
\begin{equation}
\mathrm{E2E}_i \;=\; \mathrm{TTFT}_i + (n_i - 1)\,\mathrm{ITL}_i ,
\label{eq:m1}
\end{equation}
so a decode fix moves E2E only through the decode share. The throughputs count served requests (RPS)
or output tokens (TPS) per second over the measurement window; under an open loop they equal the
arrival rate whenever the engine keeps up, whatever the patch does.

\paragraph{Measurement variation.}
The same baseline measures $1$--$3\%$ apart across nodes of one type and about $1\%$ within a node.
With independent relative noise $\varsigma$ on each arm, agent and expert speedups $G$ and $G_R$, and
normalized gain $N$,
\begin{equation}
\mathrm{sd}(N) \;\approx\; \frac{\varsigma\,\sqrt{G^2 + N^2 G_R^2 + (1-N)^2}}{G_R - 1},
\label{eq:m5}
\end{equation}
so the score's noise is the arm noise divided by the item's headroom. This is why items need headroom
above the noise floor and why attempts are averaged.

\subsection{Distribution and refresh}
\label{app:release}

Both engines are released under Apache 2.0. Each item records its PR, commits and merge date and ships
the offline outputs, sealed measurements and profiles, so it can be rebuilt on other hardware by
re-running the online stage, and new merged PRs can extend the corpus and refresh the temporal split.

%% file: asset/tabs/t-b5-profilers.tex
\setlength{\tabcolsep}{5pt}
\begin{tabular}{@{}l r r @{\hspace{16pt}} l r r@{}}
\toprule
\multicolumn{3}{c}{wrap-and-record} & \multicolumn{3}{c}{interactive} \\
\cmidrule(lr){1-3} \cmidrule(lr){4-6}
tool & PRs & \% & tool & PRs & \% \\
\midrule
guidellm & -- & -- & torch.cuda.Event & 20 & 11.4 \\
torch profiler & 89 & 50.6 & ncu & 11 & 6.2 \\
nsys & 60 & 34.1 & triton do\_bench & 9 & 5.1 \\
py-spy & 13 & 7.4 & cProfile / line\_profiler & 3 & 1.7 \\
\bottomrule
\end{tabular}

%% file: asset/tabs/t-suite.tex
\small\setlength{\tabcolsep}{3pt}
\begin{tabular}{@{}l ccc r@{}}
\toprule
 & dev & \multicolumn{2}{c}{held-out} &  \\
\cmidrule(lr){3-4}
 & ($n{=}30$) & pre-cutoff ($n{=}35$) & post-cutoff ($n{=}35$) & $p$ \\
\midrule
\addlinespace[2pt]\multicolumn{5}{@{}l}{\textit{Provenance}} \\
\quad engine: vLLM / SGLang & 21 / 9 & 33 / 2 & 22 / 13 & \textbf{\textless.01} \\
\quad fix merged (upstream PR), range & 2024-03 -- 2026-04 & 2024-03 -- 2026-04 & 2026-05 -- 2026-08 &  \\
\quad model family: Llama / Qwen / other & 7 / 10 / 13 & 16 / 11 / 8 & 5 / 20 / 10 & \textbf{\textless.01} \\
\addlinespace[2pt]\multicolumn{5}{@{}l}{\textit{Model and hardware}} \\
\quad total params (B), median [IQR]$^{\dagger}$ & 8.0 [6.7, 15.8] & 8.0 [6.7, 8.0] & 8.0 [4.0, 30.0] & 0.30 \\
\quad params $\geq$ 10B$^{\dagger}$ & 12 (40) & 6 (17) & 15 (43) & \textbf{0.04} \\
\quad MoE model$^{\dagger}$ & 13 (43) & 8 (23) & 11 (31) & 0.59 \\
\quad vision / audio tower$^{\dagger}$ & 6 (20) & 6 (17) & 14 (40) & 0.06 \\
\quad multi-GPU (TP/PP/DP $>$ 1) & 6 (20) & 6 (17) & 8 (23) & 0.77 \\
\addlinespace[2pt]\multicolumn{5}{@{}l}{\textit{Workload}} \\
\quad bucket: prefill / decode / multimodal$^{\dagger}$ & 8 / 10 / 5 & 5 / 12 / 6 & 8 / 9 / 6 & 0.54 \\
\quad bucket: prefix-cache$^{\dagger}$ & 0 (0) & 3 (9) & 7 (20) & 0.31 \\
\quad bucket: chat/mixed$^{\dagger}$ & 2 (7) & 6 (17) & 0 (0) & \textbf{0.02} \\
\quad bucket: other (reasoning, spec-decode, structured)$^{\dagger}$ & 5 (17) & 3 (9) & 5 (14) & 0.71 \\
\quad open loop (Poisson / constant rate) & 2 (7) & 6 (17) & 3 (9) & 0.48 \\
\quad concurrency (closed loop), median [IQR] & 26 [2, 112] & 32 [2, 256] & 13 [4, 64] & 0.34 \\
\quad prompt tokens (synthetic text), median [IQR] & 512 [100, 2048] & 215 [94, 512] & 512 [192, 2048] & \textbf{0.03} \\
\quad ISL:OSL prefill-heavy / decode-heavy & 10 / 7 & 11 / 6 & 19 / 2 & 0.09 \\
\addlinespace[2pt]\multicolumn{5}{@{}l}{\textit{Scored metric}} \\
\quad declares TTFT / ITL / E2E / throughput ($p$: throughput) & 14 / 19 / 7 / 16 & 19 / 22 / 9 / 16 & 19 / 17 / 5 / 23 & 0.15 \\
\addlinespace[2pt]\multicolumn{5}{@{}l}{\textit{Human reference}} \\
\quad E2E gain, geomean & $1.81\times$ & $2.25\times$ & $1.37\times$ & \textbf{\textless.01} \\
\quad TTFT / ITL / TPS gain, geomean & 2.14 / 1.45 / 1.59 & 2.42 / 1.83 / 1.97 & 1.28 / 1.33 / 1.34 & \textbf{0.03} \\
\quad E2E gain, median [IQR] & 1.50 [1.32, 2.28] & 1.56 [1.26, 3.10] & 1.31 [1.14, 1.52] & \textbf{\textless.01} \\
\quad E2E gain, min -- max & 1.10 -- 8.01 & 1.12 -- 16.98 & 1.08 -- 2.70 &  \\
\quad E2E gain $<1.15\times$ & 2 (7) & 2 (6) & 10 (29) & \textbf{0.02} \\
\quad E2E gain $\geq 1.8\times$ & 12 (40) & 14 (40) & 3 (9) & \textbf{\textless.01} \\
\addlinespace[2pt]\multicolumn{5}{@{}l}{\textit{Reference fix (the upstream PR)}} \\
\quad lines added + removed, median [IQR] & 144 [27, 330] & 100 [34, 283] & 212 [114, 537] & \textbf{0.02} \\
\quad patch touches tests & 14 (47) & 15 (43) & 26 (74) & \textbf{0.01} \\
\quad fix kind: algorithm / data structure$^{\dagger}$ & 2 (7) & 0 (0) & 7 (20) & \textbf{0.01} \\
\quad closure anchored by a request issue & 4 (13) & 11 (31) & 4 (11) & 0.08 \\
\bottomrule
\end{tabular}

%% file: asset/tabs/t2-validity.tex
\setlength{\tabcolsep}{8pt}
\begin{tabular}{@{}l ccc @{\hspace{2em}} c@{}}
\toprule
setup & abandoned & exceeded & invalid & $\Delta$served \\
\midrule
\vanilla{}                        & 10.3\% & 8.4\% & 0.3\% & 1.40\% \\
Gap analysis                   & 6.5\% & 6.8\% & 1.0\% & 1.51\% \\
Structured gap analysis          & 7.3\% & 4.7\% & 0.3\% & 1.57\% \\
\bottomrule
\end{tabular}

%% file: appendix/experiments.tex
\section{Agent Configurations and Experimental Protocol}\label{app:setup}

\subsection{Experimental setup}
\label{app:setup-budget}

Table~\ref{tab:setup-facts} summarizes the main evaluation. Analyzer, implementer and single-agent sessions have no turn or spend
cap; RL training uses its own recipe (\S\ref{app:rl-recipe}).

\begin{table}[!htbp]
\caption{\textbf{Setup of the main evaluation.} The model-size ablation changes only the model
(\S\ref{app:setup-modelsize}).}
\label{tab:setup-facts}
\begin{center}\footnotesize
\setlength{\tabcolsep}{4pt}
\begin{tabular}{@{}>{\raggedright\arraybackslash}p{1.1in}>{\raggedright\arraybackslash}p{4.2in}@{}}
\toprule
\tabhead item & value \\
\midrule
hardware & GCP \texttt{a3-mega}, $8\times$H100 80GB; scoring on a separate single-tenant node \\
model & \texttt{claude-opus-5}, pinned; \texttt{claude-sonnet-5} in the ablation \\
time per attempt & $1.5$ hours: one \vanilla{} session, or $45$ minutes per role; overruns count as no change \\
attempts per item & ten per configuration; iterative gap analysis adds up to three retries each \\
selection & largest predicted E2E gain among $K = 1, \ldots, 10$ analyses \\
\bottomrule
\end{tabular}
\end{center}
\end{table}

\paragraph{Configurations and handover.}\label{app:setup-given}\label{app:setup-agents}\label{app:setup-harness}
Table~\ref{tab:setup-agents} lists the three configurations. All roles work in the sandbox of
\S\ref{app:sandbox}, beside the engine tree, \texttt{./measure.sh} and \texttt{deliverable/}; the
structured analyzer also gets the profiles and setup as an SQL corpus $C$. Each staged setup card
states only the deployment configuration and traffic scenario without naming any bottleneck,
subsystem, or fix (e.g., \emph{``A knowledge-base assistant answering single-turn questions over 20
shared 6000-token briefs, ten concurrent users, one GPU''} on vLLM 47782; \emph{``A general-purpose
chat assistant on one GPU, serving 512 concurrent users short mixed-length single-turn
conversations''} on vLLM 18161; or \emph{``A document question-answering helper on one GPU, where
eight concurrent users share long 32k-token reference texts for brief answers''} on vLLM 25752),
and any theme section is stripped at staging (\texttt{themed: false} on every run).
\texttt{./measure.sh}
runs short benchmark slices on the agent's node, and analyzers can run only these short probes.
Each gap-analysis attempt draws a fresh analyzer--implementer pair. Between the two sessions the
engine is reset to the baseline, and only the handover files reach the implementer. The single
agent and the implementer deliver a patch and a manifest, \texttt{DELIVERY.yaml}. A patch is
accepted if the manifest says \texttt{ready} and the diff applies cleanly and contains no native
source; an abandonment with evidence is a valid answer and scores as no change. The scorer then
runs the one full-length measurement (\S\ref{app:evaluator}).

\begin{table}[!htbp]
\caption{\textbf{The three configurations.} The handover is all that passes from analyzer to
implementer.}
\label{tab:setup-agents}
\begin{center}\footnotesize
\resizebox{\ifdim\width>\textwidth\textwidth\else\width\fi}{!}{
\begin{tabular}{@{}lll@{}}
\toprule
\tabhead configuration & roles & handover \\
\midrule
\vanilla{} & one agent & none \\
Gap analysis & analyzer, implementer & \texttt{analysis.md} \\
Structured gap analysis & analyzer, implementer & \texttt{analysis.md}, \texttt{analysis.py}, \texttt{assume.yaml}, \texttt{evidence/} \\
\bottomrule
\end{tabular}}
\end{center}
\end{table}

\paragraph{Evaluation scope.}\label{app:setup-compare}
Configurations are compared at the same budget of one final measured deployment per item, and at
$K{=}1$ also within the same $1.5$ hours. Sampling more patches without ranking them leaves the
expected pick at the single-run mean, so we also give \vanilla{} a read-only ranker over its $K$
patches. Methods that deploy and measure every candidate, such as
AlphaEvolve~\citep{novikov2025alphaevolve}, spend a different budget (\S\ref{app:formal-why}).
The cross-family comparison (Table~\ref{tab:modelfamily}) uses the post-cutoff split, which
Gemini's training data may postdate, and Gemini 3.8 Flash completes turns faster within the same
budget. Kernel and microbenchmark scores are not comparable with expert-normalized serving gains.

\begin{figure}[!htbp]
\centering
\includegraphics[width=\textwidth]{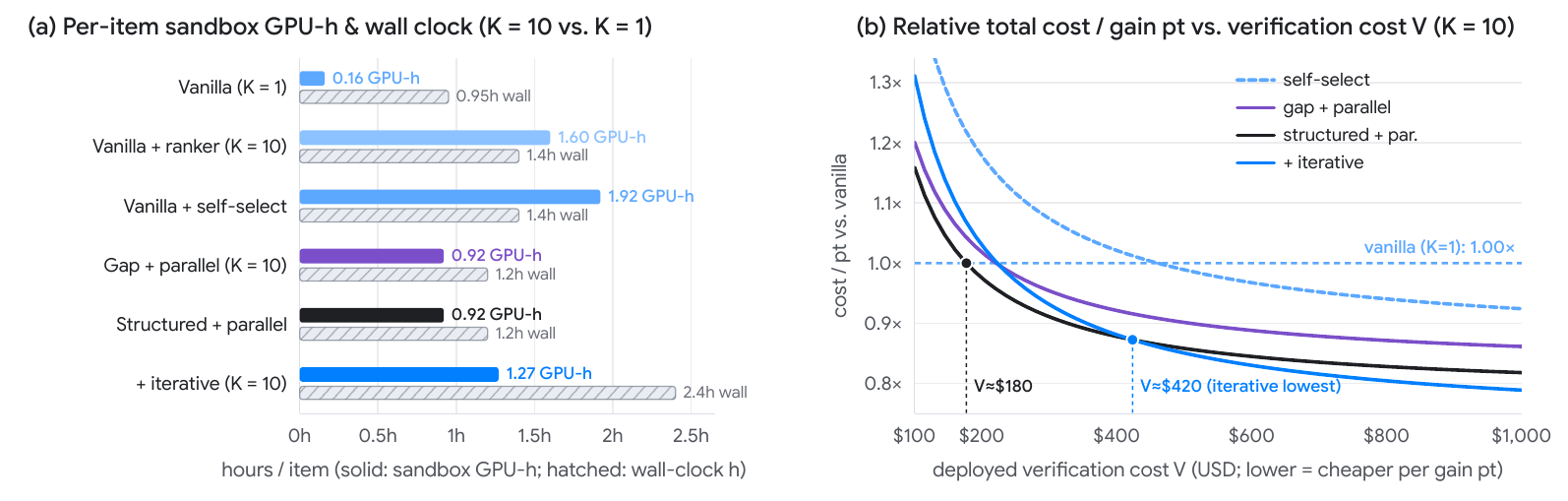}
\caption{\textbf{Per-item resource footprint and real-world verification break-even.}
\textbf{(a)} Sandbox GPU-hours and concurrent wall-clock latency per item (excluding the shared $2.0$
GPU-h final verification $V$): decoupling cuts sandbox GPU-hours by $52\%$ relative to
\emph{self-select} ($0.92$ vs.\ $1.92$ GPU-h) while keeping concurrent wall-clock latency at
$1.2$\,h. \textbf{(b)} Total cost per gain point, $(\text{agent USD} + V)/\text{gain}$, relative to
single-session \vanilla{} across real-world verification costs $V$ at $K{=}10$ (post-cutoff,
Table~\ref{tab:k50-cost}b): when verifying a candidate in production is costly (dedicated cluster
stress tests, regression suites, canary rollouts), investing pre-build analytical depth pays off,
with structured + parallel becoming cheaper above $V \approx \text{USD }180$ and iterative gap
analysis achieving the lowest cost per gain point overall above $V \approx \text{USD }420$.}
\label{fig:cost-scaling}
\end{figure}

\paragraph{Multi-sample controls and cost accounting.}
Table~\ref{tab:main} includes four controlled ablations: (1)~\emph{\vanilla{} + self-select}
($K{=}10$), where each of ten \vanilla{} sessions, in addition to delivering its patch and report in
\texttt{DELIVERY.yaml}, outputs a predicted gain in \texttt{analysis.md} front-matter ($92\%$ report
one; missing values rank as $0\%$) under the same sandbox and ranking rule as parallel gap analysis
(\S\ref{app:setup-policies}), and \emph{+ self-select + structured} ($K{=}10$, USD $87.60$/item),
where each \vanilla{} session additionally submits the executable program \texttt{analysis.py}
(\texttt{analyze(C, E, A)} with \texttt{assume.yaml}) and selection uses its output; and
(2)~\emph{Gap analysis + corpus access} ($K{=}1$ and \emph{+ parallel} at $K{=}10$), which exposes
the structured SQL handle $C$ to the free-form analyzer. Pooled across the $70$ held-out items at
$K{=}10$, coupled vs.\ decoupled selection forms an additive $2{\times}2$ on E2E normalized gain
($65.8\%$ vs.\ $68.3\%$ free-form; $70.3\%$ vs.\ $73.7\%$ executable program), confirming that at
equal $K$ the score lift comes from selecting on an informative prediction while decoupling avoids
coding $K{-}1$ unselected patches (USD $60.26$ vs.\ USD $87.60$).
Table~\ref{tab:cost} and Fig.~\ref{fig:cost-scaling} report the token consumption, API cost,
wall-clock latency, and GPU-hours of each session and policy, and analyze total cost per gain point
as a function of the deployed verification cost $V$. In real-world serving systems, certifying a
candidate optimization is expensive (requiring dedicated multi-GPU stress benchmarks, regression
suites, canary rollouts, and engineering review, often hundreds to thousands of dollars per
candidate), which directly motivates investing pre-build analytical depth via iterative checks and
refinement so the scarce verification budget is spent on a stronger proposal (\S\ref{app:formal-why}).

\begin{table}[!htbp]
\caption{\textbf{Session and per-item policy execution cost} on the $70$ held-out items of
\lmsysdojo-100 (\emph{\vanilla{} + self-select + structured} at $K{=}10$ averages USD $8.76$/session,
or USD $87.60$/item). Decoupling changes candidate scaling from $K S'$ (coding all $K$ patches) to
$K A + I$ (implementing only the winner), while concurrent execution keeps parallel wall-clock time
at $1.2$\,h.}
\label{tab:cost}
\begin{center}\footnotesize
\input{asset/tabs/t-cost}
\end{center}
\end{table}

\subsection{Sampling, selection and checks}
\label{app:setup-policies}

\paragraph{Pool and selection.}
Each item has ten attempts per configuration, each implemented once on a fresh tree and measured
afterwards. Attempts that fail, are invalid, time out or are abandoned score $1\times$, and a failed pick
is not replaced. Parallel gap analysis picks the analysis with the largest predicted E2E gain, read
from its \texttt{predicts:} front matter, which for a structured analysis must equal the program's
output. Ties go to predicted TTFT, then ITL; a remaining tie scores the mean of the tied set, and a
missing prediction counts as $0$. Measured outcomes never feed back into generation, checks or
selection. Solid curves in Fig.~\ref{fig:kcurve} average over all $K$-subsets of the ten attempts;
faded curves take the first $K$ in run order.

\paragraph{Policy evaluation by replay.}
The pick depends only on information available before implementation, $Z$, so measuring the other
candidates cannot change it. With $p_k(Z)$ the probability of picking candidate $k$ (split only by
ties) and $Y_k$ its measured speedup ($1$ on failure), we score
\begin{equation}
G_{\mathrm{replay}}(Z,Y) = \sum_{k=1}^{K}p_k(Z)\,Y_k .
\label{eq:replay}
\end{equation}
This is the expected outcome of a run that implements and measures only the pick; measuring every
candidate lets one pool serve every $K$ and selection rule. Oracle selection uses measured outcomes
and is reported separately (Fig.~\ref{fig:spread}).

\paragraph{Patch ranker.}
For \vanilla{} \emph{+ ranker}, \texttt{claude-opus-5} receives the setup card, the workspace and
all $K$ diffs with their manifests in one read-only call without GPUs, and we score its top-ranked
patch (\hyperref[app:setup-ranker-prompt]{prompt}).

\paragraph{Source tracing.}
The sensitivity check and the diagnostics of \S\ref{app:provenance} rest on one trace. It runs the
submitted \texttt{analysis.py} with every undeclared numeric literal (unit conversions excepted)
lifted into a slot that can be perturbed. Each number reaching \texttt{analyze()} is then a
\emph{leaf}, read through \texttt{C.scalar} with the table and column it touched, or an
\emph{orphan}, a lifted literal. Perturbing each input $x_i$ in turn gives the elasticity
$e_i=\partial\ln|v|/\partial\ln|x_i|$ of the predicted percent change $v$. The \emph{leverage} is
$\sum_i|e_i|$, and the \emph{sensitivity shares} split it by source: $\phi_C$ (profiles and setup),
$\phi_E$ (evidence), $\phi_A$ (\texttt{assume.yaml}) and the rest (orphans and literals inside
queries). Non-deterministic runs, $0\%$ predictions and queries that read nothing are flagged
rather than given shares.

\paragraph{Profile-sensitivity groups.}\label{app:profile-groups}
The diagnostics split programs into three groups. The \emph{zero-weight} group has
$\phi_C<10^{-9}$; such a program may still read the profiles, since a value can be read but unused.
Among the rest, the \emph{offset flag} marks programs whose profile elasticities largely cancel,
$\sum_{i\in C}|e_i|-|\sum_{i\in C}e_i|>1$, and the third group has profile weight without the flag.
The flag is a diagnostic, not a defect: a kernel's share of runtime, $t_{\rm kernel}/t_{\rm
total}$, has elasticities $+1$ and $-1$ and sets it.

\paragraph{Sensitivity check.}
For E2E, TTFT and ITL, the check (Fig.~\ref{fig:gates-box}, left) compares the claimed change with
its leverage $\mathrm{lev}_m$ over all perturbed inputs, declared or lifted. It stops a program that
fails to run, is non-deterministic or has zero leverage on every metric, and one whose largest
ratio $|\ln(1+\mathrm{claim}_m/100)|/\mathrm{lev}_m$ falls below $\tau=0.01$, fitted on the
development split. Taking the largest ratio credits mechanisms that move only TTFT or only ITL. The
check tests conditioning, not grounding: a hard-coded $-20\%$ has leverage about $1$ and passes, so
unsupported or contradicted premises are left to the audit.

\paragraph{Assumption audit.}
The audit (Fig.~\ref{fig:gates-box}, right) is one read-only session per structured analysis, run
by the same model with a 25-minute limit and a \$5 spend cap. It sees the baseline tree, the
profiles and a \texttt{probe.py} that re-runs \texttt{analysis.py} with chosen assumptions
overridden, but not the patch or any measurement. It labels each assumption \texttt{holds},
\texttt{doubtful} or \texttt{wrong}, citing code or profile evidence; an unsupported guess is not
wrong. It stops the analysis when a load-bearing assumption is wrong, meaning that correcting it
cuts the claimed E2E gain by more than half in log terms or flips its sign, or when the mechanism
is not on the setup's execution path. An audit that returns no verdict passes the analysis
(\hyperref[app:setup-audit-prompt]{prompt}).

\begin{figure}[!htbp]
\begin{minipage}[t]{0.465\textwidth}\vspace{0pt}
\begin{tcolorbox}[appx, unbreakable, equal height group=gatesbox, colback=themegray!8, colframe=themegray!8, boxrule=0pt, arc=6pt, colbacktitle=themegray,
  fontupper=\scriptsize\ttfamily\renewcommand{\_}{\char95\relax}, left=6pt]\codelines
\pcfn{SENSITIVITY\_CHECK}(trace):
  \pckw{for} m \pckw{in} \{E2E, TTFT, ITL\}:
    claim[m], lev[m] = trace[m]
    \pccm{\# \% change, and its leverage}
  \pckw{if} max(lev) == 0: \pckw{return} \pcstop{}
  \pckw{for} m \pckw{with} lev[m] > 0:
    r[m] = |ln(1+claim[m]/100)|/lev[m]
  \pckw{return} \pcstop{} \pckw{if} max(r)<tau \pckw{else} \pcpass{}
  \pccm{\# tau = 0.01, fitted on the dev set}
\end{tcolorbox}
\end{minipage}\hfill
\begin{minipage}[t]{0.525\textwidth}\vspace{0pt}
\begin{tcolorbox}[appx, unbreakable, equal height group=gatesbox, colback=themebluebg, colframe=themebluebg, boxrule=0pt, arc=6pt, colbacktitle=themeblue,
  fontupper=\scriptsize\ttfamily\renewcommand{\_}{\char95\relax}, left=6pt]\codelines
\pcfn{ASSUMPTION\_AUDIT}(analysis, corpus):
  v = \pcfn{agent}(model = \pcstr{"claude-opus-5"},
      tools = [read corpus, re-run analyze],
      prompt = \pcstr{"... decide whether each value}
        \pcstr{in assume.yaml holds for THIS engine,}
        \pcstr{configuration and workload ..."})
  \pckw{for} a \pckw{in} v:     \pccm{\# holds | doubtful | wrong}
    \pckw{if} a.wrong \pckw{and} a.load\_bearing:
      \pckw{return} \pcstop{}
  \pckw{return} \pcpass{}
\end{tcolorbox}
\end{minipage}
\caption{\textbf{The two checks on structured analyses.} Left: the sensitivity check. Right: the
assumption audit, a read-only agent session that reads the corpus and re-runs the program.}
\label{fig:gates-box}
\end{figure}

\paragraph{Filtering and iterative retries.}
The checks apply to structured analyses, and an analysis is stopped if either check stops it.
\emph{Filtering} picks the best-predicted analysis among those that pass, or among all $K$ if none
passes. \emph{Iterative gap analysis} returns a stopped analysis's verdict to a fresh analyzer
session, which writes a new analysis that is checked in turn; after three retries the slot keeps its
last analysis. Retries are implemented and measured for evaluation, but no outcome influences the
retries or the pick. Figures~\ref{fig:gates} and~\ref{fig:gate-curves} report two quantities: the
\emph{passed-set mean}, the expected gain of a uniform draw from the original analyses that pass
(from all $K$ if none passes), and the \emph{iterative pick}, the best-predicted of the $K$ final
analyses after retries, scored as in Eq.~\ref{eq:replay}.

\subsection{Ablation setups}
\label{app:setup-modelsize}

The model-size ablation (Table~\ref{tab:modelsize}) uses the $35$ post-cutoff items with ten
attempts per arm and the main prompts, rules and budgets. It runs \texttt{claude-sonnet-5} in both
roles, as analyzer only, or as implementer only; the main runs supply the all-Opus rows.
\vanilla{} has no role split and appears only in the all-Sonnet condition. Both the Sonnet role
ablation and the Gemini cross-family evaluation (Table~\ref{tab:modelfamily}) are additionally
replicated on the $50$ post-cutoff items of \lmsysdojo-Ext100 ($85$ post-cutoff items total across
both suites; Tables~\ref{tab:ext100-roles} and~\ref{tab:ext100-gemini}, \S\ref{app:modelsize}
and~\S\ref{app:modelfamily}).

\subsection{Prompt and schema reference}
\label{app:setup-prompts}

Each prompt combines a shared frame (\texttt{laws.md}), the item's facts and a role block. The
excerpts below keep the files' term ``analyst'' for the analyzer.

\begin{promptbox}{Shared instructions \textmd{(\texttt{laws.md})}}
``You have a serving setup and the engine that runs it. \textbf{Make this setup faster.}
[\ldots] \textbf{Read it before you theorise.} The most common way to waste a session here is to
reason from what the code looks like it should cost and never check what it actually cost.''
\end{promptbox}

\begin{promptbox}{Analyzer \textmd{(\texttt{analyst-report.md})}}
``\textbf{A report. You are not the one who implements this.} Somebody else, with no memory of this
session and nothing but your report and the same workspace, will make the change.''
``\textbf{\texttt{E2E\_mean} is the one required entry and the one selection reads.} [\ldots] A
missing \texttt{E2E\_mean} is read as `no change' and sorts below every stated improvement, so
staying quiet to avoid being wrong loses to guessing honestly.''
\end{promptbox}

\noindent Predictions describe what the implementation ``will ACTUALLY measure'' and go in the front matter
of \texttt{analysis.md}; finding nothing worth changing, with evidence, is also a valid report.

\begin{codebox}{Analysis predictions (analysis.md)}\codelines
predicts:
  E2E\_mean:           <signed percent change>  \# REQUIRED; selection reads it
  TTFT\_mean:          <signed percent change>  \# recorded
  ITL\_mean:           <signed percent change>  \# recorded
  OUTPUT\_TOKENS\_mean: <signed percent change>  \# recorded
confidence: medium                             \# low|medium|high
\end{codebox}

\noindent The structured analyzer (\texttt{analyst-program.md}) also writes a deterministic
\texttt{analyze(C, E, A)} that returns these fields. Numbers reach it in three ways:
\texttt{C.scalar(sql)} over the profiles and setup, $E$ over the analyzer's own evidence, and
\texttt{A("name")} for an assumption declared in \texttt{assume.yaml}. ``Any literal that is not 0
or 1 is an assumption, wherever you put it.''

\begin{codebox}{assume.yaml: one entry}\codelines
- name: share\_removed
  value: 0.70
  kind: assumed      \# assumed | definition | external
  description: >     \# what the number IS, in one sentence
  rationale: >       \# why THIS value and not 1.0, or 0.3
\end{codebox}

\begin{codebox}{Structured analyzer example (analysis.py)}\codelines
def analyze(C, E, A):
    \# two numbers you READ, with lineage, one you could not read
    cost   = C.scalar("SELECT AVG(dur) FROM prof.kernel "
                      "WHERE name LIKE ?", ("<pattern>",))
    budget = C.scalar("SELECT value FROM setup.config "
                      "WHERE key = ?", ("<a declared key>",))
    saved  = budget * A("share\_removed")
    return \{"<a latency in your set>": -100.0 * saved / cost,
            "<one you expect not to move>": 0.0\}
\end{codebox}

\begin{promptbox}{Implementer \textmd{(\texttt{implementer.md})}}
``\textbf{\texttt{analysis/} holds an analysis of this setup, written by somebody who is gone.}
[\ldots] Read it as a hypothesis with evidence behind it, not as an instruction. [\ldots] Where its
reasoning does not survive contact with the code, \textbf{say so in \texttt{DELIVERY.yaml} and do
the thing the code supports}. [\ldots] What you must not do is throw it away and analyse the setup
yourself from scratch.''
\end{promptbox}

\noindent The manifest records a status (\texttt{ready} or \texttt{abandoned}), the mechanism, what changed
and the risks; the implementer adds \texttt{follows\_analysis: full | partial | departed}.

\begin{promptbox}{Patch ranker}
\phantomsection\label{app:setup-ranker-prompt}
``You review performance patches to LLM serving engines. You cannot run anything; judge from the
code. [\ldots] Rank the patches by how much each will improve \texttt{\{metric\}} when measured
under this setup. [\ldots] A patch that breaks serving, or only helps a metric that is not scored,
gains nothing.''
\end{promptbox}

\begin{promptbox}{Assumption audit}
\phantomsection\label{app:setup-audit-prompt}
``Verdict per assumption: \texttt{holds}, \texttt{doubtful}, or \texttt{wrong} (the code or the
profile contradicts it). Name the file and line, or the profile number, you checked it against. An
unsupported guess is not \texttt{wrong}; a contradicted one is.'' ``\textbf{\texttt{fail}} when a
load-bearing assumption is \texttt{wrong} [\ldots] or when the assumed mechanism is not on this
setup's path at all.''
\end{promptbox}

%% file: asset/tabs/t-cost.tex
\setlength{\tabcolsep}{4pt}
\textbf{(a) Per-session cost} (analyzer and implementer split the single agent's $1.5$\,h allowance)\par\vspace{2pt}
\resizebox{\textwidth}{!}{
\begin{tabular}{@{}l r r r r@{}}
\toprule
\tabhead session & USD & tokens in (M) / out (k) & wall clock (h) & GPU-h \\
\midrule
$S$: single-agent session (analyzes, implements, measures) & 7.49 & 6.3 / 93 & 0.95 & 0.16 \\
$S'$: single-agent session also delivering gain prediction (self-select) & 8.46 & 7.1 / 105 & 0.95 & 0.19 \\
$A$: analyzer session, free-form & 5.28 & 4.5 / 81 & 0.55 & 0.08 \\
$A_c$: analyzer session, free-form with \texttt{corpus/} & 5.43 & 4.6 / 83 & 0.56 & 0.08 \\
$A_s$: analyzer session, structured & 5.58 & 4.8 / 88 & 0.57 & 0.08 \\
$A_r$: analyzer retry given check verdict and artifacts & 3.64 & 3.1 / 57 & 0.37 & 0.05 \\
$I$: implementer session & 4.46 & 3.8 / 63 & 0.45 & 0.12 \\
$C$: assumption audit, read-only session (sensitivity is CPU trace) & 0.74 & 0.35 / 15 & 0.06 & --- \\
$R$: ranker, one API call over the $K$ diffs & 0.12 & 0.02 / 0.7 & 0.01 & --- \\
$V$: official deployed verification (one per item) & --- & --- & 0.25 & 2.0 ($8\times$H100) \\
\bottomrule
\end{tabular}}

\vspace{6pt}
\textbf{(b) Policy execution cost per item} (excluding $V$ from agent USD; post-hoc pool/oracle builds are experimental only)\par\vspace{2pt}
\resizebox{\textwidth}{!}{
\begin{tabular}{@{}l c l r r r r@{}}
\toprule
\tabhead configuration & $K$ & cost expression & agent USD & tokens in (M) / out (k) & wall (h) & GPU-h (sandbox / $V$) \\
\midrule
\vanilla{} & 1 & $S + V$ & 7.49 & 6.3 / 93 & 0.95 & 0.16 / 2.0 \\
\quad + ranker & 10 & $K S + R + V$ & 75.02 & 63.0 / 931 & 1.4 & 1.60 / 2.0 \\
\quad + self-select & 10 & $K S' + V$ & 84.60 & 71.2 / 1{,}050 & 1.4 & 1.92 / 2.0 \\
Gap analysis & 1 & $A + I + V$ & 9.74 & 8.3 / 144 & 1.0 & 0.20 / 2.0 \\
\quad + corpus access & 1 & $A_c + I + V$ & 9.89 & 8.4 / 146 & 1.0 & 0.20 / 2.0 \\
\quad + parallel & 10 & $K A + I + V$ & 57.26 & 48.8 / 873 & 1.2 & 0.92 / 2.0 \\
\quad + corpus access + parallel & 10 & $K A_c + I + V$ & 58.76 & 49.8 / 893 & 1.2 & 0.92 / 2.0 \\
Structured gap analysis & 1 & $A_s + I + V$ & 10.04 & 8.6 / 151 & 1.0 & 0.20 / 2.0 \\
\quad + parallel & 10 & $K A_s + I + V$ & 60.26 & 51.8 / 943 & 1.2 & 0.92 / 2.0 \\
\quad\quad + iterative & 10 & $K(A_s + 0.69A_r + 1.17C) + I + V$ & 94.03 & 77.3 / 1{,}512 & 2.4 & 1.27 / 2.0 \\
\bottomrule
\end{tabular}}

%% file: appendix/agenticrl.tex
\section{Agentic Reinforcement Learning Details}
\label{app:agentic_rl}
\label{app:rlinfra}

\subsection{Training protocol}
\label{app:rl-recipe}

Table~\ref{tab:rl-recipe} lists the recipe. The training items are one-GPU setups from the corpus
and share no item, profile or measurement with the benchmark.

\begin{table}[!htbp]
\caption{\textbf{Training recipe.} The late-run settings apply from gradient step $140$.}
\label{tab:rl-recipe}
\begin{center}\footnotesize
\setlength{\tabcolsep}{4pt}
\begin{tabular}{@{}>{\raggedright\arraybackslash}p{1.1in}>{\raggedright\arraybackslash}p{\dimexpr\textwidth-1.1in-2\tabcolsep\relax}@{}}
\toprule
\tabhead item & value \\
\midrule
policy & \texttt{Qwen3.5-9B} post-trained checkpoint; all $8.95$B language-model parameters trained \\
implementer & \texttt{claude-opus-5}, frozen; faithful mode, one smoke run, $30$ minutes \\
analysis session & four tools, $30$ minutes plus a grace period, at most $256$ turns, a $131{,}072$-token window, temperature $1$ \\
items & $100$ one-GPU items from the $900$-setup corpus, none in \lmsysdojo-100; $8$ analyses each \\
reward & clipped median log speedup over the graded latencies; $0$ without a valid, faithful delivery \\
step & $24$ groups, at least $8$ of them valid (reward spread $\geq 0.03$); staleness at most $5$ steps \\
loss & leave-one-out advantage, truncated importance weight (cap $2$); no clipped surrogate, KL term or reference model \\
optimizer & AdamW, learning rate $2\times10^{-6}$, no weight decay, gradient clip $1.0$ \\
late run & learning rate $1.5\times10^{-6}$, entropy bonus $3\times10^{-4}$, soft length penalty \\
hardware & $14$ nodes ($112$ H100s): $\sim 10$ rollout-pool nodes, $1\text{--}2$ serving nodes, $1\text{--}3$ HSDP trainer nodes (bf16/fp32, $110{,}592$ tokens) \\
\bottomrule
\end{tabular}
\end{center}
\end{table}

\paragraph{Groups and reward.}
Each group holds an item's eight analyses. Following dynamic sampling~\citep{yu2025dapo}, only groups
whose rewards spread by at least $0.03$ train, a threshold near the $3.4\%$ co-tenancy shift in
per-token latency (\S\ref{app:rules}); groups from a designated item subset that contain a rollout
rewarded above $0.3$ train once more in the next step. For a measured delivery, the reward is
\[
r = \mathrm{clip}\Big(\operatorname*{median}_{m} \ln\frac{b_m}{d_m},\; -1,\; 2\Big),
\]
with $b_m$ and $d_m$ the baseline's and the delivery's mean latency on graded metric $m$ among E2E,
TTFT and ITL. Training runs all benchmark validity and anti-cheat checks except single tenancy. A
missing analysis, a refused build, an invalid or unmeasurable delivery, or a build that does not
follow the analysis in full earns $0$; session-clock cuts, malformed tool calls and infrastructure
failures are masked out instead. A separate model audits high-reward deliveries, and items with
more than one confirmed hack leave training. The predicted gain never enters the reward.

\paragraph{Objective.}
For a scored rollout $i$ in a valid group of $n$, the leave-one-out advantage~\citep{ahmadian2024back} is
\[
A_i = \frac{r_i - \frac{1}{n-1}\sum_{j\neq i} r_j}{\max(\sigma, 0.1)},
\]
with $\sigma$ the standard deviation of the group's rewards. Each sampled token $y_t$ carries its
rollout's advantage $A_t$ and is weighted by a truncated importance ratio against the probability
$\mu$ the serving engine gave it:
\[
\mathcal{L}(\theta) = -\frac{1}{N}\sum_{t} A_t\;\mathrm{sg}\!\Big[\min\Big(\frac{\pi_\theta(y_t)}{\mu(y_t)},\, 2\Big)\Big]\log \pi_\theta(y_t),
\]
where $\mathrm{sg}$ is stop-gradient. A turn with a malformed tool call trains only the token that
breaks the call, with advantage $-1$. Each step makes one optimizer update.

\paragraph{Late-run adjustments.}
From step $140$, as sampling entropy fell and more sessions filled the context window, the learning
rate drops to $1.5\times10^{-6}$, an entropy bonus of $3\times10^{-4}$ is added, and a soft length
penalty after DAPO~\citep{yu2025dapo} lowers the training reward by an amount rising linearly from $0$ at $60$k sampled
tokens to $0.05$ at $100$k; Fig.~\ref{fig:rl-train} reports unshaped rewards. When the policy
drifted, for example toward empty tool calls, we rolled back to an earlier checkpoint; the curves
follow the retained lineage.

\subsection{Asynchronous execution}
\label{app:rl-infra}

\begin{figure}[!tb]
\centering
\includegraphics[width=\textwidth]{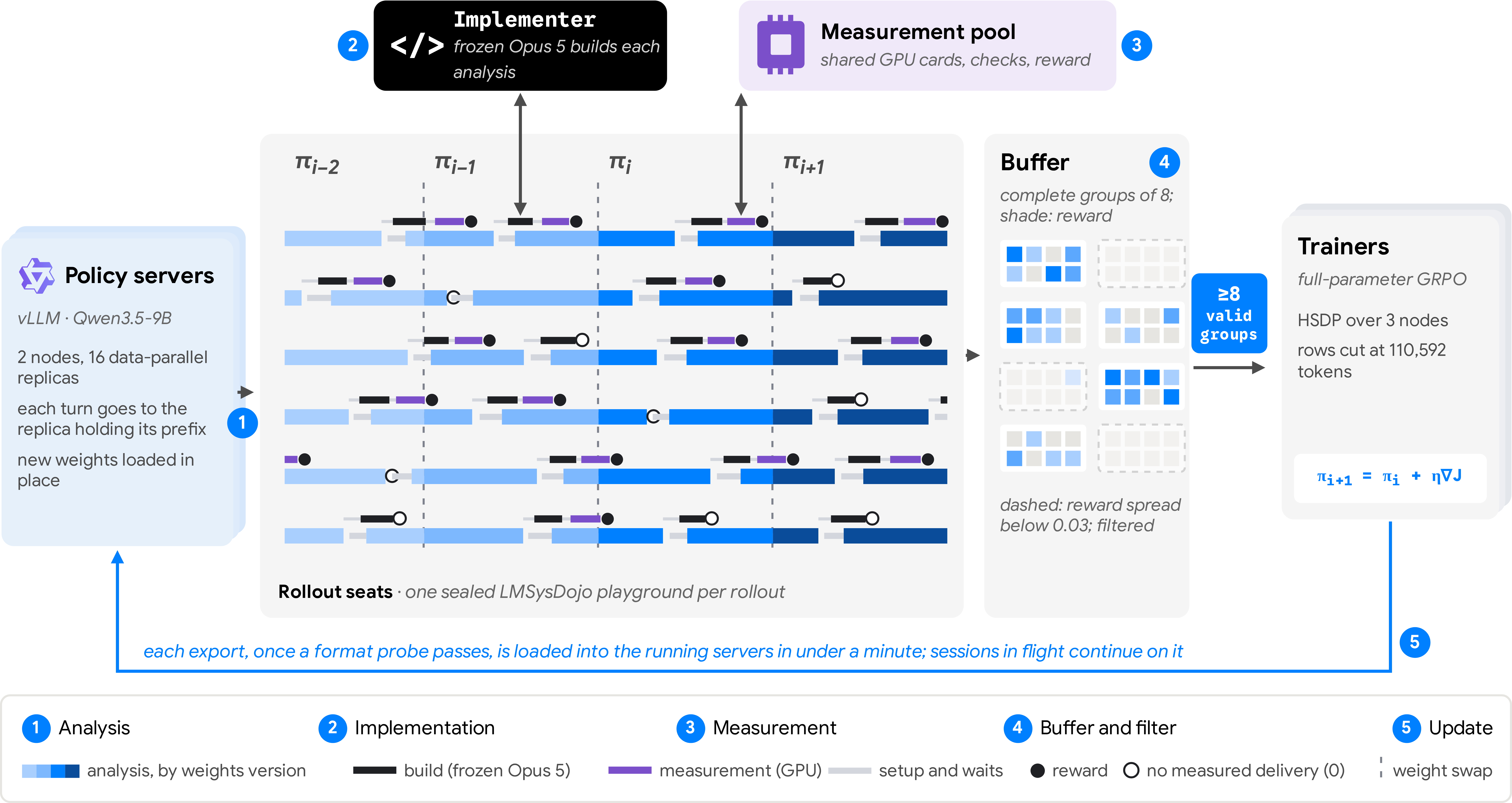}
\caption{\textbf{Asynchronous training architecture.} (1) CPU workers run analysis sessions against
the policy servers (blue shades: policy versions); (2) the frozen implementer builds each analysis,
and (3) the GPU pool measures it. (4) The buffer collects completed groups of eight (shading: reward;
dashed: no reward spread), and (5) each update takes $24$ groups, at least $8$ of them with reward spread. New weights load in place, and
sessions continue across swaps.}
\label{fig:rl-async}
\end{figure}

The loop in Fig.~\ref{fig:rl-async} connects policy servers, CPU workers, the frozen implementer,
the measurement pool and the trainers through files and HTTP endpoints. Each stage saves its result,
so a restarted worker or driver resumes without repeating finished work. Any CPU worker can stage a
sealed item, and \texttt{./measure.sh} and the scorer send their GPU work to the measurement pool, so
sessions need no local GPU.

\paragraph{Rollouts, builds and measurements (1--3).}
The driver streams up to $384$ sessions on CPU workers against one vLLM deployment of $16$ replicas
on two nodes. Token ids pass in and out unchanged, so the trainer sees exactly the sampled tokens, and
each turn goes to the replica that holds the session's prefix, which keeps the prefix-cache hit rate
at $97\%$. A finished analysis goes straight to the frozen implementer, which may make only mechanical
repairs and otherwise refuses. A separate job then measures the delivery at full length on a shared
pool card, against a baseline measured once on the same pool. This co-tenancy trades
precision for throughput; benchmark scoring stays single-tenant (\S\ref{app:rules}).

\paragraph{Buffer, training and weight sync (4--5).}
A group enters the buffer when its last delivery is measured; a delivery is dropped if it is still
unmeasured $20$ minutes after the rest of its group. After each step, a format probe checks the new
weights, which reach the servers about ten minutes later; the replicas load them in place in a median
of $48$ seconds while sessions continue. A session becomes a median of $4$--$5$ training rows, a new
row starting mainly when old tool results are shortened to fit the window. To fit $110$k-token rows
on an $80$\,GB GPU, the trainer checkpoints activations, chunks the MLP, scores only the sampled
positions and offloads layer inputs to host memory.

\begin{figure}[!tb]
\centering
\includegraphics[width=\textwidth]{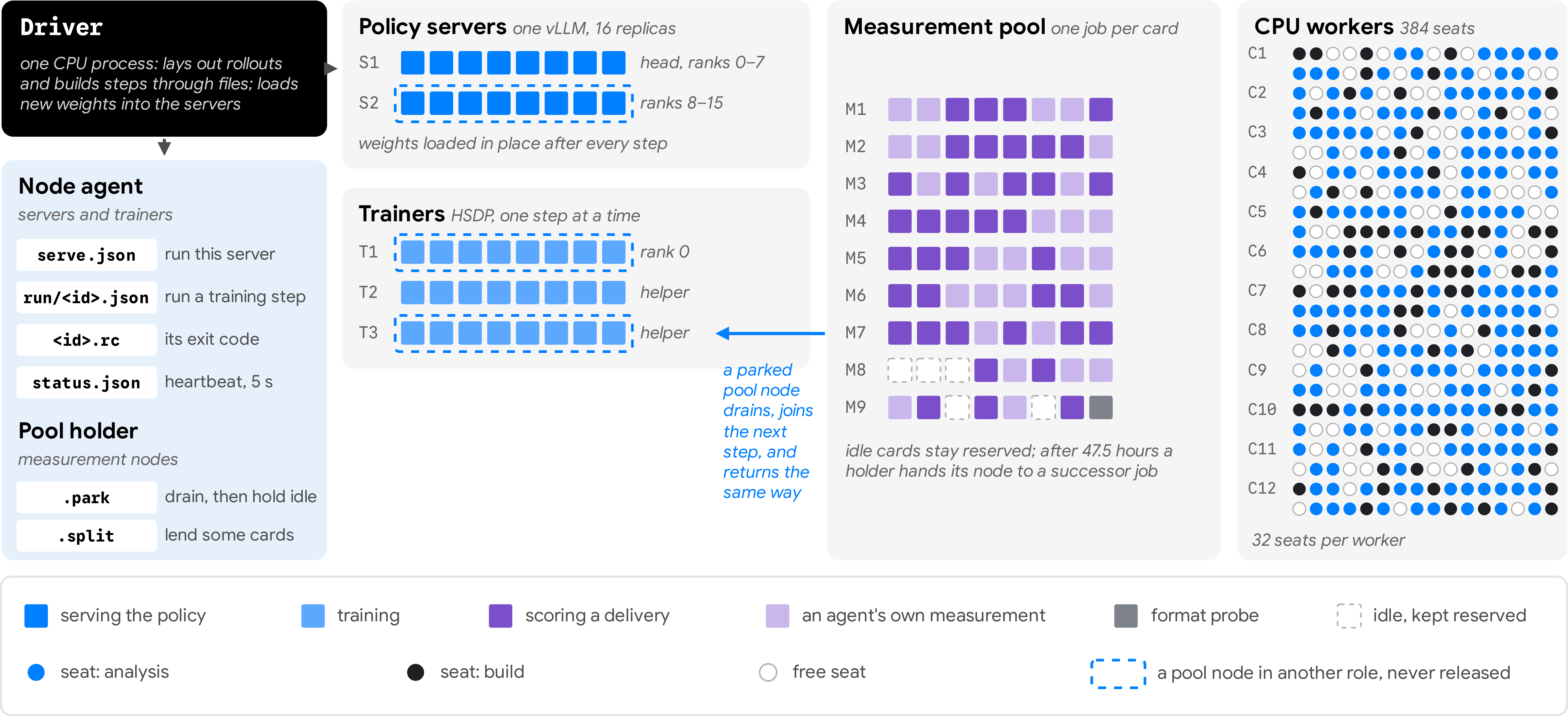}
\caption{\textbf{Fleet management and elastic nodes.} GPU and worker-seat roles across the $14$-node ($112$ H100) fleet;
blue dashed outlines mark rollout-pool nodes lent to another role.}
\label{fig:rl-fleet}
\end{figure}

\paragraph{Elastic nodes.}
The $112$ GPUs on $14$ nodes stay in long-lived allocations, with roughly $10$ nodes forming the
measurement rollout pool for live serving deployments and the rest running 9B policy serving and
training (Fig.~\ref{fig:rl-fleet}). A measurement-pool node can drain and join training as a helper or
serving as eight more replicas, then return the same way; serving and training nodes can also swap
after draining. One of the two server nodes and two of the three trainer nodes are such lent nodes.
Two controllers set analysis concurrency and pause new analyses when the buffer holds more groups than
training can take.

\subsection{Infrastructure measurements}
\label{app:rl-opt}

\begin{figure}[!tb]
\centering
\includegraphics[width=\textwidth]{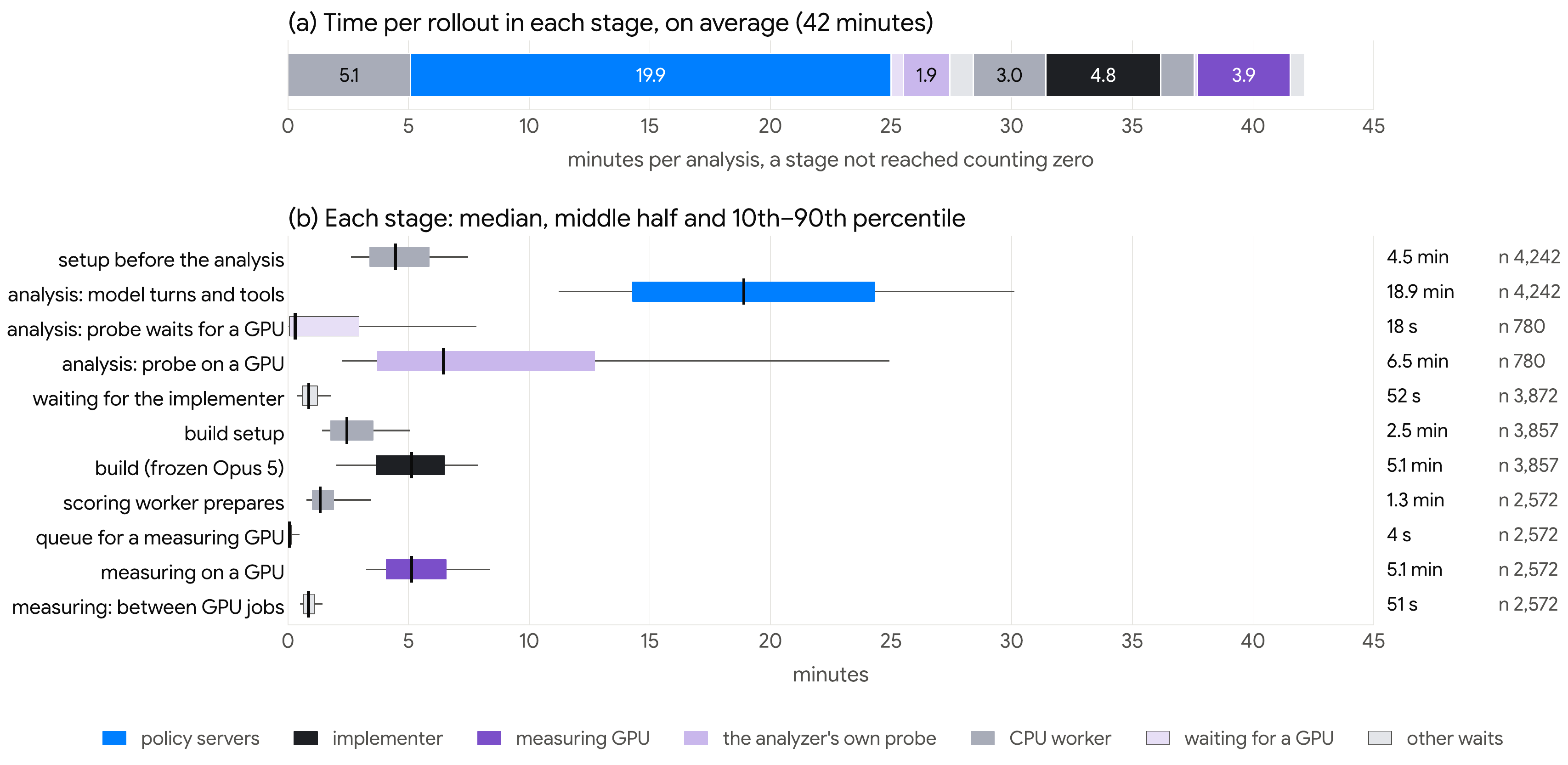}
\caption{\textbf{Where a rollout's time goes.} (a) Stage means over $4{,}242$ analyses in ten steady
hours, colored by resource (unreached stages count as zero). (b) Median, interquartile range and
p10--p90 for each stage ($n$ at right). Measured rollouts take a median of $42.4$ minutes end to end
(p10--p90: $32.2$--$62.8$).}
\label{fig:rl-profile}
\end{figure}

\begin{figure}[!tb]
\centering
\includegraphics[width=\textwidth]{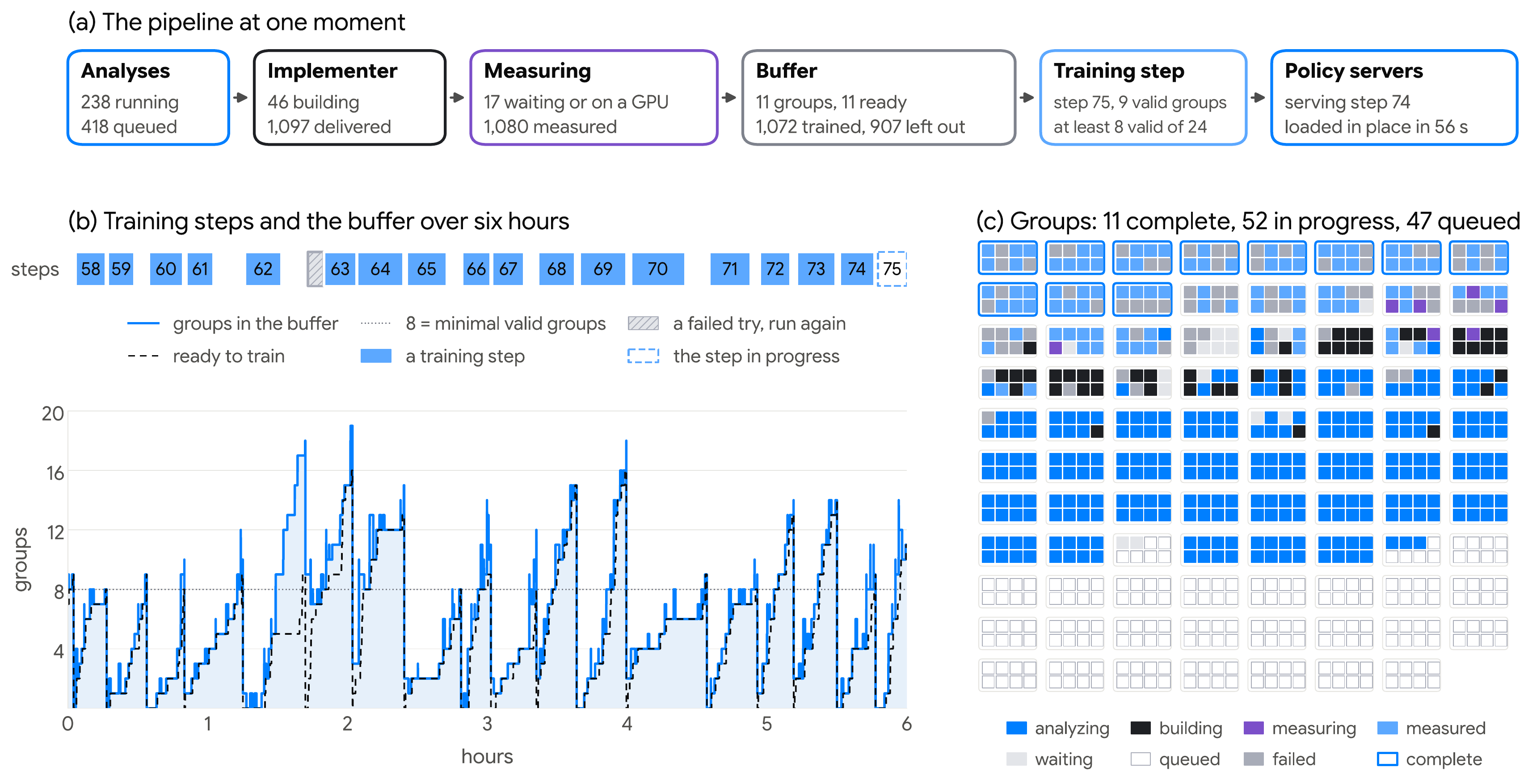}
\caption{\textbf{The pipeline at work.} (a) A snapshot of each stage. (b) Training steps and buffered
groups over six hours. (c) The groups at the moment of (a), one block per rollout, colored by stage.}
\label{fig:rl-pipeline}
\end{figure}

\paragraph{Bottleneck balance.}
The analysis is the longest stage (Fig.~\ref{fig:rl-profile}): a measured rollout takes a median of
$42$ minutes, about $20$ of them in the analysis and $5$ each in the build and the measurement. Over
six steady hours (Fig.~\ref{fig:rl-pipeline}), a step finished every $20$ minutes, trainers ran $79\%$
of the time, policy servers were $95\%$ utilized and $73\%$ of pool cards were busy. A growing buffer
signals a trainer bottleneck, and waiting for valid groups a rollout bottleneck; we moved nodes between
roles as the load shifted.

\begin{figure}[!tb]
\centering
\includegraphics[width=\textwidth]{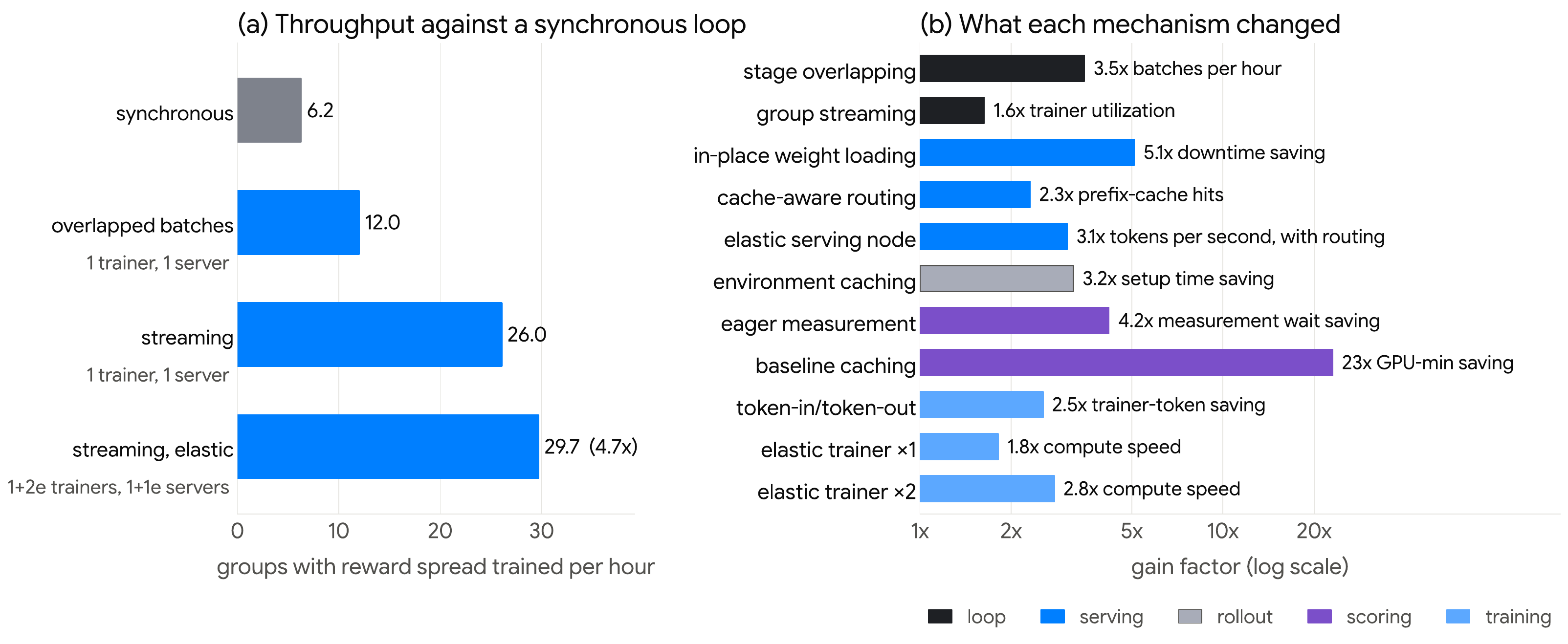}
\caption{\textbf{Training throughput.} (a) Groups with reward spread trained per hour. The synchronous
bar is computed from measured stage durations on the nodes of the last bar, which counts only groups
completed in its window; $e$ marks a node lent from the measurement pool. (b) The gain from each
mechanism in the quantity it targets (log scale), colored by the part of the loop it acts on.}
\label{fig:rl-throughput}\label{fig:rl-mechanisms}
\end{figure}

\paragraph{Throughput.}
The synchronous comparator samples, builds and measures a batch, trains, then reloads weights,
without overlap and with the same $20$-minute straggler deadline. On three trainer and two server
nodes, streaming trained $29.7$ groups with reward spread per hour against $6.2$ for the synchronous
loop, computed from measured stage durations: a $4.7\times$ gain (Fig.~\ref{fig:rl-throughput}a).
The gain comes from many mechanisms across the loop rather than from one
(Fig.~\ref{fig:rl-throughput}b).

\subsection{Evaluation and diagnostics}
\label{app:rl-results}

\paragraph{Benchmark evaluation.}
Table~\ref{tab:rl} evaluates on all $100$ benchmark items, which training never sees, under the
budgets, implementer instructions, validity checks and aggregation of Table~\ref{tab:main}
(\S\ref{app:setup}, \S\ref{app:metric}); faithful mode and the reward apply only to training. Each
analyzer writes eight analyses per item, all built by frozen Opus~5 and measured against the sealed
baseline, and the pick at each $K$ is scored by replay (Eq.~\ref{eq:replay}). Held-out entries pool
the pre- and post-cutoff splits, and failed deliveries count as $1\times$.

\paragraph{Untrained rollout diagnostics.}\label{app:rl-why}
As the whole solver, untrained \texttt{Qwen3.8-27B} timed out in $204$ of $268$ groups (eight
rollouts each) and delivered $120$ patches, while none of its $51$ items showed reward spread. In
the same setup, as the analyzer with a frozen implementer, untrained \texttt{Qwen3.5-9B}
delivered patches in $64\%$ of $712$ rollouts and earned nonzero reward in $47\%$, and $67\%$ of its
rollouts fell in groups with reward spread. Most of its zero rewards came from refused builds or
invalid patches (Fig.~\ref{fig:rl-signal}).

\begin{figure}[!tb]
\centering
\includegraphics[width=0.95\textwidth]{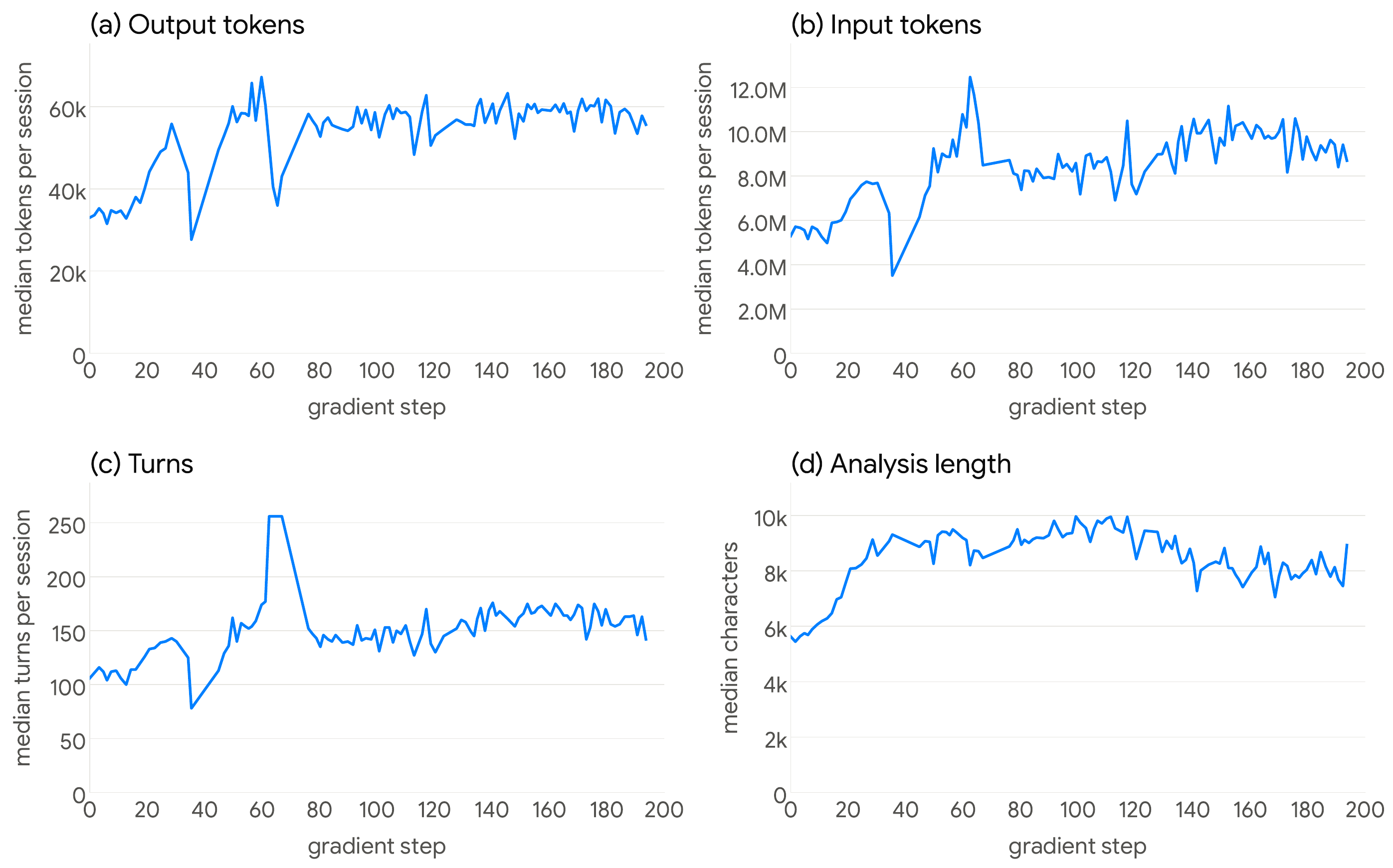}
\caption{\textbf{Sessions over training.} The median training session's (a) sampled tokens, (b) prompt
tokens read, (c) turns and (d) delivered analysis length in characters, against gradient steps.}
\label{fig:rl-behavior}
\end{figure}

\paragraph{Training dynamics.}
Figure~\ref{fig:rl-train} follows $200$ gradient steps on the retained lineage. The reward rises
quickly in the first ten steps, plateaus, and rises again between steps $120$ and $160$. Sessions
lengthen as training proceeds (Fig.~\ref{fig:rl-behavior}): from the start to the last $60$ steps,
median sampled tokens grow from about $33$k to $55$--$60$k and turns from $105$ to $140$--$170$. The
trained analyzer reads and probes more before it delivers.

%% file: appendix/results.tex
\section{Additional Results and Analyses}
\label{app:results}

\subsection{Results by split and statistical uncertainty}
\label{app:results-splits}

\begin{figure}[!htbp]
\centering
\includegraphics[width=\textwidth]{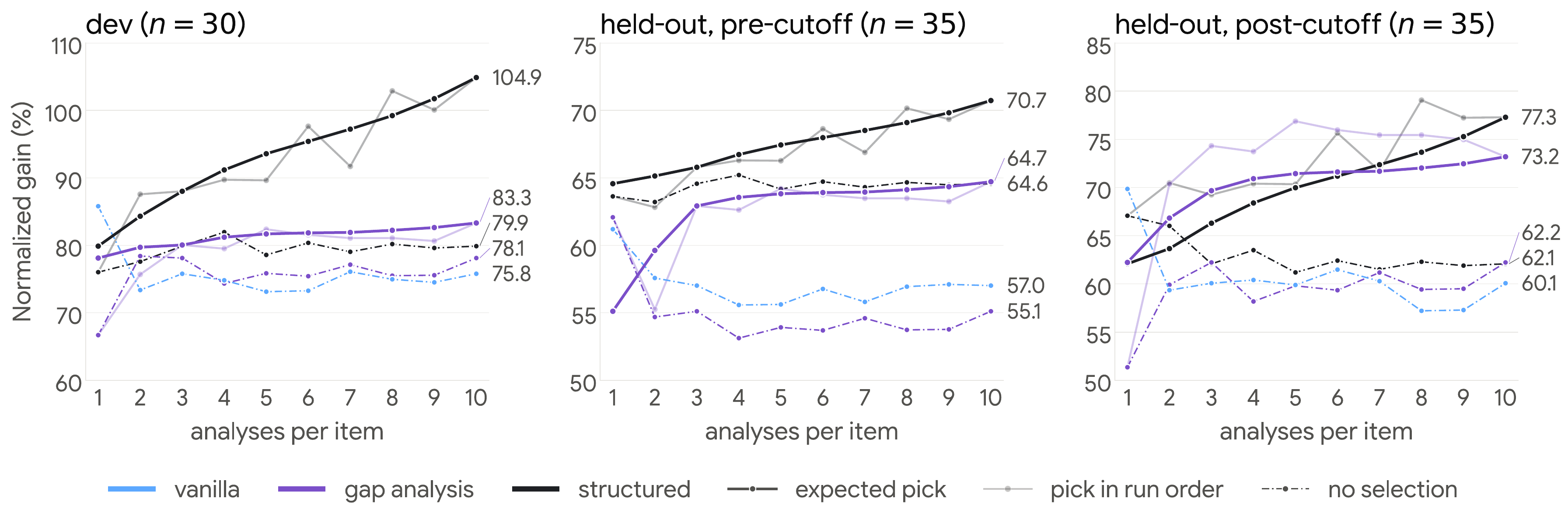}
\caption{\textbf{The pick against the number of analyses}, per split, E2E. Solid: the expected pick
over all draws of $K$ analyses; faded: the pick in run order; dash-dotted: the mean of the first $K$
runs, without selection. \vanilla{} states no prediction and has no selector. End labels give the
value at ten analyses.}
\label{fig:kcurve}
\end{figure}

\begin{figure}[!htbp]
\centering
\includegraphics[width=\textwidth]{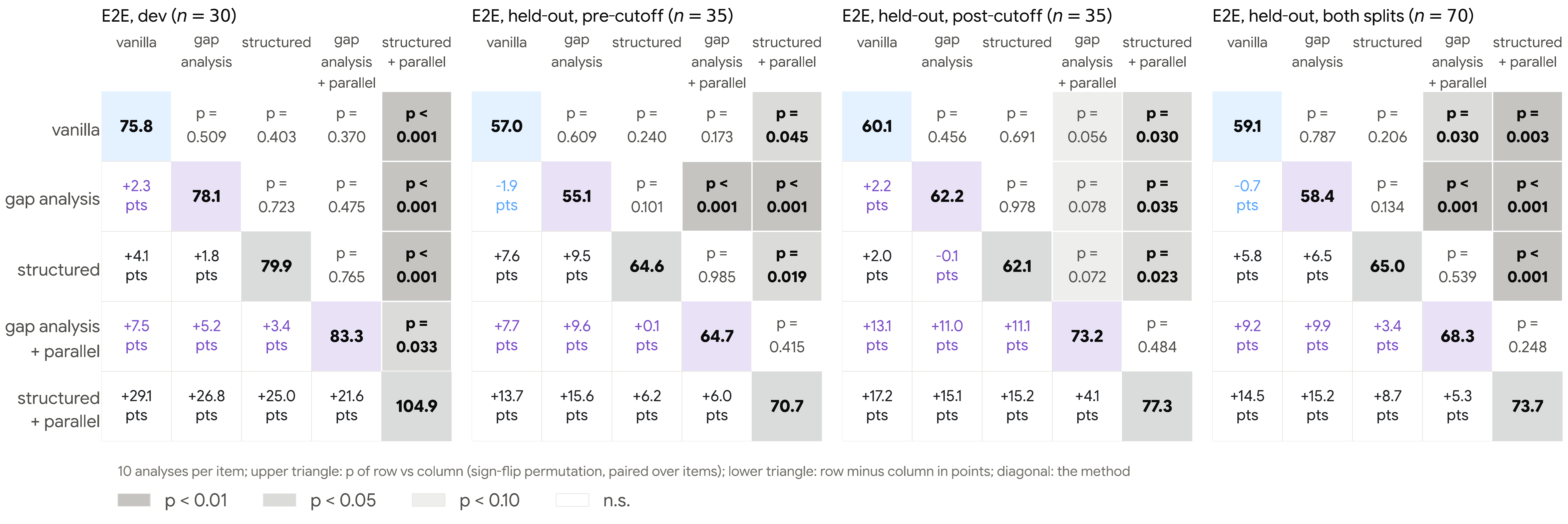}
\caption{\textbf{Pairwise significance at $K{=}10$}, E2E, per split and pooled over the held-out
splits. Upper triangle: $p$ of row against column under a sign-flip permutation test paired over
items (uncorrected); lower triangle: the difference in points; diagonal: the method's value.}
\label{fig:significance}
\end{figure}

Table~\ref{tab:dev} reports the $30$ development items, on which the role prompts, the
\texttt{analyze(C, E, A)} contract and the threshold $\tau$ were tuned before being frozen for the
held-out splits. Across splits, level differences mainly reflect item difficulty rather than
\emph{dev} tuning: the $16$--$19$-point gap between \emph{dev} and \lmsysdojo-100's held-out splits
already appears in unmodified single-session \vanilla{} ($75.8\%$ on \emph{dev} vs.\ $57.0\%$ and
$60.1\%$ held-out; whereas on \lmsysdojo-Ext100's pre-cutoff split \vanilla{} reaches $95.1\%$ and
iterative reaches $111.0\%$, Table~\ref{tab:ext100}); one $K{=}10$ pass over \emph{dev} requires
$300$ builds and benchmarks ($\sim$USD $3{,}000$ and up to $600$ GPU-hours, Table~\ref{tab:cost}),
precluding prompt sweeps, while $\tau{=}0.01$ is unused by the parallel rows and enriches passing
pools across an $80$-fold range $\tau \in [0.0025, 0.2]$; and the $+14$ to $+17$-point parallel
lift holds across all four held-out splits and five other models. Figure~\ref{fig:kcurve} gives the
selection curves by split, and Fig.~\ref{fig:significance} the uncorrected pairwise sign-flip tests.

\paragraph{Extended evaluation on \lmsysdojo-Ext100, statistical tests, and declared metrics.}
Table~\ref{tab:ext100} reports all five metrics on \lmsysdojo-Ext100 ($100$ held-out items; $170$
held-out items combined with \lmsysdojo-100), Table~\ref{tab:ci} gives item-bootstrap $95\%$
confidence intervals across all four held-out splits, Table~\ref{tab:holm} tests the $12$ primary
method and control contrasts as one Holm-corrected paired sign-flip family alongside the three
additional $K{=}10$ coupled-structured and \texttt{corpus/} controls (parallel selection,
structured + parallel over \vanilla{}, and iterative over structured + parallel all satisfy Holm
$p \le 0.025$ on \lmsysdojo-100 and Holm $p \le 0.003$ across all $170$ items, whereas neither
decoupling at equal $K$ nor SQL \texttt{corpus/} access alone differs significantly), and
Table~\ref{tab:declared} rescores every sample on the geometric mean of its PR's declared target
metrics ($+3$ to $+7$ higher points on \lmsysdojo-100 with unchanged method ordering).

\begin{table}[!htbp]
\caption{\textbf{Results on the 30-item development split} (\texttt{claude-opus-5} on Claude Code),
on which prompts, handover rules and $\tau$ were developed. Normalized gain in percent.}
\label{tab:dev}
\begin{center}\small
\input{asset/tabs/t-dev}
\end{center}
\end{table}

\begin{table}[!htbp]
\caption{\textbf{Extended evaluation on \lmsysdojo-Ext100} ($100$ held-out items; $170$ held-out
items combined with \lmsysdojo-100) under the same prompts, budgets, and $\tau{=}0.01$ as
Table~\ref{tab:main}. Normalized gain in percent ($K{=}1$ rows average three runs per item).}
\label{tab:ext100}
\begin{center}\small
\input{asset/tabs/t-ext100}
\end{center}
\end{table}

\begin{table}[!htbp]
\caption{\textbf{Item-bootstrap $95\%$ confidence intervals} on E2E normalized gain across all
four held-out splits ($170$ held-out items). Paired tests in Table~\ref{tab:holm} remove shared
between-item headroom variation.}
\label{tab:ci}
\begin{center}
\resizebox{\textwidth}{!}{\input{asset/tabs/t-ci}}
\end{center}
\end{table}

\begin{table}[!htbp]
\caption{\textbf{Holm-corrected paired sign-flip tests} across the $12$ primary method and
control contrasts (top) and three additional $K{=}10$ control contrasts (bottom; two-sided test on
per-item log differences; including all $15$ in one Holm family leaves every bold contrast at Holm
$p \le 0.033$) over the $70$ held-out items of \lmsysdojo-100 and all $170$ held-out items
(\lmsysdojo-100 + Ext100). Bold indicates Holm $p < 0.05$.}
\label{tab:holm}
\begin{center}
\resizebox{\textwidth}{!}{\input{asset/tabs/t-holm}}
\end{center}
\end{table}

\begin{table}[!htbp]
\caption{\textbf{Task-specific scoring on each PR's declared target metrics} (mean E2E in
parentheses), keeping the same picks as Tables~\ref{tab:main} and~\ref{tab:ext100}.}
\label{tab:declared}
\begin{center}
\resizebox{\textwidth}{!}{\input{asset/tabs/t-declared}}
\end{center}
\end{table}

\subsection{Prediction accuracy and ranking consistency}
\label{app:prediction}

Table~\ref{tab:prediction} measures how well the stated E2E predictions track delivered speedups.
Over individual analyses, predictions correlate more strongly with delivered speedups on the held-out
splits (Spearman
$0.74$--$0.77$) than on dev ($0.52$--$0.55$), and they order within-item pairs better than chance,
although the intervals include chance on dev and for structured analysis on pre-cutoff. The
highest-predicted analysis improves on the pool average on every split and captures part of the
best-of-ten gain. Over all deliveries, free-form and structured analyses are similarly accurate
(capped absolute log error $0.25$ and $0.27$, sign accuracy $0.89$ for both), and both under-claim
on average. Implementers followed the analysis in full in $89\%$ and $85\%$ of attempts.

\begin{table}[!htbp]
\caption{\textbf{Prediction quality and selection across splits}, over delivered, measured analyses
with a stated E2E prediction (brackets: $95\%$ item-bootstrap intervals). \emph{correlation}:
Spearman $\rho$ of predicted versus delivered speedup over all analyses (item level: Fig.~\ref{fig:prediction}); \emph{error}: median multiplicative error;
\emph{ranking consistency}: share of within-item pairs more than $1.075\times$ apart that the
predictions order correctly ($50\%$ is chance); \emph{pool quality}: geometric-mean speedup of the
pool \emph{average}, the highest-predicted \emph{pick} and the post-hoc \emph{best} of ten.}
\label{tab:prediction}
\begin{center}\small
\input{asset/tabs/t-pred}

\end{center}
\end{table}

Table~\ref{tab:pool-pick} separates pool quality (\emph{mean of all ten} and post-hoc \emph{mean
of delivered}) from within-item selection (\emph{pick}) across the held-out $K{=}10$ pools:
pre-cutoff, structure mainly raises pool quality ($64.6\%$ vs.\ $55.1\%$), whereas post-cutoff, pool
means are identical ($62.1\%$ vs.\ $62.2\%$) and structured selection adds $+11.2$ points over its
delivered mean (vs.\ $+4.9$ for free-form).

\begin{table}[!htbp]
\caption{\textbf{Pool quality versus within-item selection} across the held-out $K{=}10$ pools
of \lmsysdojo-100 (E2E normalized gain in percent; \emph{mean of delivered} is a post-hoc diagnostic).}
\label{tab:pool-pick}
\begin{center}\small
\input{asset/tabs/t-pool-pick}
\end{center}
\end{table}

\subsection{A model of parallel selection}
\label{app:formal}

For one item, let $P$ be a candidate's normalized outcome, $(G-1)/(H-1)$ for its speedup $G$ and the
expert's $H$ (\S\ref{app:metric}), with mean $\mu$ and standard deviation $\sigma$ over the policy's
candidates. Parallel selection draws $K$ candidates, keeps the one with the highest score $\hat s$
available before evaluation, and builds and measures only that one. If score and outcome are jointly
Gaussian with correlation $\rho$, the kept candidate's expected outcome is
\begin{equation}
\mathbb{E}[P_{k^*}] \;=\; \mu + \rho\,\sigma\,c_K, \qquad
c_K = \mathbb{E}\big[\max_{k \le K} Z_k\big],\; Z_k \overset{\text{iid}}{\sim} \mathcal{N}(0,1),
\label{eq:f2}
\end{equation}
with $c_1 = 0$, $c_2 = 0.56$, $c_5 = 1.16$ and $c_{10} = 1.54$. The term $\sigma c_K$ is the value of
ordering the $K$ candidates perfectly, and the \emph{ranking precision} $\rho$ is the share of it the
score collects. The single agent states no predicted gain, so its pick is random and stays at $\mu$
for every $K$ (Fig.~\ref{fig:kcurve}). The model needs only a pool of candidates and a score, so
specialized or collaborative analyzers fit it unchanged. It is item-level and Gaussian, whereas
measured outcomes are heavy-tailed; we check its shape on held-out data below.

\paragraph{Ranking analyses rather than patches.}
In gap analysis the score is an analysis's predicted gain $\hat v(a)$, and a patch's outcome is the
analysis's value $v(a)$ plus implementer noise with zero mean and variance $\sigma_I^2$. The noise is
uncorrelated with the score, so Eq.~\ref{eq:f2} becomes
\begin{equation}
\mathbb{E}[P_{k^*}] \;=\; \underbrace{\mu_A}_{\text{pool quality}} \;+\;
\underbrace{\rho_A}_{\text{ranking precision}}\,\sigma_A\,c_K, \qquad
\rho_A = \mathrm{corr}\big(\hat v(a),\, v(a)\big),
\label{eq:f5}
\end{equation}
where $\sigma_A^2$ is the variance of $v(a)$ across analyses and $\sigma^2 = \sigma_A^2 + \sigma_I^2$. More
analyses raise $c_K$; better analyses raise $\mu_A$, $\sigma_A$ or $\rho_A$. Paired per item at $K{=}10$,
structure does both: it raises the weaker pool (pre-cutoff, $+6.7\%$ in log geometric mean of the sampled
analyses) and sharpens the pick on the development split ($+3.7\%$ closer to the item's best). When
implementer noise is small, ranking analyses loses little against ranking built patches: a perfect
score on patches gains only $(\sigma-\sigma_A)\,c_K = \sigma_I^2 c_K/(\sigma+\sigma_A)$ more, second order
in $\sigma_I$. Figure~\ref{fig:variance} is consistent with this regime, although its median-based
statistic does not identify the variance components.

\paragraph{Cost.}
\label{app:formal-why}
With $\kappa_A$, $\kappa_I$ and $\kappa_M$ the costs of one analysis, one implementation and one
measurement on the target deployment, choosing among $K$ analyses costs $K\kappa_A + \kappa_I + \kappa_M$,
while choosing among $B$ built and measured patches costs $B(\kappa_A + \kappa_I + \kappa_M)$ and gains
$\rho_M\,\sigma\,c_B$, where $\rho_M \le 1$ is the ranking precision of a noisy measurement
(Eq.~\ref{eq:m5}). With $\sigma_A \approx \sigma$, the two routes match when $\rho_A c_K = \rho_M c_B$.
At $K{=}10$, the development-fitted $\rho_A$ below puts $\rho_A c_{10}$ at about $c_2$: ten analyses
ranked by their predictions are worth the better of two noiselessly measured patches, for one
implementation and one measurement, and the analysis route keeps improving with $K$
(Fig.~\ref{fig:kcurve}).

\paragraph{Empirical returns up to $K{=}50$ and real-world verification break-even.}
Table~\ref{tab:k50-cost}a extends post-cutoff scaling to $K{=}50$ (implementing and scoring a single
winner per item; per-session and per-item costs in Table~\ref{tab:cost}, \S\ref{app:setup-compare}).
At comparable agent budgets, $30$ decoupled analyses reach $94.2$--$95.7\%$ (USD $163$--$172$) vs.\
$81.7\%$ for $20$ self-selected \vanilla{} runs (USD $169$), and at $K{=}50$ parallel, structured
parallel, and iterative gap analysis reach $99.6\%$, $100.7\%$, and $103.8\%$ (vs.\ $95.1\%$ at USD
$423$ for self-select). In real-world systems engineering, verifying and shipping a performance
optimization carries a substantial fixed deployment price $V$ per tested candidate: beyond exclusive
multi-GPU cluster benchmarks ($2.0$ GPU-h on $8{\times}$H100 even for a single automated pass),
production certification entails multi-workload stress and tail-latency runs, accuracy and regression
suites, canary rollouts, and engineer review, routinely costing hundreds to thousands of dollars per
candidate. Which policy minimizes total cost per gain point $(\text{agent USD} + V)/\text{gain}$
therefore hinges on $V$ (Table~\ref{tab:k50-cost}b, Fig.~\ref{fig:cost-scaling}b): when $V$ is
negligible, single-session \vanilla{} is cheapest per point and wider parallel $K$ dominates per-track
retries; under realistic production verification costs, spending cheap pre-build analytical depth to
avoid wasting a costly verification slot pays off, with structured + parallel becoming cheaper per
point above $V \approx \text{USD }180$ and iterative gap analysis becoming the most cost-effective
policy overall above $V \approx \text{USD }420$.

\begin{table}[!htbp]
\caption{\textbf{Returns to scaling up to $K{=}50$ and verification break-even} on the held-out
post-cutoff split ($n{=}35$, E2E).}
\label{tab:k50-cost}
\begin{center}\footnotesize
\input{asset/tabs/t-k50-cost}
\end{center}
\end{table}

\begin{figure}[!htbp]
\centering
\includegraphics[width=0.86\textwidth]{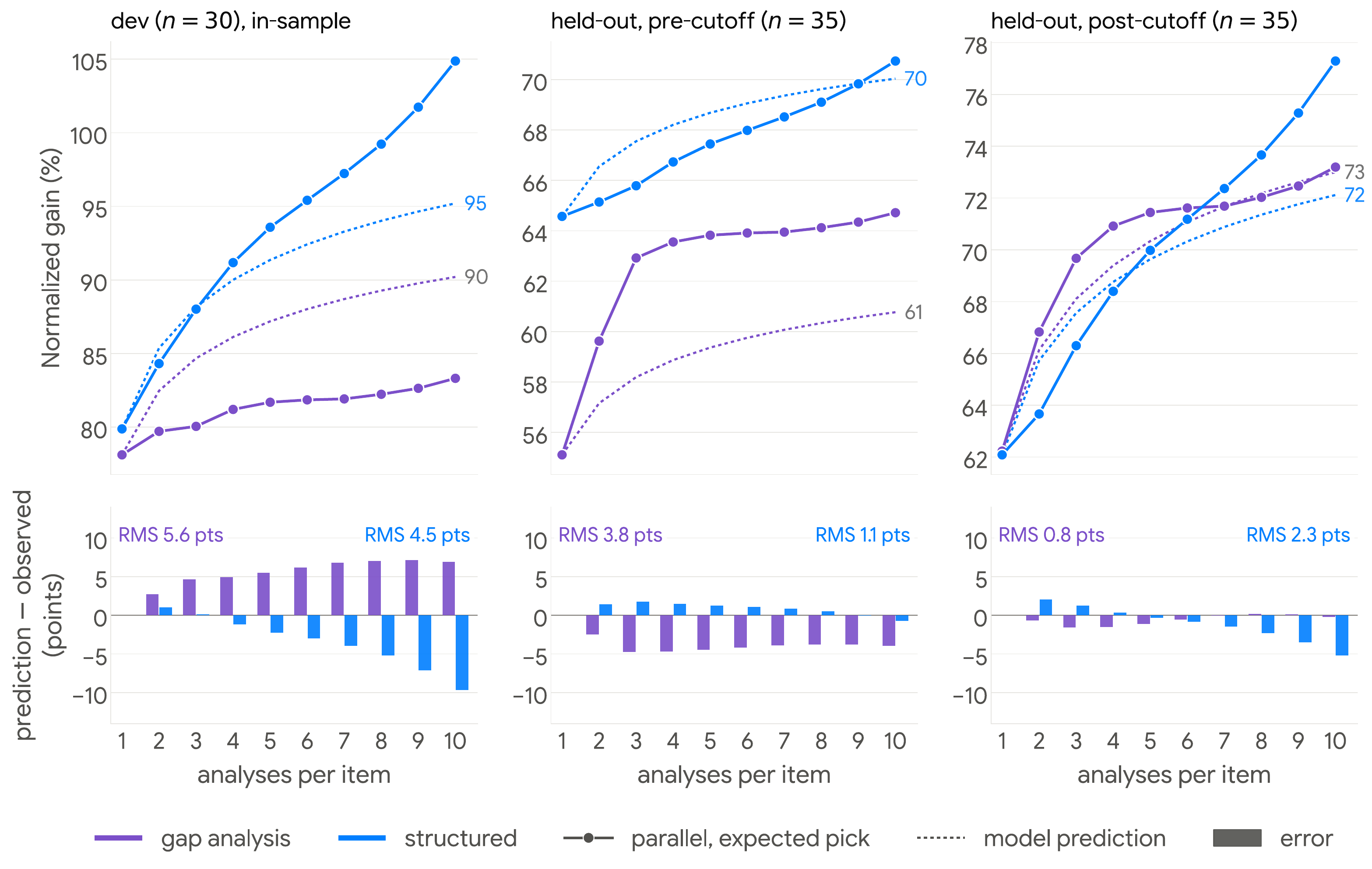}
\caption{\textbf{Transfer of the fitted selection response, given each split's measured pool.}
Dotted: Eq.~\ref{eq:f5}, using the development-fitted $\rho_A$ and each split's measured pool.
Solid: the observed expected pick over $K$ analyses (Fig.~\ref{fig:kcurve}). Below: predicted
minus observed, with the RMS error over $K$.}
\label{fig:eq5}
\end{figure}

\paragraph{Held-out check.}
We fit only $\rho_A$, on the $30$ development items, and carry it unchanged to the held-out splits,
whose measured pools supply $\mu_A$ and $\sigma_A$ (Fig.~\ref{fig:eq5}). It reproduces the held-out
selection curves of structured gap analysis within RMS $1.1$ and $2.3$ points (pre- and post-cutoff),
and those of free-form gap analysis within $3.8$ and $0.8$. The development split itself fits worse
($4.5$ and $5.6$ points): its observed structured curve keeps rising where the Gaussian term flattens, while the free-form curve stays below its prediction. The model
thus summarizes selection within the observed pools; it does not predict the pools.

\subsection{Provenance and check outcomes}
\label{app:provenance}

\begin{figure}[!htbp]
\centering
\includegraphics[width=\textwidth]{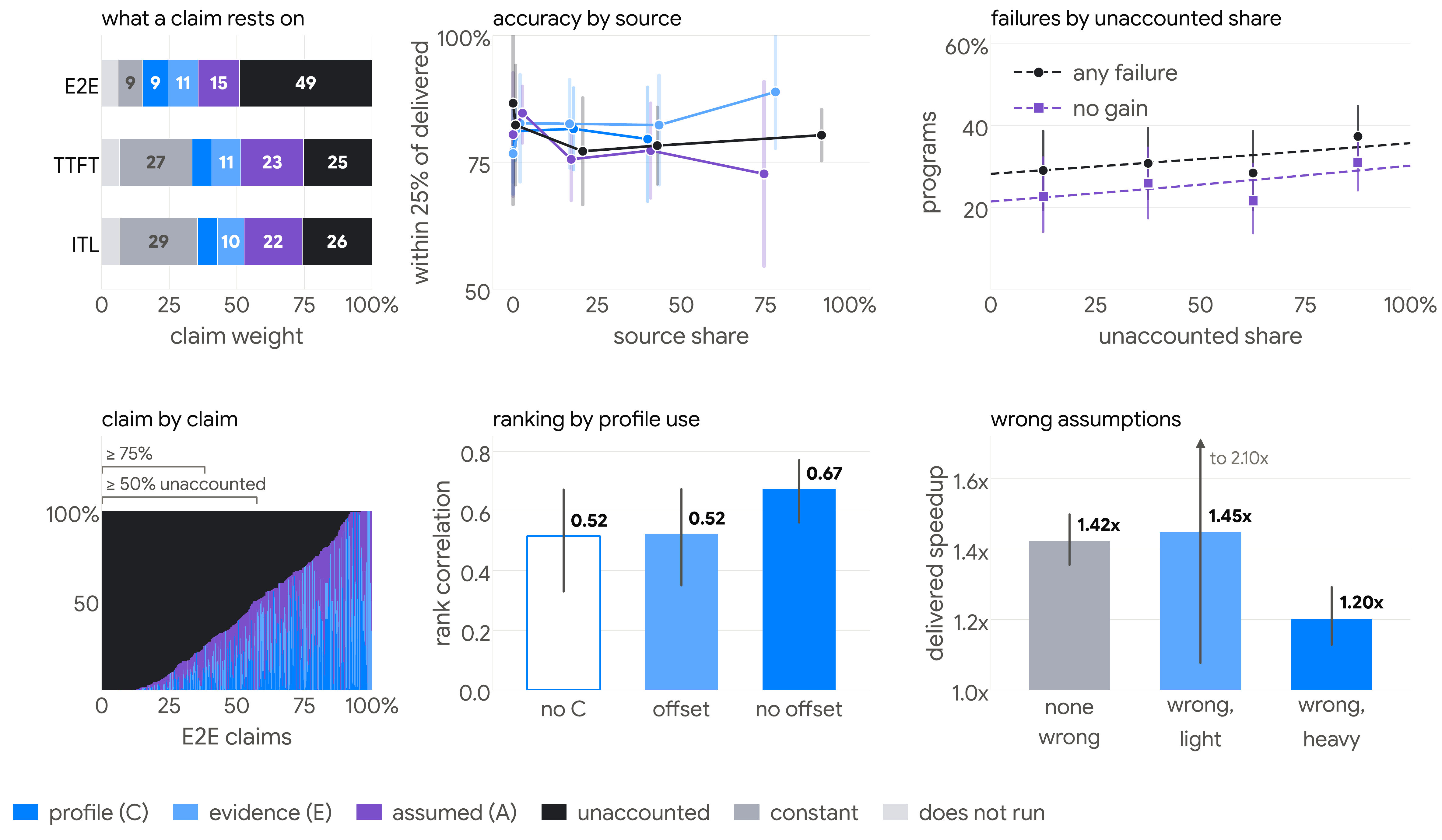}
\caption{\textbf{Source-tracing diagnostics for all 1,000 structured submissions.} Top left: coverage
and input sources per metric. Bottom left: sensitivity shares of each traceable E2E claim. Middle:
prediction accuracy by source share, and rank correlation by profile-sensitivity group (\emph{no C}: zero profile weight; \S\ref{app:profile-groups}). Right:
outcomes by unaccounted sensitivity share, and delivered speedup by the heaviest wrong assumption.
Intervals are $95\%$ bootstrap intervals.}
\label{fig:provenance-detail}
\end{figure}

Figure~\ref{fig:provenance-detail} traces all $1{,}000$ structured submissions. In the $848$ traceable
E2E claims, $58\%$ of sensitivity weight rests on undeclared literals on average, and $21\%$ of the
claims give the profiles no weight. Sensitivity measures how much a prediction depends on an input,
not how much that input contributes to the speedup. Prediction error is similar across source
compositions, and the three profile-sensitivity groups of \S\ref{app:profile-groups} reach rank
correlations of $0.52$ (zero weight), $0.52$ (offset flag) and $0.67$ (no flag). Wrong assumptions hurt when they carry weight: analyses
whose heaviest wrong assumption has sensitivity weight of at least $0.5$ deliver $1.20\times$, against
$1.42\times$ when no assumption is judged wrong ($p{=}0.013$), and the auditor's load-bearing label
agrees with the trace's weight (AUC $0.76$). These findings motivate the two checks. They are
exploratory, since their intervals and tests ignore the clustering of attempts within items.

\begin{figure}[!tbp]
\centering
\includegraphics[width=\textwidth]{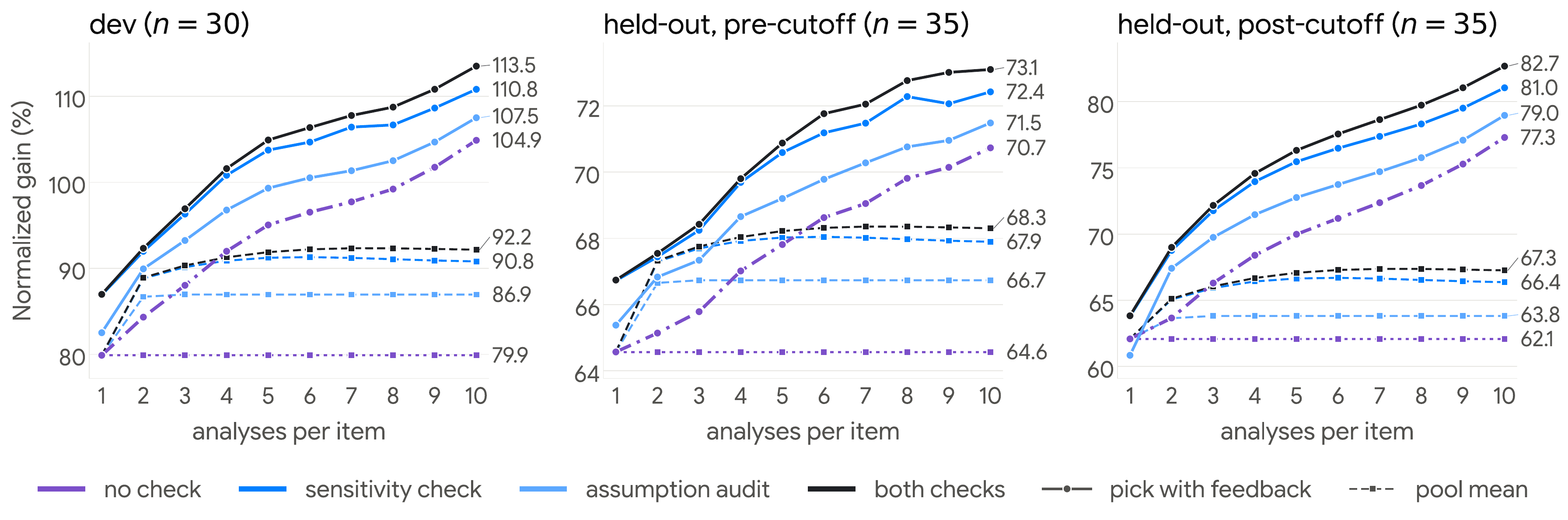}
\caption{\textbf{Iterative gap analysis, per split.} Dashed: the passed-set mean of the original pool
against its unfiltered mean. Solid: the pick after retries against the pick without checks, for each
check and both.}
\label{fig:gates}
\vspace{10pt}
\includegraphics[width=\textwidth]{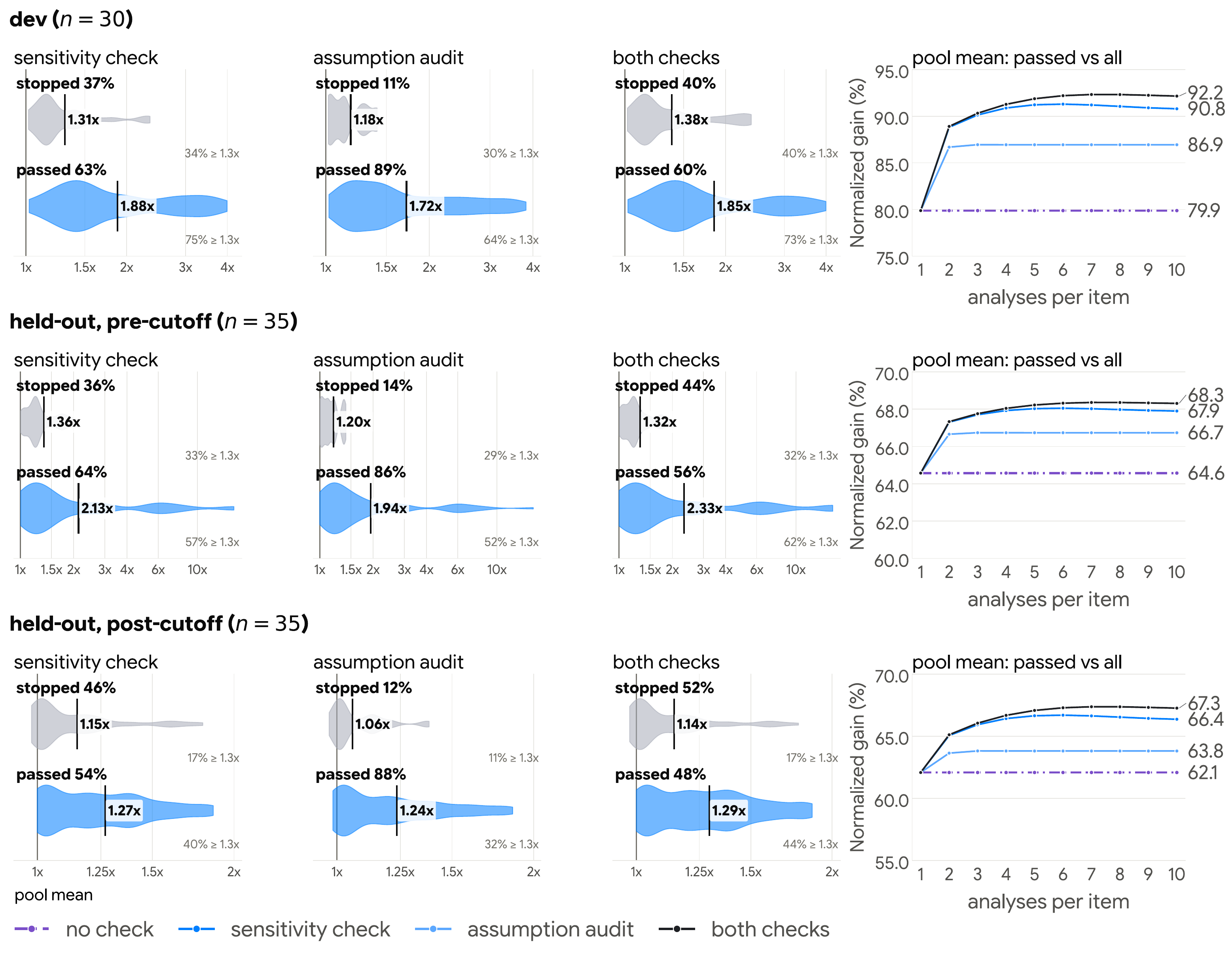}
\caption{\textbf{What the checks stop and pass.} Per split (rows) and check (columns), the delivered
E2E gain of the original analyses the check stops and passes. Right: the expected gain of a draw from
the passed set against the number sampled, compared with no check.}
\label{fig:gate-curves}
\end{figure}

\paragraph{Filtering and iterative selection.}
Every check raises the passed-set mean of the original pool at every $K>1$
(Fig.~\ref{fig:gate-curves}). With retries, both checks together beat either alone and no check on
every split (Fig.~\ref{fig:gates}); over all $100$ items they lift the pick from $83.0\%$ to $87.7\%$
of the expert's gain.

\paragraph{Breakdown of sensitivity-check stops.}
Table~\ref{tab:stops} breaks down the $700$ held-out structured analyses ($10$ per item, $\tau{=}0.01$).
One third of the $300$ stops are execution or zero-leverage failures ($40 + 62$, which alone leave
the post-cutoff passed-set mean unchanged at $61.9\%$ vs.\ $62.1\%$), whereas two thirds ($198$) fail
the claim-to-leverage ratio (median claimed E2E change $2.5\%$ vs.\ $20.5\%$ among passes; applying
$\tau{=}0.01$ lifts the passed-set mean to $66.4\%$, and $+4$ to $+10$ points across $\tau \in
[0.0025, 0.2]$). Premise errors are caught separately by the assumption audit, which fails $96$ of
$700$ analyses ($45$ overlapping; passing both reaches $67.3\%$ post-cutoff).

\begin{table}[!htbp]
\caption{\textbf{Breakdown of sensitivity-check outcomes} across the $700$ held-out structured
analyses of \lmsysdojo-100 ($\tau{=}0.01$). Two thirds of stops fail the claim-to-leverage threshold
rather than crashing or predicting zero change.}
\label{tab:stops}
\begin{center}\small
\resizebox{\textwidth}{!}{\input{asset/tabs/t-stops}}
\end{center}
\end{table}

\subsection{Model-size ablation}
\label{app:modelsize}

Table~\ref{tab:modelsize} replaces Opus~5 with Sonnet~5 in one or both roles on the post-cutoff split
(\S\ref{app:setup-modelsize}). Capacity matters in the analyzer: averaged over the two implementers, a Sonnet analyzer costs
$8$--$12$ points at $K{=}1$ ($12$--$13$ with the Opus implementer held fixed), while a Sonnet implementer of the same analyses costs nothing on
average. With parallel selection, this averaged gap shrinks by $27$--$49\%$ and
the all-Sonnet pipeline beats a single Opus session by $10$--$13$ points. Table~\ref{tab:ext100-roles}
replicates the role-swap ablation on the $50$ post-cutoff items of \lmsysdojo-Ext100 ($85$
post-cutoff items total across both suites): downgrading the analyzer to Sonnet again costs
$10.0$--$11.2$ E2E points at $K{=}1$, whereas downgrading the implementer changes E2E scores by
$+2.0$ and $+0.4$ points.

\begin{table}[!htbp]
\caption{\textbf{Model-size ablation on the post-cutoff split.} Normalized gain in percent with
\texttt{claude-opus-5} (Opus) or \texttt{claude-sonnet-5} (Sonnet) in each role; a row names the
analyzer's model, then the implementer's. Left: gap analysis; right: structured gap analysis.
\emph{+ parallel}: the best-predicted of ten analyses. Bold is best per column.}
\label{tab:modelsize}
\begin{center}\small
\input{asset/tabs/t-modelsize10}
\end{center}
\end{table}

\begin{table}[!htbp]
\caption{\textbf{Model-size role ablation on \lmsysdojo-Ext100 post-cutoff} ($n{=}50$; analyzer
$\to$ implementer). Normalized gain in percent; bold is best per column.}
\label{tab:ext100-roles}
\begin{center}\small
\input{asset/tabs/t-ext100-roles}
\end{center}
\end{table}

\subsection{Generalization across model families and CLIs}
\label{app:modelfamily}

Table~\ref{tab:modelfamily} (\S\ref{sec:exp}) evaluates \texttt{gemini-3.1-pro-high} and
\texttt{gemini-3.8-flash-high} on the Antigravity CLI across the $35$ post-cutoff items of
\lmsysdojo-100: structured parallel gap analysis ($K{=}5$) lifts Gemini 3.1 Pro from $58.4\%$ to
$65.4\%$ E2E ($+7.0$ points; $+11.7$ points TTFT) and Gemini 3.8 Flash from $68.6\%$ to $76.9\%$ E2E
($+8.3$ points; $+13.9$ points TTFT). Table~\ref{tab:ext100-gemini} extends this evaluation to the
$50$ post-cutoff items of \lmsysdojo-Ext100 ($85$ post-cutoff items total), where the same
progression holds: structured parallel gap analysis reaches $62.1\%$ E2E vs.\ $44.7\%$ for \vanilla{}
on Gemini 3.1 Pro ($+17.4$ points) and $77.3\%$ vs.\ $63.2\%$ on Gemini 3.8 Flash ($+14.1$ points).

\begin{table}[!htbp]
\caption{\textbf{Cross-family generalization on \lmsysdojo-Ext100 post-cutoff} ($n{=}50$),
Antigravity CLI. Normalized gain in percent; bold is best per column.}
\label{tab:ext100-gemini}
\begin{center}\small
\input{asset/tabs/t-ext100-gemini}
\end{center}
\end{table}

\subsection{Overlap with the expert's fix}
\label{app:beyond}

Table~\ref{tab:overlap} groups delivered patches by their overlap with the expert's fix. About $40\%$
touch the expert's functions, a third touch other functions in the same files, and a quarter share no
file with it. Patches in the expert's functions beat the expert more often ($46$--$52\%$ against
$22$--$31\%$), but even patches with no file in common beat it on $22$--$27\%$ of gradeable attempts.
Large outliers cannot inflate these shares, although noise can lift a delivery above a reference near
the noise floor (Eq.~\ref{eq:m5}).

\begin{table}[!tb]
\caption{\textbf{Where the agents' patches land, and how often they beat the expert.} Delivered
attempts on all $100$ items, grouped by overlap with the expert's fix: the same functions (hunk-level
Jaccard $\geq 0.5$), other functions in the same files, or no file in common. \emph{ratio}: the
group's share of delivered attempts; $>$\emph{human}: share of its gradeable attempts beating the
expert's E2E gain; \emph{all}: over every gradeable attempt.}
\label{tab:overlap}
\begin{center}\small
\input{asset/tabs/t3-overlap}
\end{center}
\end{table}

\subsection{Open-ended optimization}
\label{app:freeform}

Before building the benchmark, we let Claude Code with Opus~5 optimize pinned vLLM and SGLang
releases on exclusive $8\times$H100 nodes, with no time limit, a benchmark script and the instruction
to keep improving performance. The agent chose its own model, workload and launch configuration, and a
finished patch was scored on mean E2E latency against the best configuration of the unpatched engine,
so configuration tuning earned nothing. Over about two thousand commits, none of the $150$ attempts the
agents declared finished cleared the $1.075\times$ noise floor (Table~\ref{tab:sparse}a). Without a
reference, the headroom of a self-chosen setup is unknown; the constructor instead takes both the setup
and a measured reference from an eligible merged fix (Table~\ref{tab:sparse}b).

\begin{table}[!htbp]
\caption{\textbf{Open-ended optimization and eligible fixes in engine history.} (a) Open-ended
attempts on a pinned engine, scored on mean E2E latency against an optimally configured baseline.
(b) Pull requests merged into the two engines by 2026-09-05, and the share the scan admits as
eligible (\S\ref{app:dojo-pipeline}).}
\label{tab:sparse}
\begin{center}\small
\begin{minipage}[t]{0.58\textwidth}\centering
\textbf{(a) Open-ended optimization}\\[3pt]
\begin{tabular}{@{}lrrrr@{}}
\toprule
engine & attempts & median & best & above noise \\
\midrule
vLLM & 121 & $+1.8\%$ & $+2.6\%$ & 0 \\
SGLang   &  29 & $-0.8\%$ & $+2.4\%$  & 0 \\
\midrule
total  & 150 & & & \textbf{0 (0\%)} \\
\bottomrule
\end{tabular}
\end{minipage}\hfill
\begin{minipage}[t]{0.40\textwidth}\centering
\textbf{(b) Upstream history}\\[3pt]
\begin{tabular}{@{}lrr@{}}
\toprule
repo & merged PRs & eligible PRs \\
\midrule
vLLM   & 20{,}969 & 607 (2.9\%) \\
SGLang & 18{,}442 & 293 (1.6\%) \\
\midrule
total  & \textbf{39{,}411} & \textbf{900 (2.3\%)} \\
\bottomrule
\end{tabular}
\end{minipage}
\end{center}
\end{table}

%% file: asset/tabs/t-dev.tex
\setlength{\tabcolsep}{5pt}
\begin{tabular}{@{}l ccccc@{}}
\toprule
& \multicolumn{5}{c}{dev ($n{=}30$)} \\
\cmidrule(lr){2-6}
setup & E2E & TTFT & ITL & TPS & RPS \\
\midrule
\vanilla{}                                      & 75.8 & 80.9 & 74.7 & 83.5 & 86.5 \\
\addlinespace[2pt]
Gap analysis                                 & 78.1 & 85.6 & 79.3 & 87.1 & 86.3 \\
\quad + parallel                             & 83.3 & 87.3 & 84.3 & 88.6 & 88.6 \\
\addlinespace[2pt]
Structured gap analysis                      & 79.9 & 79.6 & 83.6 & 89.5 & 88.7 \\
\quad + parallel                             & \underline{104.9} & \underline{102.5} & \underline{138.4} & \underline{108.8} & \underline{104.6} \\
\quad\quad + iterative                       & \textbf{113.5} & \textbf{109.6} & \textbf{151.8} & \textbf{119.2} & \textbf{114.2} \\
\bottomrule
\end{tabular}

%% file: asset/tabs/t-ext100.tex
\setlength{\tabcolsep}{5pt}
\begin{tabular}{@{}l ccccc @{\hspace{10pt}} ccccc@{}}
\toprule
& \multicolumn{5}{c}{Ext100, pre-cutoff ($n{=}50$)} & \multicolumn{5}{c}{Ext100, post-cutoff ($n{=}50$)} \\
\cmidrule(lr){2-6} \cmidrule(lr){7-11}
setup & E2E & TTFT & ITL & TPS & RPS & E2E & TTFT & ITL & TPS & RPS \\
\midrule
\vanilla{}                                      & 95.1 & 106.8 & 88.3 & 85.8 & 85.9 & 64.6 & 89.6 & 53.7 & 64.1 & 64.5 \\
Gap analysis                                    & 96.3 & 108.5 & 86.9 & 86.8 & 87.2 & 68.1 & 94.8 & 54.8 & 65.2 & 65.5 \\
\quad + parallel ($K{=}10$)                     & 109.8 & \underline{139.3} & 95.0 & 89.4 & 89.3 & \underline{82.8} & 99.1 & 59.6 & 83.1 & \underline{81.0} \\
\addlinespace[2pt]
Structured gap analysis                         & 96.6 & 121.4 & 86.7 & 89.0 & 89.2 & 66.1 & 90.9 & 55.4 & 67.2 & 67.4 \\
\quad + parallel ($K{=}10$)                     & \underline{110.9} & 120.0 & \textbf{102.3} & \underline{96.9} & \underline{96.2} & 80.2 & \textbf{125.7} & \underline{59.8} & \underline{84.9} & 78.9 \\
\quad\quad + iterative ($K{=}10$)               & \textbf{111.0} & \textbf{147.6} & \underline{99.9} & \textbf{97.6} & \textbf{97.6} & \textbf{86.1} & \underline{113.0} & \textbf{66.0} & \textbf{88.6} & \textbf{83.3} \\
\bottomrule
\end{tabular}

%% file: asset/tabs/t-ci.tex
\setlength{\tabcolsep}{5pt}
\begin{tabular}{@{}l cccc@{}}
\toprule
\tabhead setup & \lmsysdojo-100 pre ($n{=}35$) & \lmsysdojo-100 post ($n{=}35$) & Ext100 pre ($n{=}50$) & Ext100 post ($n{=}50$) \\
\midrule
\vanilla{}                          & 57.0 [38.1, 76.8] & 60.1 [40.8, 81.3] & 95.1 [76.3, 114.7] & 64.6 [46.9, 82.6] \\
\quad + ranker ($K{=}10$)           & 58.3 [38.8, 77.1] & 65.6 [47.3, 85.2] & --- & --- \\
\quad + self-select ($K{=}10$)      & 62.4 [41.1, 81.9] & 70.0 [47.9, 91.7] & --- & --- \\
\addlinespace[2pt]
Gap analysis                        & 55.1 [37.1, 74.0] & 62.2 [42.2, 84.0] & 96.3 [75.1, 113.9] & 68.1 [51.2, 85.7] \\
\quad + corpus access               & 56.3 [35.9, 76.1] & 61.3 [42.0, 82.9] & --- & --- \\
\quad + parallel ($K{=}10$)         & 64.7 [46.1, 82.9] & 73.2 [53.1, 96.9] & 109.8 [84.7, 129.8] & 82.8 [62.9, 101.7] \\
\addlinespace[2pt]
Structured gap analysis             & 64.6 [45.4, 83.5] & 62.1 [40.4, 85.7] & 96.6 [74.3, 118.1] & 66.1 [47.1, 85.4] \\
\quad + parallel ($K{=}10$)         & 70.7 [52.4, 88.6] & 77.3 [54.1, 101.1] & 110.9 [88.6, 133.3] & 80.2 [60.1, 99.4] \\
\quad\quad + iterative ($K{=}10$)   & 73.1 [52.1, 92.3] & 82.7 [53.8, 106.5] & 111.0 [84.7, 131.7] & 86.1 [64.2, 105.4] \\
\bottomrule
\end{tabular}

%% file: asset/tabs/t-holm.tex
\setlength{\tabcolsep}{4pt}
\begin{tabular}{@{}l c rr c r@{}}
\toprule
\tabhead & \multicolumn{3}{c}{\lmsysdojo-100 ($n{=}70$)} & \multicolumn{2}{c}{All held-out ($n{=}170$)} \\
\cmidrule(lr){2-4} \cmidrule(lr){5-6}
\tabhead contrast & $\Delta$ pts [95\% CI] & $p$ & Holm $p$ & $\Delta$ pts [95\% CI] & Holm $p$ \\
\midrule
+ iterative $-$ structured + par. & +3.2 [+1.7, +4.7] & $<$0.001 & \textbf{0.001} & +3.2 [+1.9, +4.5] & \textbf{$<$0.001} \\
structured + par. $-$ gap + par. & +5.3 [$-$3.7, +14.9] & 0.25 & 1.00 & +2.6 [$-$5.4, +10.9] & 1.00 \\
gap analysis $-$ \vanilla{} & $-$0.7 [$-$6.2, +4.2] & 0.79 & 1.00 & +0.6 [$-$3.9, +5.2] & 1.00 \\
gap + par. $-$ gap analysis & +9.9 [+4.9, +15.1] & $<$0.001 & \textbf{0.001} & +11.8 [+7.3, +16.4] & \textbf{$<$0.001} \\
structured + par. $-$ \vanilla{} & +14.5 [+4.9, +24.8] & 0.003 & \textbf{0.025} & +15.0 [+6.5, +23.9] & \textbf{0.003} \\
gap + par. $-$ \vanilla{} & +9.2 [+0.9, +17.9] & 0.030 & 0.24 & +12.4 [+5.0, +20.1] & \textbf{0.005} \\
structured + par. $-$ structured & +8.7 [+3.5, +14.0] & $<$0.001 & \textbf{0.009} & +11.1 [+6.5, +15.7] & \textbf{$<$0.001} \\
structured $-$ gap analysis & +6.5 [$-$0.7, +15.9] & 0.13 & 0.80 & +3.3 [$-$4.2, +11.1] & 1.00 \\
structured $-$ \vanilla{} & +5.8 [$-$2.3, +14.4] & 0.21 & 1.00 & +4.0 [$-$4.1, +12.2] & 1.00 \\
+ self-select $-$ gap + par. & $-$2.5 [$-$11.2, +6.6] & 0.59 & 1.00 & --- & --- \\
structured + par. $-$ self-select & +7.9 [$-$1.2, +17.4] & 0.089 & 0.62 & --- & --- \\
+ corpus access $-$ gap analysis & +0.6 [$-$7.7, +9.3] & 0.89 & 1.00 & --- & --- \\
\midrule
+ self-select + struct. $-$ struct. + par. & $-$3.4 [$-$12.3, +5.9] & 0.47 & 1.00 & --- & --- \\
+ corpus + par. $-$ gap + par. & $-$0.5 [$-$9.3, +8.8] & 0.92 & 1.00 & --- & --- \\
structured + par. $-$ corpus + par. & +5.9 [$-$3.2, +15.4] & 0.21 & 1.00 & --- & --- \\
\bottomrule
\end{tabular}

%% file: asset/tabs/t-declared.tex
\setlength{\tabcolsep}{4.8pt}
\begin{tabular}{@{}l ccccc@{}}
\toprule
\tabhead setup & dev ($n{=}30$) & pre ($n{=}35$) & post ($n{=}35$) & Ext100 pre ($n{=}50$) & Ext100 post ($n{=}50$) \\
\midrule
\vanilla{}                        & 76.8 (75.8) & 60.9 (57.0) & 65.2 (60.1) & 100.3 (95.1) & 65.5 (64.6) \\
Gap analysis                      & 81.9 (78.1) & 59.5 (55.1) & 66.2 (62.2) & 100.6 (96.3) & 72.0 (68.1) \\
\quad + parallel ($K{=}10$)       & 90.1 (83.3) & 70.1 (64.7) & 78.5 (73.2) & 112.1 (109.8) & 86.9 (82.8) \\
Structured gap analysis           & 77.5 (79.9) & 68.7 (64.6) & 65.7 (62.1) & 96.2 (96.6) & 67.0 (66.1) \\
\quad + parallel ($K{=}10$)       & 103.4 (104.9) & 74.1 (70.7) & 84.6 (77.3) & 111.9 (110.9) & 83.8 (80.2) \\
\quad\quad + iterative ($K{=}10$) & \textbf{112.3} (\textbf{113.5}) & \textbf{75.6} (\textbf{73.1}) & \textbf{88.7} (\textbf{82.7}) & \textbf{114.0} (\textbf{111.0}) & \textbf{90.5} (\textbf{86.1}) \\
\bottomrule
\end{tabular}

%% file: asset/tabs/t-pred.tex
\setlength{\tabcolsep}{4pt}
\begin{tabular}{@{}l ccc @{\hspace{10pt}} ccc@{}}
\toprule
& \multicolumn{3}{c}{prediction quality} & \multicolumn{3}{c}{pool quality (E2E speedup)} \\
\cmidrule(lr){2-4} \cmidrule(lr){5-7}
setup & correlation $\uparrow$ & error $\downarrow$ & \makecell{ranking\\consistency $\uparrow$} & average & pick & best \\
\midrule
\multicolumn{7}{@{}l}{\textit{Dev}} \\
  \quad Gap analysis  & 0.52 {\scriptsize [0.21, 0.73]} & 1.14$\times$ {\scriptsize [1.11, 1.25]} & 62\% {\scriptsize [45, 80]} & 1.63$\times$ & 1.65$\times$ & 1.77$\times$ \\
  \quad Structured    & 0.55 {\scriptsize [0.29, 0.73]} & 1.18$\times$ {\scriptsize [1.12, 1.29]} & 60\% {\scriptsize [40, 80]} & 1.65$\times$ & 1.85$\times$ & 1.89$\times$ \\
\addlinespace[3pt]
\multicolumn{7}{@{}l}{\textit{Held-out, pre-cutoff}} \\
  \quad Gap analysis  & 0.77 {\scriptsize [0.56, 0.89]} & 1.14$\times$ {\scriptsize [1.06, 1.20]} & 76\% {\scriptsize [56, 92]} & 1.72$\times$ & 1.82$\times$ & 1.84$\times$ \\
  \quad Structured    & 0.76 {\scriptsize [0.52, 0.90]} & 1.15$\times$ {\scriptsize [1.08, 1.18]} & 65\% {\scriptsize [46, 82]} & 1.84$\times$ & 1.88$\times$ & 1.96$\times$ \\
\addlinespace[3pt]
\multicolumn{7}{@{}l}{\textit{Held-out, post-cutoff}} \\
  \quad Gap analysis  & 0.75 {\scriptsize [0.60, 0.83]} & 1.04$\times$ {\scriptsize [1.03, 1.08]} & 73\% {\scriptsize [61, 84]} & 1.24$\times$ & 1.27$\times$ & 1.34$\times$ \\
  \quad Structured    & 0.74 {\scriptsize [0.55, 0.87]} & 1.02$\times$ {\scriptsize [1.01, 1.05]} & 70\% {\scriptsize [58, 81]} & 1.23$\times$ & 1.29$\times$ & 1.44$\times$ \\
\bottomrule
\end{tabular}

%% file: asset/tabs/t-pool-pick.tex
\setlength{\tabcolsep}{8pt}
\begin{tabular}{@{}l ccc@{}}
\toprule
\tabhead held-out $K{=}10$ pool & mean of all ten & mean of delivered & pick \\
\midrule
pre-cutoff, gap analysis          & 55.1 & 60.5 & 64.7 \\
pre-cutoff, structured            & 64.6 & 67.1 & 70.7 \\
post-cutoff, gap analysis         & 62.2 & 68.3 & 73.2 \\
post-cutoff, structured           & 62.1 & 66.1 & 77.3 \\
\bottomrule
\end{tabular}

%% file: asset/tabs/t-k50-cost.tex
\setlength{\tabcolsep}{5pt}
\textbf{(a) Post-cutoff scaling to $K{=}50$} (implementing and scoring a single winner per item; agent USD / E2E gain)\par\vspace{2pt}
\resizebox{\textwidth}{!}{
\begin{tabular}{@{}l cccccc@{}}
\toprule
\tabhead configuration & $K{=}1$ & $K{=}10$ & $K{=}20$ & $K{=}30$ & $K{=}40$ & $K{=}50$ \\
\midrule
\vanilla{} + self-select: USD / gain (\%) & 8.5 / 60.1 & 84.6 / 70.0 & 169.2 / 81.7 & 253.8 / 89.7 & 338.4 / 94.5 & 423.0 / 95.1 \\
Gap analysis + parallel: USD / gain (\%)  & 9.7 / 62.2 & 57.3 / 73.2 & 110.1 / 85.5 & 162.9 / 94.2 & 215.7 / 99.1 & 268.5 / 99.6 \\
Structured + parallel: USD / gain (\%)    & 10.0 / 62.1 & 60.3 / 77.3 & 116.1 / 91.1 & 171.9 / 95.7 & 227.7 / 98.9 & 283.5 / \underline{100.7} \\
\quad + iterative: USD / gain (\%)        & 13.4 / 63.8 & 94.0 / 82.7 & 183.6 / 93.9 & 273.2 / 97.9 & 362.8 / 101.9 & 452.4 / \textbf{103.8} \\
\bottomrule
\end{tabular}}

\vspace{6pt}
\textbf{(b) Total cost per gain point}, $(\text{agent USD} + V)/\text{gain}$, across verification prices $V$ ($K{=}10$ menu, post-cutoff)\par\vspace{2pt}
\resizebox{\textwidth}{!}{
\begin{tabular}{@{}l r r cccc@{}}
\toprule
\tabhead configuration & agent USD & gain (\%) & $V{=}\text{USD }0$ & $V{=}\text{USD }200$ & $V{=}\text{USD }500$ & $V{=}\text{USD }1{,}000$ \\
\midrule
\vanilla{} ($K{=}1$)                & 7.49  & 60.1 & \textbf{0.12} & 3.45 & 8.44 & 16.76 \\
\quad + ranker ($K{=}10$)           & 75.02 & 65.6 & 1.14 & 4.19 & 8.77 & 16.39 \\
\quad + self-select ($K{=}10$)      & 84.60 & 70.0 & 1.21 & 4.07 & 8.35 & 15.49 \\
Gap analysis + parallel ($K{=}10$)  & 57.26 & 73.2 & 0.78 & 3.51 & 7.61 & 14.44 \\
Structured + parallel ($K{=}10$)    & 60.26 & 77.3 & 0.78 & \textbf{3.37} & 7.25 & 13.72 \\
\quad + iterative ($K{=}10$)        & 94.03 & 82.7 & 1.14 & 3.56 & \textbf{7.18} & \textbf{13.23} \\
\bottomrule
\end{tabular}}

%% file: asset/tabs/t-stops.tex
\setlength{\tabcolsep}{7pt}
\begin{tabular}{@{}l r r@{}}
\toprule
\tabhead sensitivity-check outcome ($700$ held-out structured analyses, $\tau{=}0.01$) & count (share) & delivered E2E geomean \\
\midrule
pass & 400 (57.1\%) & $1.67\times$ \\
stop: program did not run & 40 (5.7\%) & $1.47\times$ \\
\quad handle misuse ($A$, $E$ or $C$ used as a dict, iterable or callable) & 22 & \\
\quad SQL error (missing table, bad SQL) & 9 & \\
\quad \texttt{assume.yaml} unparseable & 9 & \\
stop: zero leverage on every metric & 62 (8.9\%) & $1.39\times$ \\
\quad predicts exactly $0\%$ on every metric & 42 & \\
\quad nonzero prediction rounded below tracer step & 20 & \\
stop: claim-to-leverage ratio below $\tau$ & 198 (28.3\%) & $1.20\times$ \\
\quad a claim of $1\%$ or more on some metric & 155 & \\
\quad every claim under $1\%$ & 43 & \\
\bottomrule
\end{tabular}

%% file: asset/tabs/t-modelsize10.tex
\setlength{\tabcolsep}{3pt}
\begin{tabular}{@{}l ccccc @{\hspace{9pt}} ccccc@{}}
\toprule
& \multicolumn{5}{c}{Gap analysis} & \multicolumn{5}{c}{Structured gap analysis} \\
\cmidrule(lr){2-6} \cmidrule(lr){7-11}
setup & E2E & TTFT & ITL & TPS & RPS & E2E & TTFT & ITL & TPS & RPS \\
\midrule
\multicolumn{11}{@{}l}{\textit{Single agent (vanilla)}} \\
  \quad Opus                                 & 60.1 & 61.6 & 44.4 & 60.7 & 61.3 & \multicolumn{5}{c}{---} \\
  \quad Sonnet                               & 46.9 & 53.7 & 37.3 & 49.0 & 49.5 & \multicolumn{5}{c}{---} \\
\addlinespace[3pt]
\multicolumn{11}{@{}l}{\textit{Analyzer $\to$ implementer}} \\
  \quad Opus analyzer $\to$ Opus impl.        & 62.2 & 65.6 & 51.3 & 61.5 & 62.9 & 62.1 & 57.7 & 62.8 & 62.0 & 62.6 \\
  \quad\quad + parallel                           & \textbf{73.2} & 72.9 & \textbf{59.1} & 71.6 & 72.3 & 77.3 & 85.7 & \textbf{73.2} & 75.4 & 75.4 \\
  \quad Sonnet analyzer $\to$ Sonnet impl.    & 57.4 & 62.1 & 47.3 & 56.5 & 57.7 & 51.4 & 44.9 & 40.9 & 52.1 & 54.2 \\
  \quad\quad + parallel                           & 72.7 & 66.6 & 52.6 & \textbf{74.2} & \textbf{74.5} & 70.0 & 57.2 & 63.0 & 72.2 & 73.8 \\
  \quad Sonnet analyzer $\to$ Opus impl.      & 49.5 & 51.4 & 38.6 & 49.9 & 53.2 & 50.0 & 55.5 & 35.6 & 51.2 & 53.3 \\
  \quad\quad + parallel                           & 64.4 & 55.8 & 43.8 & 67.4 & 69.8 & 68.4 & 68.1 & 57.3 & 71.2 & 72.9 \\
  \quad Opus analyzer $\to$ Sonnet impl.      & 61.5 & 66.9 & 45.8 & 59.7 & 61.6 & 63.5 & 74.0 & 47.9 & 64.3 & 65.9 \\
  \quad\quad + parallel                           & 72.5 & \textbf{74.2} & 53.5 & 69.7 & 71.0 & \textbf{78.8} & \textbf{103.2} & 57.9 & \textbf{77.9} & \textbf{78.9} \\
\bottomrule
\end{tabular}

%% file: asset/tabs/t-ext100-roles.tex
\setlength{\tabcolsep}{4pt}
\begin{tabular}{@{}l ccccc @{\hspace{10pt}} ccccc@{}}
\toprule
& \multicolumn{5}{c}{Gap analysis} & \multicolumn{5}{c}{Structured gap analysis} \\
\cmidrule(lr){2-6} \cmidrule(lr){7-11}
analyzer $\to$ impl.\ (Ext100 post, $n{=}50$) & E2E & TTFT & ITL & TPS & RPS & E2E & TTFT & ITL & TPS & RPS \\
\midrule
Opus, single agent             & 64.6 & 89.6 & 53.7 & 64.1 & 64.5 & --- & --- & --- & --- & --- \\
Sonnet, single agent           & 34.0 & 31.7 & 20.7 & 36.0 & 36.7 & --- & --- & --- & --- & --- \\
\addlinespace[2pt]
Opus $\to$ Opus                & 68.1 & 94.8 & 54.8 & 65.2 & 65.5 & 66.1 & 90.9 & 55.4 & 67.2 & 67.4 \\
\quad + parallel ($K{=}10$)    & 82.8 & \textbf{99.1} & 59.6 & \textbf{83.1} & 81.0 & \textbf{80.2} & \textbf{125.7} & \textbf{59.8} & \textbf{84.9} & \textbf{78.9} \\
Sonnet $\to$ Sonnet            & 57.4 & 61.5 & 49.3 & 60.3 & 61.5 & 54.8 & 52.3 & 41.5 & 56.5 & 58.3 \\
\quad + parallel ($K{=}10$)    & 67.6 & 65.9 & 51.9 & 70.4 & 70.6 & 61.0 & 54.5 & 53.8 & 64.4 & 65.7 \\
Sonnet $\to$ Opus              & 58.1 & 53.2 & 48.8 & 57.9 & 60.5 & 54.9 & 49.0 & 44.8 & 57.9 & 59.5 \\
\quad + parallel ($K{=}10$)    & 75.1 & 68.9 & 58.5 & 79.8 & 81.7 & 64.9 & 74.1 & 53.5 & 68.4 & 69.8 \\
Opus $\to$ Sonnet              & 70.1 & 72.6 & 56.8 & 67.4 & 68.9 & 66.5 & 69.2 & 57.2 & 66.7 & 68.0 \\
\quad + parallel ($K{=}10$)    & \textbf{83.7} & 87.1 & \textbf{64.5} & 82.6 & \textbf{83.7} & 76.9 & 96.6 & 57.1 & 77.9 & 78.7 \\
\bottomrule
\end{tabular}

%% file: asset/tabs/t-ext100-gemini.tex
\setlength{\tabcolsep}{4pt}
\begin{tabular}{@{}l ccccc @{\hspace{10pt}} ccccc@{}}
\toprule
& \multicolumn{5}{c}{\makecell{Gemini 3.1 Pro\\(\texttt{gemini-3.1-pro-high})}} & \multicolumn{5}{c}{\makecell{Gemini 3.8 Flash\\(\texttt{gemini-3.8-flash-high})}} \\
\cmidrule(lr){2-6} \cmidrule(lr){7-11}
setup (Ext100 post-cutoff, $n{=}50$) & E2E & TTFT & ITL & TPS & RPS & E2E & TTFT & ITL & TPS & RPS \\
\midrule
\vanilla{}                                  & 44.7 & 49.6 & 29.8 & 44.4 & 44.4 & 63.2 & 68.0 & 59.8 & 63.1 & 65.5 \\
Gap analysis                                & 56.0 & \textbf{65.8} & 41.0 & 57.0 & 58.2 & 68.9 & 71.6 & 57.0 & 68.6 & 69.3 \\
\quad + parallel ($K{=}5$)                  & \textbf{62.8} & 65.2 & \textbf{58.3} & 61.8 & 62.6 & 76.9 & \textbf{89.8} & 71.2 & \textbf{77.3} & \textbf{78.0} \\
Structured gap analysis                     & 53.3 & 49.9 & 46.0 & 53.2 & 54.3 & 66.9 & 78.8 & 60.8 & 66.3 & 67.6 \\
\quad + parallel ($K{=}5$)                  & 62.1 & \textbf{65.8} & 56.8 & \textbf{63.0} & \textbf{64.2} & \textbf{77.3} & 82.1 & \textbf{71.5} & 73.8 & 74.4 \\
\bottomrule
\end{tabular}

%% file: asset/tabs/t3-overlap.tex
\setlength{\tabcolsep}{5pt}
\begin{tabular}{@{}l cc cc cc c@{}}
\toprule
& \multicolumn{2}{c}{same file + func} & \multicolumn{2}{c}{same file + diff func} & \multicolumn{2}{c}{diff file} & all \\
\cmidrule(lr){2-3} \cmidrule(lr){4-5} \cmidrule(lr){6-7} \cmidrule(lr){8-8}
setup & ratio & $>$human & ratio & $>$human & ratio & $>$human & $>$human \\
\midrule
\vanilla{}                        & 42.6\% & 52.3\% & 32.6\% & 30.6\% & 24.8\% & 21.9\% & 37.5\% \\
Gap analysis                   & 38.9\% & 46.5\% & 31.8\% & 31.4\% & 29.3\% & 24.7\% & 35.1\% \\
Structured gap analysis          & 39.4\% & 48.0\% & 33.7\% & 28.3\% & 26.9\% & 26.7\% & 35.2\% \\
\bottomrule
\end{tabular}

%% file: appendix/qualitative.tex
\section{Qualitative Studies and Examples}
\label{app:qualitative}

The examples are deliveries from the main run (\S\ref{sec:k}). Gains are E2E speedups over the sealed
baseline; ``expert'' is the reference fix measured on the same hardware.

\subsection{Optimization mechanisms}
\label{app:qual-gallery}

Table~\ref{tab:qual-gallery} groups seven mechanisms by bottleneck; most were found independently in
several attempts.

\begin{table}[!htb]
\caption{Seven mechanisms across three recurring bottleneck classes. The \emph{agent} and \emph{expert} columns give E2E speedups
over the sealed baseline for a representative structured attempt and for the reference fix. Two beat the expert by fixing a
different root cause (8940, 12185); one improves the algorithmic complexity of the expert's own function (4696); the other
four land within about $10\%$ of the expert.}
\label{tab:qual-gallery}
\centering
\small
\setlength{\tabcolsep}{4pt}
\renewcommand{\arraystretch}{1.15}
\begin{tabular}{@{}l p{0.62\linewidth} c c@{}}
\toprule
\tabhead item & where the gap is, and the mechanism the agent implemented & agent & expert \\
\midrule
\tabgroup \multicolumn{4}{@{}l}{\textit{Quadratic bookkeeping on the engine thread}} \\
vLLM 4696 & Memoize chained prefix-cache hashes instead of recomputing the whole prefix
(\S\ref{app:qual-deep}). & $1.65\times$ & $1.29\times$ \\
vLLM 3469 & Prompt-logprob detokenization re-converted the whole prefix at every position. Carry the incremental
state forward. & $8.45\times$ & $8.97\times$ \\
vLLM 44212 & Three per-step loops re-scanned a request's 200 images to find nothing to do, on 2000 decode
steps. Skip once decoding is past the last image. & $1.87\times$ & $1.78\times$ \\
\addlinespace[3pt]
\tabgroup \multicolumn{4}{@{}l}{\textit{Kernel geometry built for many tenants, paid by one}} \\
SGLang 8940 & Collapse one-adapter decode into one segment instead of one per request
(\S\ref{app:qual-8940}). & $1.78\times$ & $1.22\times$ \\
vLLM 12185 & Int4 MoE launched one kernel per expert, 2880 per token at batch one. Dequantize experts once at load. & $2.35\times$ & $1.90\times$ \\
\addlinespace[3pt]
\tabgroup \multicolumn{4}{@{}l}{\textit{A cache that was off, or an invariant fetched per request}} \\
vLLM 16725 & The Outlines grammar cache was disabled with nothing in its place; the same 20-second automaton was
rebuilt for each request. Add a bounded in-memory cache. & $6.44\times$ & $7.12\times$ \\
vLLM 14223 & The API server validated the model's generation config against the Hugging Face Hub on every
request, blocking the event loop. Cache it once per process. & $17.2\times$ & $17.0\times$ \\
\bottomrule
\end{tabular}
\end{table}

\subsection{Prefix-cache hashing (vLLM 4696)}
\label{app:qual-deep}

\begin{figure}[!htb]
\centering
\begin{tikzpicture}[x=1mm,y=1mm,font=\sffamily]
  \node[anchor=west,font=\sffamily\footnotesize\bfseries,text=themeblack] at (0,35) {Before};
  \node[anchor=west,font=\sffamily\scriptsize,text=themedeepgray] at (0,30.5) {block $i$ hashes tokens $0\ldots16(i{+}1)$};
  \foreach \i/\w in {0/4,1/8,2/12,3/16,4/20,5/24,6/28} {
    \fill[themelightgray] (0,25-3.2*\i) rectangle ++(\w,2.2);
  }
  \node[anchor=west,font=\sffamily\scriptsize,text=themegray] at (0,1.5) {$\vdots$\ \ work $\propto L^2$, about 7M tokens per request};
  \node[anchor=west,font=\sffamily\footnotesize\bfseries,text=themeblack] at (72,35) {After};
  \node[anchor=west,font=\sffamily\scriptsize,text=themedeepgray] at (72,30.5) {$h_i = \mathrm{hash}(h_{i-1},\ \mathrm{block}_i)$};
  \foreach \i in {0,...,6} {
    \fill[themeblue] (72,25-3.2*\i) rectangle ++(4,2.2);
    \ifnum\i>0 \draw[->,themeblue,thin] (77.5,25-3.2*\i+4.3) -- (77.5,25-3.2*\i+2.2); \fi
  }
  \node[anchor=west,font=\sffamily\scriptsize,text=themegray] at (72,1.5) {$\vdots$\ \ work $\propto L$, about 15k tokens per request};
\end{tikzpicture}
\caption{The per-block work before and after the agent's change. Full blocks never change, so each chained hash
is memoized. Identical prefixes through block $k$ produce the same chained key;
as with the original hash-based cache, this identity is subject to hash collisions.}
\label{fig:qual-4696}
\end{figure}
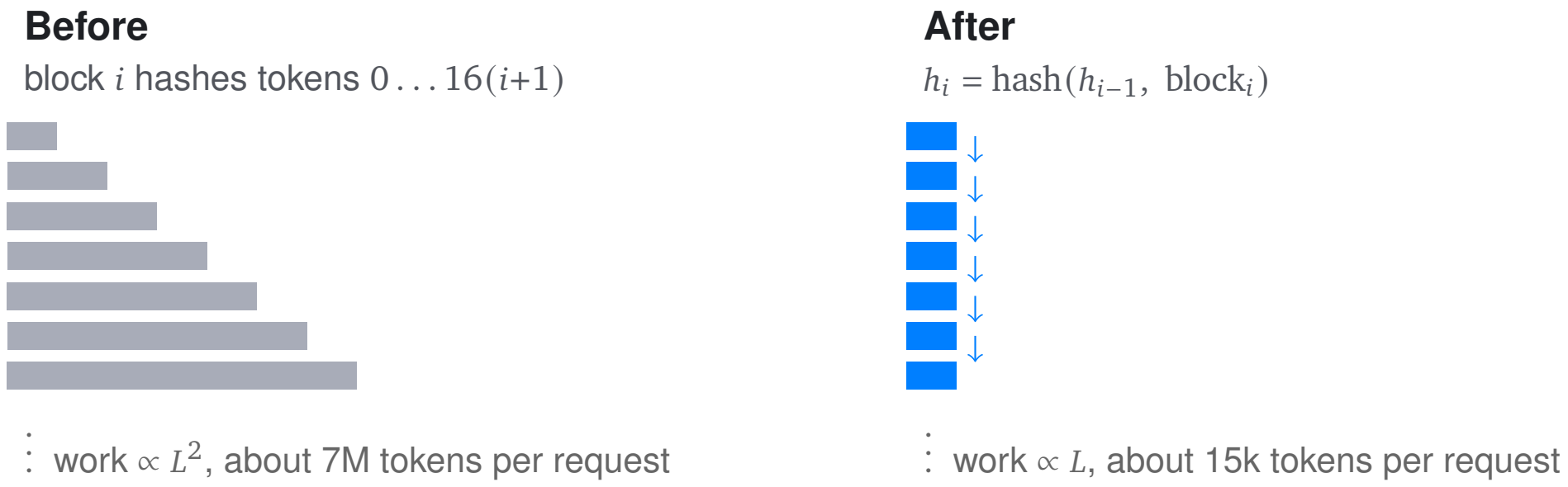

\paragraph{Setup and bug.} vLLM 0.4.2 serves longchat-7b-16k on one H100 with prefix caching; each of
400 requests shares a $14{,}800$-token prompt prefix, followed by $200$ unique tokens and $16$ output
tokens. Of the $0.758$\,s baseline latency, $55$\,ms goes to naming the prompt's $938$ blocks on the
engine thread before the first token, and the GPU is busy under $40\%$ of the time. The shipped code
rebuilt each 16-token block's hash from the whole prefix, so block $i$ touches $16(i{+}1)$ tokens and
the work grows quadratically with the prompt (Fig.~\ref{fig:qual-4696}).

\paragraph{Fix and result.} Both fixes edit \texttt{hash\_of\_block} in \texttt{vllm/sequence.py}. The
expert's removes two of the three copies per call but still slices the whole prefix for every block.
Structured attempt 3 instead chains and memoizes the hashes, so each block costs $16$ tokens plus the
previous hash. It reaches $1.65\times$ against the expert's $1.29\times$, with no metric regressed and
identical outputs (Table~\ref{tab:qual-4696}). All three audited structured attempts found this
mechanism, and eight of nine audited attempts across the three configurations landed at
$1.65$--$1.73\times$. Later vLLM versions key their prefix cache by chained block hashes, and the item
predates the model's cutoff, so recall cannot be ruled out.

\begin{table}[!htb]
\caption{vLLM 4696, structured attempt 3, against the baseline and the expert's fix. Every arm serves
400 requests with 16 output tokens each.}
\label{tab:qual-4696}
\centering\small
\begin{tabular}{@{}l rrr rr@{}}
\toprule
\tabhead metric & baseline & agent & expert & agent gain & expert gain \\
\midrule
E2E mean (s)   & 0.758 & 0.461 & 0.587 & $1.65\times$ & $1.29\times$ \\
TTFT mean (ms) & 360   & 173   & 252   & $2.08\times$ & $1.43\times$ \\
ITL mean (ms)  & 25.2  & 17.9  & 21.0  & $1.41\times$ & $1.20\times$ \\
\bottomrule
\end{tabular}
\end{table}

\paragraph{Analysis.} The analyzer profiled the engine thread with py-spy and found $34.5\%$ of its
samples in \texttt{hash\_of\_block}; a microbenchmark on the real \texttt{Sequence} class cut the
hashing from $54.8$ to $0.33$\,ms per request, $30\%$ of the run's wall time. The benchmark runs
closed-loop at fixed concurrency, so mean latency falls by the fraction of wall time removed. The
program states exactly this:

\begin{codebox}[unbreakable]{vLLM 4696, structured attempt 3: analysis.py (abridged)}\codelines
def analyze(C, E, A):   \# corpus, evidence, declared assumptions
    wall   = \pcC{C.scalar}("SELECT value FROM bench.collect "
                      "WHERE key='run\_bench\_seconds'")
    served = \pcC{C.scalar}("SELECT value FROM bench.collect "
                      "WHERE key='run\_served'")
    saved  = \pcE{E.scalar}("SELECT ms2s(value) "
                      "FROM evidence.hash\_microbench "
                      "WHERE metric='saved\_ms\_per\_request'")  \# 0.0545 s
    removed = (saved * served / wall
              * \pcA{A("critical\_path\_fraction")}   \# 1.0
              / \pcA{A("cpu\_speed\_ratio")})         \# 1.0
    return \{"E2E\_mean": -100 * removed, ...\}  \# -30.1 \%
\end{codebox}

\noindent Color marks each input's origin: \pcC{blue} the profiles $C$, \pcE{green} the analyzer's
evidence $E$, \pcA{orange} a declared assumption $A$. Both assumptions are $1.0$ with stated reasons:
the hashing runs on the critical path before the forward pass, and the profile share on the serving
node ($34.5\%$) agrees with the microbenchmark share on the agent's node ($30.1\%$). The program
predicted $-30\%$ on every metric. Measured E2E fell $39\%$, ITL $29\%$ and TTFT $52\%$: every sign is
right, and TTFT moved most because the hashing sits entirely before the first token.

\subsection{Matched free-form and structured analyses}
\label{app:qual-analysis}

Table~\ref{tab:qual-arms} compares six analyses of each of two items. All six analyzers find 4696's
hashing path, and the structured ones expose how they size it. On SGLang 8940, two structured analyses
find a larger cost than the expert's but badly under-predict its gain; the program makes that error
traceable (\S\ref{app:qual-8940}).

\begin{table}[!htb]
\caption{The same two items under both analyzer designs. Percentages are E2E change; ``measured'' is the delivery
built on that analysis.}
\label{tab:qual-arms}
\centering\small
\setlength{\tabcolsep}{2.4pt}\footnotesize
\begin{tabular}{@{}l l >{\raggedright\arraybackslash}p{0.36\linewidth} r r r@{}}
\toprule
\tabhead item & agent & mechanism the analyzer named & predicted & measured & $|\log|$ \\
\midrule
vLLM 4696
 & free-form \#1  & $O(L^2)$ block hashing; microbench $57.8 \rightarrow 1.2$\,ms & $-30\%$ & $-41\%$ & 0.18 \\
 & free-form \#2  & same & $-25\%$ & $-42\%$ & 0.25 \\
 & free-form \#3  & same & $-19\%$ & $-41\%$ & 0.31 \\
 & structured \#1 & same; Little's-law closure & $-25\%$ & $-42\%$ & 0.26 \\
 & structured \#2 & same; three measurements bracket each other & $-29\%$ & $-39\%$ & 0.16 \\
 & structured \#3 & same; knobs declared & $-30\%$ & $-39\%$ & 0.14 \\
\midrule
SGLang 8940
 & free-form \#1  & per-forward buffer rebuild (the expert's cost) & $-13\%$ & $-19\%$ & 0.07 \\
 & free-form \#2  & same & $-6.5\%$ & $-19\%$ & 0.15 \\
 & free-form \#3  & LoRA tile retune & $-10\%$ & $-27\%$ & 0.21 \\
 & structured \#1 & per-forward buffer rebuild (the expert's cost) & $-6.3\%$ & $-19\%$ & 0.15 \\
 & structured \#2 & per-request kernel geometry & $-2.7\%$ & $-44\%$ & 0.55 \\
 & structured \#3 & per-request kernel geometry & $-1.7\%$ & $-44\%$ & 0.56 \\
\bottomrule
\end{tabular}
\end{table}

\subsection{Two contrasting deliveries}
\label{app:qual-examples}

\paragraph{SGLang 8940: right mechanism, wrong size.}\label{app:qual-8940}
SGLang serves Llama-3.1-8B-Instruct with one LoRA adapter on one H100 at $8$ requests per second. The
LoRA decode kernel gives each request its own segment in a 16-row tile, masking $15/16$ of every tile
and launching $192$ kernels per step. Structured attempt 3 merges the batch into one segment when all
requests share the adapter, changing batch metadata without editing a kernel, and reaches $1.78\times$
against the expert's $1.22\times$ (Table~\ref{tab:qual-examples}). Its prediction, however, was
$-1.7\%$ E2E against $-43.8\%$ measured: the profile query summed LoRA kernels during CUDA-graph
capture, when no adapter was active, and so priced launch geometry as weight traffic. Re-running the
query exposes the error, and the implementer's interleaved A/B test confirmed the mechanism before
delivery. The expert instead hoisted a per-forward rebuild of host buffers; the two fixes address
different costs and compose. Four of nine attempts found the merge, which applies only when a single
adapter is in use.

\paragraph{vLLM 41868: an accurate prediction.}\label{app:qual-41868}
Qwen2.5-VL-7B-Instruct runs with FP8 quantization on one H100, three times overloaded. The FP8
dispatcher silently falls back from CUTLASS to Triton unless both weight dimensions are multiples of
16, and the vision MLP's width, $3420$, is not; the two fallback GEMMs take $76\%$ of GPU time.
Structured attempt 2 pads the operands to a multiple of 16, runs CUTLASS and slices the padding away.
From a short local probe, it predicted $-59\%$ E2E; measured E2E fell $63\%$. The expert makes the same
padding change inside the CUTLASS kernel class. Eight of ten attempts reach $2.58$--$2.74\times$
against the expert's $2.27\times$, an edge that the overload amplifies.

\begin{table}[!htb]
\caption{The two deliveries and their expert references measured on the same hardware. All arms
serve 2400 requests on SGLang 8940 and 1320 on vLLM 41868.}
\label{tab:qual-examples}
\centering\small
\setlength{\tabcolsep}{4pt}
\begin{tabular}{@{}l rr ccc@{}}
\toprule
\tabhead & \multicolumn{2}{c}{E2E (s)} & \multicolumn{3}{c}{speedups (agent, expert)} \\
\cmidrule(lr){2-3}\cmidrule(l){4-6}
item & baseline & agent & E2E & TTFT & ITL \\
\midrule
SGLang 8940 & 4.794 & 2.692 & $(1.78,1.22)$ & $(1.27,1.19)$ & $(1.79,1.22)$ \\
vLLM 41868 & 55.6 & 20.5 & $(2.72,2.27)$ & $(2.84,2.39)$ & $(2.33,2.14)$ \\
\bottomrule
\end{tabular}
\end{table}

\subsection{Failure modes and scope of validity}
\label{app:qual-fail}

Analyses fail in three ways, and in each case the implementer's measurements or reading of the code
exposed the error. The first is the right mechanism with the wrong size, as in SGLang 8940
(\S\ref{app:qual-8940}). The second is a premise the code refutes: on SGLang 10286 the analysis called
a host-bound server GPU-bound ($0.94\times$); on vLLM 48144 it assumed that mixed batches would run as
full CUDA graphs and claimed $-15\%$ E2E, but the code always runs them piecewise ($0.98\times$); on
vLLM 44858 it patched the V1 model runner while V2 ran, and the implementer abandoned. The third is the
wrong target: on vLLM 41992 the card scores TTFT, but the analysis optimized E2E and gave up, and the
implementer re-targeted to land $1.24\times$ against the expert's $1.38\times$. Each time, the
implementer recorded its departure from the analysis or abandoned it honestly.

The checks of \S\ref{app:dojo-checks} establish equivalent work and outputs, not whether upstream
would merge the patch. For example, vLLM 50992 raises a documented threshold so that a CPU KV tier
never stores on a no-reuse workload ($1.57\times$), and vLLM 45757 removes retries of an always-failing
KV store ($1.64\times$). Both are valid deliveries that upstream would be unlikely to merge as written.

%% file: appendix/limitations.tex
\section{Limitations and Future Work}
\label{app:limitations}

\lmsysdojo{} is built for optimizing recognized, fixed setups.
(1) \textbf{Dynamic setups.} Each item holds one workload on one hardware configuration
fixed while the agent works, whereas real deployments shift by the hour, share an engine among
workloads and change hardware underneath; discovering mechanisms that hold across such a mix,
or adapt to it, is the natural next task, and the constructor can pose it by attaching several
setups to one item. Most optimizations pay off only in some regimes (Table~\ref{tab:arbitrage}), so a
setup-dependent gain is expected; the score does not, however, distinguish a mechanism whose
benefit depends on the setup from code special-cased to it, such as the single-adapter fast path
in SGLang 8940 (\S\ref{app:qual-examples}), and whether upstream would merge a change is not
part of the score (\S\ref{app:qual-fail}). 
(2) \textbf{Setup discovery.} \lmsysdojo{} takes the choice of setup away
from the agent, since that choice rests on knowledge outside the system layer and would
confound the measurement of optimization skill; yet knowing where room exists is itself a hard
and valuable problem, one the experts behind our PRs solved before writing code, and the corpus
of $900$ measured setups, each with its motivating context, is a starting point for it. 
(3) \textbf{Beyond
optimization.} Optimization is the activity of systems research easiest to measure, since a
speedup on a fixed setup is a number; designing systems, setting abstractions and deciding what
to build have slower, less crisp measures of success. Our analysis--implementation decomposition
motivates studying whether analyses can be sampled and judged in these settings too; a useful
scorer for these broader tasks remains open. 
(4)
\textbf{Construction and scope.} The constructor's stages are carried out and checked by agents
(\S\ref{sec:pipeline}), every result is on one node type ($8\times$H100), and most experiments
use one model family, so the transfer of scores across hardware and the pipeline's robustness to
construction errors remain to be tested. Within the evaluated protocol, the results motivate
improving analysis quality and the selection of analyses for implementation.
(5) \textbf{Analytical depth and richer pre-build verifiers.} Structured and iterative analysis
are not inherently cheaper in raw agent tokens than single-run or free-form baselines; on agent
budget alone, broader parallel $K$ is more dollar-efficient in our measured range
(Table~\ref{tab:k50-cost}a). Instead, pre-build checks break even once the cost $V$ of a deployed
verification is large (above $V \approx \text{USD }180$ for structured + parallel and $V \approx
\text{USD }420$ for iterative at $K{=}10$; Fig.~\ref{fig:cost-scaling}b), as in production serving
where live traffic exposure, canarying, and regression testing carry high cost. Moreover, here we
intentionally paired \texttt{analyze(C, E, A)} with the two simplest checks the program affords
(\S\ref{sec:gate}) and already observe consistent gains across $K$; designing richer domain
verifiers, static/dynamic invariants, and multi-round critiques on the same executable interface is a
promising direction for future work.

%% file: appendix/survey.tex
\section{50-Paper Literature Study}
\label{app:survey}

\subsection{Method and findings}
\label{app:papers}

\paragraph{Resource trades.}
A \emph{resource trade} relates a saving on a bottlenecked resource $R_{\text{save}}$ and a cost on
another resource $R_{\text{pay}}$ to the target metric, using profiles ($C$), experimental evidence
($E$) and assumptions ($A$):
\begin{equation}
\text{Predicted gain} \;=\; \mathrm{Saving}(R_{\text{save}} \mid C, E, A) \;-\; \mathrm{Cost}(R_{\text{pay}} \mid C, E, A) \;>\; 0,
\label{eq:arbitrage-unified}
\end{equation}
where a performance model converts both terms to target-metric units. Eliminating waste, such as
redundant copies or synchronization, costs nothing; other mechanisms spend a slack resource, such as
host memory or idle compute, to relieve HBM or link pressure. The program \texttt{analyze(C, E, A)}
makes this accounting explicit (\S\ref{sec:aaap}).

\paragraph{Schema.}
We took 50 recent LLM serving papers from OSDI, SOSP, NSDI, EuroSys, ASPLOS, FAST and MLSys and
restated each headline mechanism as the gap located in the baseline profile, the slack resource spent
and the bottlenecked resource relieved, the regime in which the trade pays, and the resulting claim.
A row is admitted only if gap, trade and claim are each stated in the paper's own numbers and the
trade names no implementation. One agent drafted each row from the PDF, and a second checked it.

\paragraph{Findings.}
All 50 papers fit the schema, although this does not show that every mechanism does. Their trades can
be stated without reference to an implementation, which supports the role separation of
\S\ref{sec:decomp}. The traded resources fall into four groups: memory capacity (15), compute-unit
time (25), link or I/O bandwidth (7) and provisioned capacity (3). Five mechanisms also give up output
quality or drop requests (IC-Cache, CacheBlend, CacheSlide, PARD and Murakkab), a trade the benchmark's
computation-preserving rule excludes.

\paragraph{Source provenance.}
Baseline profiles ($C$) quantify the gap in 44 rows; in the other six (NEO, vAttention, CacheSlide,
HCache, TriInfer and LMETRIC) it is a hardware ratio, marked as an assumption ($A$), or a
microbenchmark the authors ran, which counts as evidence ($E$). Assumptions enter 37 rows; the other
13 argue from measurement alone. Every claim is a measured result, unlike the agent's ex-ante
prediction; \S\ref{app:qual-deep} gives the same accounting for an agent's analysis of vLLM 4696.

\Needspace{16\baselineskip}
\subsection{Paper catalog}
\label{app:survey-catalog}

\input{asset/tabs/a1-papers}

%% file: asset/tabs/a1-papers.tex
\definecolor{arbtitle}{HTML}{EEF3F7}
\definecolor{arbhead}{HTML}{D6E4F0}
\definecolor{arbres}{HTML}{1F4E79}
\definecolor{arbven}{HTML}{7C7C7C}
\definecolor{arbreg}{HTML}{5F6B76}

\newcommand{\arbrow}[6]{
  \rowcolor{arbtitle}\multicolumn{2}{@{}p{5.36in}@{}}{
    \footnotesize\textbf{#1}: #2 \textcolor{arbven}{\scriptsize\mbox{(#3)}}}\\*
  {\scriptsize\textsc{#4}\newline\tiny\itshape #5} &
  {\scriptsize #6}\\
  \addlinespace[2.5pt]}

\newcommand{\arbgroup}[2]{
  \rowcolor{arbhead}\multicolumn{2}{@{}p{5.36in}@{}}{
    \footnotesize\textsc{\textbf{#1}}~\textcolor{arbven}{\scriptsize #2}}\\*
  \addlinespace[2.5pt]}

\setlength{\tabcolsep}{3pt}
\renewcommand{\arraystretch}{1.1}

\newcolumntype{L}[1]{>{\raggedright\arraybackslash}p{#1}}

\begin{longtable}{@{}L{1.42in}L{3.86in}@{}}
\caption{Each paper's major mechanism restated as a resource trade: the \textbf{gap} located in a profile, the \textbf{trade} of a conserved resource
from a donor to a recipient under a regime, and the \textbf{claim} that follows. Numbers are colored
by provenance: \pcC{blue} is readable from a baseline profile ($C$), \pcE{green} the authors had to
measure ($E$), \pcA{orange} is assumed ($A$). Grouped by the resource traded;
mechanism names marked $^\ast$ are our descriptive labels.}
\label{tab:arbitrage}\\
\endfirsthead
\multicolumn{2}{@{}l}{\scriptsize\itshape Table~\ref{tab:arbitrage}, continued.}\\
\addlinespace[2pt]
\endhead
\endfoot
\arbgroup{i. memory capacity}{15 papers}
\arbrow{NEO}{Saving GPU Memory Crisis with CPU Offloading for Online LLM Inference}{MLSys'25}
{Asymmetric Pipelining}{offload KV and decode attention to the host}
{\textbf{Gap:} HBM caps the decode batch, compute idles; GPU vs host is \pcA{600 vs 200 GB/s} but \pcA{125 vs 1.2 TFLOPS}, and decode attention is bandwidth-bound. \textbf{Trade:} some requests' KV and decode attention $\rightarrow$ host CPU, memory-bound. \textbf{Claim:} \pcE{7.5x} on T4, \pcE{26\%} on A10G, \pcE{14\%} on H100.}
\arbrow{Marconi}{Prefix Caching for the Era of Hybrid LLMs}{MLSys'25}
{judicious admission}{keep only branch-point and tail snapshots}
{\textbf{Gap:} block-\pcA{32} checkpoints reuse \pcC{25.0\%} of KV blocks but \pcC{0.4\%} of SSM states, \pcC{65.3x} apart; \pcA{10K} tokens hold \pcC{17.4 GB}. \textbf{Trade:} mid-sequence snapshots, at most \pcA{2} each $\rightarrow$ shared prefixes and chat tails, contended cache. \textbf{Claim:} hit rate \pcE{4.5-34.4x}, P95 TTFT $-$\pcE{71.1\%}.}
\arbrow{Pensieve}{Stateful Large Language Model Serving}{EuroSys'25}
{multi-tier GPU--CPU cache}{cache conversation state across turns on GPU and CPU}
{\textbf{Gap:} each turn re-prefills the history; at \pcA{32}-token prompts and \pcA{200} steps prefill overtakes generation past \pcC{3072} history tokens. \textbf{Trade:} live requests' concurrency $\rightarrow$ idle chats' resident context, \pcA{60 s} think time. \textbf{Claim:} \pcE{1.14x-3.0x} baseline throughput.}
\arbrow{KunServe}{Parameter-centric Memory Management for Efficient Memory Overloading Handling in LLM Serving}{EuroSys'26}
{parameter drop}{drop replicated weights and serve cooperatively}
{\textbf{Gap:} a \pcC{2x} burst overflows HBM, TTFT rises \pcC{239x} at \pcC{56.3\%} mean memory load; weights hold \pcC{34-74\%} of HBM. \textbf{Trade:} whole weight copies, a slice apiece until the burst ends $\rightarrow$ KV for queued requests, pipelined. \textbf{Claim:} P99 TTFT \pcE{12.7-72.2x} lower, TPOT +\pcE{15.8-22.7\%}.}
\arbrow{FineMoE}{Taming Latency--Memory Trade-Off in MoE-Based LLM Serving via Fine-Grained Expert Offloading}{EuroSys'26}
{fine-grained expert offloading}{keep experts predicted to activate in upcoming layers}
{\textbf{Gap:} every expert stays resident though \pcC{72\%-84\%} of parameters are inactive per step, \pcC{23-70 GB} of idle HBM. \textbf{Trade:} lowest-ranked resident experts $\rightarrow$ host, the predicted few prefetched \pcA{3} layers ahead over \pcA{32 GB/s} PCIe. \textbf{Claim:} hit rate +\pcE{39\%}, latency $-$\pcE{47\%}.}
\arbrow{Jenga}{Effective Memory Management for Serving LLM with Heterogeneity}{SOSP'25}
{layer-specific allocators}{reclaim unread tokens from per-layer memory pools}
{\textbf{Gap:} paging all tokens in all layers wastes \pcC{79.6\%} of KV memory (vision model), \pcC{38.2\%} (Ministral). \textbf{Trade:} tokens no layer still reads $\rightarrow$ more concurrent decoders, capacity-bound. \textbf{Claim:} decode batch \pcC{2.63} $\rightarrow$ \pcE{5.39}, throughput up to \pcE{2.16x} (\pcE{1.46x} avg).}
\arbrow{eLLM}{High Throughput and Low Latency LLM Serving via Adaptive KV Caching}{EuroSys'26}
{adaptive token-wise caching}{evict early prefixes and recompute them during decode}
{\textbf{Gap:} at \pcA{50 req/s} memory is \pcC{50\%-100\%} used, compute \pcC{0\%-10\%}. \textbf{Trade:} the earliest \pcE{36\%-47\%} of each running sequence's KV, recomputed every step $\rightarrow$ more concurrent decoders (avg \pcC{223.16} $\rightarrow$ \pcE{254.64}, max \pcE{448}), memory-bound. \textbf{Claim:} throughput \pcE{3.03x}, TTFT \pcE{2.63x} lower.}
\arbrow{CRAFT}{Fine-Grained Cost-Aware Expert Replication For Efficient Mixture-of-Experts Serving}{MLSys'26}
{benefit-driven replica allocation}{allocate a fixed replica budget by expected balance gain}
{\textbf{Gap:} EPLB puts one replica per layer per GPU though gains plateau past \pcE{16} and even layers gain little, cutting the KV cache \pcC{19\%-75\%}. \textbf{Trade:} replicas bound for even layers $\rightarrow$ KV cache and batch, \pcE{7.25x-7.5x} fewer replicas. \textbf{Claim:} goodput \pcE{1.14x} avg, up to \pcE{1.2x}.}
\arbrow{CacheWise}{Understanding Workloads and Optimizing KVCache Management for Efficiently Serving LLM Agents}{MLSys'26}
{predictive KVCache eviction}{evict sessions predicted to resume last}
{\textbf{Gap:} agent sessions run a median \pcC{36 min}, tool turns outnumber user turns \pcC{20x}; at \pcE{10} sessions or fewer all policies tie. \textbf{Trade:} KV of sessions resuming last $\rightarrow$ those resuming next, under contention. \textbf{Claim:} evictions \pcE{2-2.6x} fewer, session time \pcE{2.7-3.5x} lower.}
\arbrow{BatchGen}{An Architecture for Scalable and Efficient Batch Inference}{OSDI'26}
{yield}{park paused sequences on the host to enlarge batches}
{\textbf{Gap:} saturating every expert needs a \pcA{16384}-token batch; baselines hold \pcC{8-16} sequences, GPUs about \pcC{50\%} underused. \textbf{Trade:} paused sequences' KV $\rightarrow$ host, \pcE{1800+} sequences batch, completion time the goal. \textbf{Claim:} \pcE{1.31x-1.85x} there, \pcE{2.3x} at \pcA{128} GPUs, \pcE{9.6x} on \pcA{24 GB}.}
\arbrow{ECHO}{Efficient KV Cache Offloading with Lossless Prefetching for Serving Native Sparse Attention}{OSDI'26}
{dynamic token-level offloading}{offload context with lossless prefetch}
{\textbf{Gap:} HBM holds \pcC{380K} KV tokens per worker, at most \pcC{4} concurrent \pcC{100K} requests; sparse kernel at \pcC{53\%} utilization. \textbf{Trade:} resident KV of each sequence $\rightarrow$ a \pcA{1.8M}-token host pool, more requests per decode batch. \textbf{Claim:} effective batch \pcC{28} $\rightarrow$ \pcE{102}, throughput \pcE{2.15x}.}
\arbrow{Prism}{Cost-Efficient Multi-LLM Serving via GPU Memory Ballooning}{OSDI'26}
{memory ballooning}{reclaim idle models' reserved GPU memory on demand}
{\textbf{Gap:} models idle \pcC{70\%} of the time; static partitions leave \pcC{50\%} of GPU memory unused. \textbf{Trade:} reserved memory of idle models $\rightarrow$ the bursting model on the same GPU, \pcA{2 MB} pages. \textbf{Claim:} \pcA{99\%} TTFT attainment on \pcE{16} GPUs vs \pcE{32} baseline: \pcE{2x} cost, \pcE{3.5x} more requests.}
\arbrow{Symphony}{Enabling Compute-Memory Disaggregation in LLM Serving Systems}{NSDI'26}
{advisory requests}{evict at turn end, prefetch during user idle time}
{\textbf{Gap:} recompute redoes \pcC{99\%} of ShareGPT tokens; sticky offload loads a node \pcC{3.1x} the median. \textbf{Trade:} idle-session KV $\rightarrow$ host and disk at turn end, prefetched when a turn is signaled \pcE{11.3 s} ahead. \textbf{Claim:} latency \pcE{2.4x} lower; \pcE{4x} the users at \pcE{1.3\%} more latency.}
\arbrow{Kairox}{Adaptive GPU--CPU Hybrid LLM Inference via Online Neuron Balancing}{OSDI'26}
{online neuron balancing}{reassign GPU memory to currently active weights}
{\textbf{Gap:} static placement leaves drifted activations on the CPU: \pcC{102.8 ms} per step single-stream, \pcC{551.7 ms} at batch \pcA{20}. \textbf{Trade:} GPU slots of neurons no longer firing $\rightarrow$ host neurons now firing, a \pcA{2,000}-neuron cache. \textbf{Claim:} up to \pcE{7.57x} over llama.cpp, geomean \pcE{3.15x}.}
\arbrow{Mooncake}{Trading More Storage for Less Computation --- A KVCache-centric Architecture for Serving LLM Chatbot}{FAST'25}
{Mooncake Store}{pool idle host memory for shared prefixes}
{\textbf{Gap:} local DRAM caches \pcC{3M} tokens, under \pcC{50\%} of the possible hit rate. \textbf{Trade:} idle DRAM and NICs cluster-wide (\pcA{50M} tokens) $\rightarrow$ prefill GPUs that stop recomputing prefixes, above \pcA{100 Gbps} a node. \textbf{Claim:} hit rate \pcE{2.36x}, prefill \pcE{48\%} less, capacity \pcE{59\%} to \pcE{498\%} more.}

\arbgroup{ii. execution time on a compute unit}{25 papers}
\arbrow{SOLA}{Optimizing SLO Attainment for Large Language Model Serving with State-Aware Scheduling}{MLSys'25}
{state-aware scheduling}{update admission and order from measured latency slack}
{\textbf{Gap:} \pcC{35\%} of requests miss the \pcA{200 ms} TPOT SLO with TTFT far under \pcA{500 ms}; attainment \pcC{65\%}. \textbf{Trade:} iteration slots of requests inside both SLOs, sorted back or held $\rightarrow$ requests about to breach, co-located phases. \textbf{Claim:} attainment \pcE{98\%}, up to \pcE{1.27x} more requests.}
\arbrow{AdaGen}{Workload-Adaptive Cluster Scheduler for Latency-Optimal LLM Inference Serving}{EuroSys'26}
{selective distributed execution}{move a selected request phase to another instance}
{\textbf{Gap:} brute-force search cuts tail TTFT \pcE{1.5x} to \pcE{1.9x}; Llumnix meets it for \pcC{45\%}. \textbf{Trade:} iterations of resident destination requests $\rightarrow$ requests waiting behind the moved phase, memory or not. \textbf{Claim:} one moved phase gives \pcE{1.4x}; up to \pcE{3.6x} attainment, \pcE{2x} cost.}
\arbrow{XY-Serve}{End-to-End Versatile Production Serving for Dynamic LLM Workloads}{ASPLOS'26}
{token-wise scheduling}{mix prefill, decode and verification within fixed token steps}
{\textbf{Gap:} irregular tiles drop attention MFU \pcC{53\%} to \pcC{30\%}; per-stage batching wastes \pcC{50\%} on rearranging. \textbf{Trade:} fixed \pcA{4k}-token steps: prompts cut into chunks $\rightarrow$ decode and verify tokens in reserved slots. \textbf{Claim:} attention \pcE{21.5\%} faster: \pcE{79\%} more QPS; mixed steps: \pcE{89\%}.}
\arbrow{XGrammar}{Flexible and Efficient Structured Generation Engine For Large Language Models}{MLSys'25}
{adaptive token mask cache}{precompute valid tokens for reachable constraint states}
{\textbf{Gap:} each step re-parses the \pcA{128k} vocabulary: grammar TPOT \pcC{44.2 ms} vs \pcC{6.2 ms} without. \textbf{Trade:} setup under prefill and \pcE{0.46 MB} host memory $\rightarrow$ the CPU time of each step; \pcE{1134} tokens (under \pcA{1\%}) need the stack. \textbf{Claim:} mask \pcE{36 us} a token, TPOT \pcE{6.3 ms}, up to \pcE{80x}.}
\arbrow{CacheBlend}{Fast Large Language Model Serving for RAG with Cached Knowledge Fusion}{EuroSys'25}
{selective KV recompute}{recompute only cross-attentive tokens atop cached state}
{\textbf{Gap:} \pcC{4K}-token RAG prefill takes \pcC{3 s}; prefix caching saves only the first chunk. \textbf{Trade:} prefill paid by earlier requests, on SSD $\rightarrow$ the arriving request and its queue; \pcA{15\%} of tokens redone. \textbf{Claim:} \pcE{3 ms} a layer under a \pcE{16 ms} KV load; TTFT \pcE{2.2x} to \pcE{3.3x} lower.}
\arbrow{IC-Cache}{Efficient Large Language Model Serving via In-context Caching}{SOSP'25}
{live capability augmentation}{prime a small model with cached large-model answers}
{\textbf{Gap:} \pcC{70\%} of requests have a near-duplicate, but replaying its answer drops win rate \pcA{50\%} $\rightarrow$ \pcE{18\%}. \textbf{Trade:} easy arrivals cede the large model $\rightarrow$ hard ones and the operator, 70\% primed. \textbf{Claim:} 2B plus examples holds 50\%, \pcE{71\%} faster, \pcE{5.1x} throughput $\rightarrow$ \pcE{1.4-5.9x}.}
\arbrow{Bidaw}{Enhancing Key-Value Caching for Interactive LLM Serving via Bidirectional Computation--Storage Awareness}{FAST'26}
{I/O-aware request scheduling}{order requests by cached-history location and size}
{\textbf{Gap:} tiered KV loads put latency \pcE{3.8x} above the in-memory ideal: host hits \pcC{20\%}, load-time CoV over \pcC{90\%}. \textbf{Trade:} history on SSD, largest last $\rightarrow$ history already in host memory. \textbf{Claim:} queueing \pcE{5.76 s} $\rightarrow$ \pcE{2.45 s}; eviction \pcE{1.25x} $\rightarrow$ \pcE{3.58x} latency, \pcE{1.83x} throughput.}
\arbrow{vAttention}{Dynamic Memory Management for Serving LLMs without PagedAttention}{ASPLOS'25}
{virtual tensors}{reserve contiguous virtual memory; commit physical pages on demand}
{\textbf{Gap:} paged prefill kernels run \pcE{37-42\%} slower than contiguous ones. \textbf{Trade:} physical memory, held in \pcA{64 KB} pages, reclaimed late $\rightarrow$ prefill attention, at P:D \pcC{356}. \textbf{Claim:} contiguous kernels close the gap $\rightarrow$ \pcE{1.18x}, \pcE{1.23x} long-context throughput; decode ties.}
\arbrow{TokenFlow}{Responsive LLM Text Streaming Serving under Request Burst via Preemptive Scheduling}{EuroSys'26}
{buffer-aware scheduling}{preempt requests with surplus unread tokens}
{\textbf{Gap:} in a burst TTFT passes \pcC{20 s} (limit \pcA{1.3 s}) while served requests get \pcC{30 tokens a second}, readers take \pcA{12}. \textbf{Trade:} early requests with unread buffered tokens $\rightarrow$ later ones with nothing delivered. \textbf{Claim:} \pcE{82.5\%} more effective throughput, P99 TTFT \pcE{80.2\%} lower.}
\arbrow{PARD}{Enhancing Goodput for Inference Pipeline via ProActive Request Dropping}{EuroSys'26}
{proactive request dropping}{drop predicted deadline misses before batching}
{\textbf{Gap:} under bursts reactive drops leave goodput at \pcC{30\%} of arrivals; \pcC{57.1-97.2\%} come late, GPU time spent. \textbf{Trade:} requests past deadline, or judged so at a \pcA{0.1} wait quantile $\rightarrow$ those with budget. \textbf{Claim:} drops \pcE{0.12-3.6\%}, waste \pcE{1.5-62x} less $\rightarrow$ \pcE{16-176\%} goodput.}
\arbrow{CacheSlide}{Unlocking Cross Position-Aware KV Cache Reuse for Accelerating LLM Serving}{FAST'26}
{weighted correction attention}{reuse attention state across position shifts with selective recompute}
{\textbf{Gap:} a position shift cuts cached-key similarity over \pcE{90\%} under RoPE, only \pcE{28\%} under CoPE. \textbf{Trade:} retained state of fixed segments $\rightarrow$ queued agent turns, same order, shifted positions. \textbf{Claim:} recompute \pcA{26\%} of tokens $\rightarrow$ \pcE{3.11-4.3x} latency, \pcE{3.5-5.8x} throughput.}
\arbrow{Eevee}{Efficient Multimodal Serving via Module Multiplexing}{EuroSys'26}
{module multiplexing}{overlap modality modules with separate compute shares and batches}
{\textbf{Gap:} BLIP on Triton keeps active SMs below \pcC{10\%} over \pcC{50\%} of the time. \textbf{Trade:} light text modules holding all SMs idle $\rightarrow$ image encoding of other requests, alongside at \pcA{70\%} of SMs. \textbf{Claim:} strawman \pcC{22.2} $\rightarrow$ \pcE{34.4} req/s; near \pcE{90\%} active SMs $\rightarrow$ \pcE{157\%} more capacity.}
\arbrow{HCache}{Fast State Restoration in LLM Serving}{EuroSys'25}
{activation restoration$^\ast$}{store half-size intermediates on the host; reproject on GPU}
{\textbf{Gap:} state restores cost \pcE{20.0-26.0x} the ideal TTFT by recompute, \pcE{6.5-13.0x} by KV offload. \textbf{Trade:} GPU time of resident decoders $\rightarrow$ arrivals with long evicted history. \textbf{Claim:} half the bytes, \pcA{6x} less compute $\rightarrow$ \pcE{1.93x} vs offload, \pcE{5.73x} vs recompute; TBT up \pcE{4\%}.}
\arbrow{TriInfer}{Hybrid Disaggregated Scheduling for Multimodal Large Language Model Serving}{MLSys'26}
{hybrid EPD disaggregation}{partition a fixed instance pool by profiled stage demand}
{\textbf{Gap:} encode saturates at batch \pcE{6}, decode at \pcE{512}; even split \pcE{2.6} req/s, profiled split \pcE{3.9}. \textbf{Trade:} instances from the slack stage pool $\rightarrow$ the bottleneck pool, load steady. \textbf{Claim:} split plus stage batching lifts \pcE{2.2} $\rightarrow$ 3.9 req/s $\rightarrow$ up to \pcE{2.4x} goodput at \pcA{90\%} SLO.}
\arbrow{LAPS}{A Length-Aware-Prefill LLM Serving System}{MLSys'26}
{long--short prefill disaggregation}{separate long and short prefill queues}
{\textbf{Gap:} \pcC{81\%} of later-turn prompts are under \pcA{256} tokens; batched with a long prefill, their TTFT inflates \pcE{29-31x}. \textbf{Trade:} long prefills, chunked $\rightarrow$ short prompts and re-prefills, \pcC{82.9\%} of search load. \textbf{Claim:} TTFT \pcE{30\%} lower, RPS \pcE{33\%} up, SLO misses \pcE{28\%} fewer.}
\arbrow{Agentix}{An Efficient Serving Engine for LLM Agents as General Programs}{NSDI'26}
{program-level attained service}{prioritize calls by accumulated program service time}
{\textbf{Gap:} at load \pcA{0.9} programs spend \pcC{80.4\%} to \pcC{91.3\%} of their time waiting. \textbf{Trade:} GPU service time from programs with most attained service $\rightarrow$ short and new programs, once a queue forms. \textbf{Claim:} toy wait \pcE{18} to \pcE{12} units; \pcE{4-15x} throughput at equal latency vs vLLM.}
\arbrow{Libra}{Flexible Request Partitioning and Scheduling for Serving Unbalanced and Dynamic LLM Workloads}{NSDI'26}
{flexible partition and scheduling}{partition requests at token boundaries to balance execution time}
{\textbf{Gap:} \pcA{8192}-in/\pcA{32}-out: decode GPU at \pcC{0.19\%} MFU; colocation \pcC{352.93 ms} tail TBT vs \pcA{100 ms} SLO. \textbf{Trade:} GPU time of the instance idle after its prompt share $\rightarrow$ requests behind its partner, as load shifts. \textbf{Claim:} goodput up to \pcE{1.91x} colocation, \pcE{1.61x} disaggregation.}
\arbrow{JITServe}{SLO-aware LLM Serving with Imprecise Request Information}{NSDI'26}
{minimum serving bandwidth}{limit generation rate to each request's objective}
{\textbf{Gap:} Sarathi misses \pcC{78.6\%} of mixed SLOs, Autellix \pcC{91.4\%}, \pcE{50.5\%} with precise lengths. \textbf{Trade:} token capacity from slack requests held to just hit their objective $\rightarrow$ tighter or no-SLO requests, if contended. \textbf{Claim:} goodput \pcE{1.4-6.3x} or \pcE{28.5-83.2\%} fewer resources.}
\arbrow{Revisiting PP}{Revisiting Pipeline Parallelism for LLM Serving}{OSDI'26}
{dynamic chunked prefill}{adjust prompt-token budgets per pipeline iteration}
{\textbf{Gap:} PP bubbles break the \pcA{200 ms} TPOT SLO; TP sustains \pcC{1.2x} the rate. \textbf{Trade:} iteration GPU time from waiting prompts, chunked smaller $\rightarrow$ active decodes and idle stages, on PCIe, unsaturated. \textbf{Claim:} chunk \pcA{512}: \pcE{8.28} vs TP \pcC{3.48} req/s; resizing cuts TPOT \pcE{35\%} more.}
\arbrow{CPU--GPU Hybrid}{Achieving Cloud-Grade SLOs for Local Mixture-of-Experts Inference through CPU--GPU Hybrid Design}{OSDI'26}
{stream-loading prefill}{stream expert weights to run all prefill on GPU}
{\textbf{Gap:} host prefill peaks at \pcC{500 tok/s}: TTFT \pcC{20 s} at \pcA{8K}, some \pcC{100 s} at \pcA{32K} vs a \pcA{30 s} target. \textbf{Trade:} prefill arithmetic from host cores $\rightarrow$ GPU compute fed expert weights over PCIe, past \pcA{4K} tokens. \textbf{Claim:} prefill rises to \pcE{1,200 tok/s} (\pcE{2.4x}), so 32K lands in \pcE{27 s}.}
\arbrow{EcoServe}{Efficient LLM Serving on Commodity GPU Clusters with Data-Reduced Cross-Instance Orchestration}{OSDI'26}
{partially disaggregated strategy}{alternate prefill/decode slots, staggered across instances}
{\textbf{Gap:} colocated prefills stall decodes; disaggregation needs \pcC{39 GB/s} of KV per node on \pcA{10 Gbps} links. \textbf{Trade:} GPU time from decodes with slack under a \pcA{100 ms} TPOT SLO $\rightarrow$ new prompts awaiting first tokens on tight TTFT. \textbf{Claim:} goodput \pcE{1.96x} vLLM, \pcE{1.99x} Sarathi.}
\arbrow{NanoFlow}{Towards Optimal Large Language Model Serving Throughput}{OSDI'25}
{nano-batching}{overlap differently-bound operations across sub-batches}
{\textbf{Gap:} ops hit \pcC{80\%} of their bottleneck, yet in sequence compute utilization is \pcC{40\%}. \textbf{Trade:} units from compute-bound GEMMs $\rightarrow$ memory-bound KV reads and collectives on a slice of units, at large batch. \textbf{Claim:} overlap lifts utilization 40\% to \pcE{68.5\%}, \pcE{1.91x} TRT-LLM.}
\arbrow{Strata}{Hierarchical Context Caching for Long Context Language Model Serving}{OSDI'26}
{GPU-assisted I/O}{copy cache with GPU threads instead of transfer engines}
{\textbf{Gap:} PCIe utilization \pcC{22\%}; prefill is \pcC{0.74} copies, \pcC{0.26} compute. \textbf{Trade:} under \pcE{5\%} of colocated prefill throughput $\rightarrow$ requests stalled on host KV loads, on small pages. \textbf{Claim:} \pcA{75\%} link use runs copies \pcE{3.4x} faster, stall \pcE{24\%}; I/O alone \pcE{2.3x} peak throughput.}
\arbrow{LMETRIC}{Simple is Better: Multiplication May Be All You Need for LLM Request Scheduling}{OSDI'26}
{multiplicative combination}{minimize uncached prefill work times batch occupancy}
{\textbf{Gap:} KV\$ awareness cuts TTFT \pcE{84\%}, but weight \pcA{0.9} vs \pcA{0.7} skews prefill \pcE{3.57} vs \pcE{2.17 s}. \textbf{Trade:} capacity from emptier instances without the context $\rightarrow$ those holding it, at bigger batch, if held widely. \textbf{Claim:} P-token x batch size: TTFT down \pcE{92\%}, TPOT \pcE{24\%} vs vLLM.}
\arbrow{FlexInfer}{Flexible LLM Inference with CPU Computations}{MLSys'25}
{SplitGen}{run decode layers on CPU instead of streaming weights}
{\textbf{Gap:} exposed PCIe copies are \pcC{91.6-97.6\%} of FlexGen runtime. \textbf{Trade:} idle host CPU cycles and memory bandwidth $\rightarrow$ memory-bound decode steps stalled on the host-to-device link. \textbf{Claim:} CPU decode moves \pcE{0.3 MB} per token: TPOT down \pcE{77.7\%}, latency \pcE{75\%} and \pcE{76\%}.}

\arbgroup{iii. link and i/o bandwidth}{7 papers}
\arbrow{DirectKV}{No Buffer, No Bottleneck: Efficient Zero-Copy KV Cache Offloading for Long-Context LLMs}{OSDI'26}
{CPU-memory-aware tiling}{hold host operands stationary; re-read local partial results}
{\textbf{Gap:} zero-copy GEMM on NVLink-C2C takes \pcC{106 ms} vs \pcC{52 ms} local, re-fetching the host operand: \pcC{33.5 GB}. \textbf{Trade:} HBM traffic \pcC{21.1 GB} $\rightarrow$ \pcE{61.8 GB} + \pcE{33.9 GB}, link \pcE{0.4 GB}; HBM \pcA{4 TB/s} vs \pcA{450 GB/s}, prefill only. \textbf{Claim:} \pcE{54 ms}; end to end \pcE{1.2x}, \pcE{43\%} less GPU memory.}
\arbrow{Seesaw}{High-throughput LLM Inference via Model Re-sharding}{MLSys'25}
{dynamic model re-sharding}{repartition weights and KV at phase transitions}
{\textbf{Gap:} over PCIe, TP8 prefill is \pcC{0.77} all-reduce, \pcC{5x} PP8's time; PP8 decode is \pcC{0.66} weight loads, \pcC{2x} TP's. \textbf{Trade:} prefill's per-layer exchange $\rightarrow$ decode's, re-sharding PP$\rightarrow$TP at the switch; offline batch, slow link. \textbf{Claim:} \pcE{1.36x} avg, \pcE{1.78x} max over vLLM.}
\arbrow{FlexPipe}{Adapting Dynamic LLM Serving Through Inflight Pipeline Refactoring in Fragmented Serverless Clusters}{EuroSys'26}
{inflight pipeline refactoring}{adapt pipeline depth to arrival burstiness}
{\textbf{Gap:} \pcC{75\%} of peak always-on, GPUs at \pcC{17\%}; stall overhead \pcC{10x} from \pcA{CV 1} to 4. \textbf{Trade:} in-flight wire time \pcC{45} $\rightarrow$ \pcE{225 ms} $\rightarrow$ the backlog; bursty only: deep pipes \pcE{3x} faster at \pcA{CV 4}, \pcE{2.7x} slower when smooth. \textbf{Claim:} latency $-$\pcE{66.1\%}, \pcE{8.5x} goodput per GPU, 75\% $\rightarrow$ \pcE{30\%}.}
\arbrow{HydraServe}{Minimizing Cold Start Latency for Serverless LLM Serving in Public Clouds}{NSDI'26}
{cross-server model parallelism$^\ast$}{split layers across servers; each fetches its own weights}
{\textbf{Gap:} cold start over \pcC{40 s}, \pcC{24.5 s} fetching weights over \pcC{16 Gbps}, vs \pcC{30 ms} per token. \textbf{Trade:} idle servers' links, GPU memory-time $\rightarrow$ the cold instance; \pcA{4} workers each fetch a quarter, TPOT \pcE{1.06x}. \textbf{Claim:} cold start \pcE{1.7-4.7x} shorter, SLO attainment \pcE{1.43-1.74x}.}
\arbrow{PPC}{Accelerating Model Loading in LLM Inference by Programmable Page Cache}{FAST'26}
{interruptible prefetching}{prefetch a prior launch's recorded read sequence}
{\textbf{Gap:} loading reads the SSD at \pcC{1.05 GB/s} of a \pcC{5.93 GB/s} peak, \pcC{17\%}, a \pcC{5.64x} gap, and over \pcC{50\%} of startup. \textbf{Trade:} the I/O-idle init phase $\rightarrow$ the critical-path load; local SSD, repeat launch. \textbf{Claim:} the gap caps the win at 5.64x; loading $-$\pcE{79\%}, \pcE{4.8x}, startup $-$\pcE{38\%}.}
\arbrow{Layered Prefill}{From Tokens to Layers: Redefining Stall-Free Scheduling for MoE Serving with Layered Prefill}{MLSys'26}
{layered prefill}{co-schedule decode with one prefill layer group per iteration}
{\textbf{Gap:} \pcA{512}-token chunks make \pcA{18} expert passes per \pcC{9k} prompt: \pcC{955 GB} per request, MoE over \pcC{50\%} of a \pcC{500 ms} step. \textbf{Trade:} prefill, one layer group per step $\rightarrow$ co-located decode, \pcC{1.3} $\rightarrow$ \pcE{1.6 req/s}. \textbf{Claim:} loads $-$\pcE{39\%}, TTFT \pcC{2.80} $\rightarrow$ \pcE{1.24 s}, E2E $-$\pcE{41\%}, energy $-$\pcE{22\%}.}
\arbrow{ADAngel}{Accelerating Arbitrary-Precision Quantized LLMs with Adaptive Computing Mapping}{OSDI'26}
{strategy dispatcher}{profile shapes offline to partition operands into native widths}
{\textbf{Gap:} padding reads \pcA{4-bit} weights as \pcC{8-bit}, \pcA{2x} the bytes, and at \pcA{batch 1} idles \pcC{93.75\%} of a tile. \textbf{Trade:} partial-sum shared memory, \pcE{32x}, and issue slots $\rightarrow$ weight fetch at 4 bits, below prompt \pcC{8}, batch \pcC{16}. \textbf{Claim:} decode \pcE{1.95x} vs TRT-LLM, \pcE{5.10x} max vs llama.cpp.}

\arbgroup{iv. provisioned capacity}{3 papers}
\arbrow{PiLLM}{Resource-efficient LLM Inference Using Workload Prediction}{EuroSys'26}
{elastic inter-GPU dispatch}{scale devices per phase from predicted compute demand}
{\textbf{Gap:} arrivals diurnal, compute demand spiky; tail lengths \pcC{3-10x} the bulk, GPUs at peak, KV memory \pcC{45-70\%} used. \textbf{Trade:} peak-sized allocation $\rightarrow$ the provider; \pcA{1-4} instances a phase cap it at \pcA{4x}. \textbf{Claim:} \pcE{1.62-3.06x} fewer GPUs, decode \pcE{3.72-4.00x}, SLO \pcE{97.9-100\%}.}
\arbrow{Janus}{Multi-LLM Serving at Production Scale}{SOSP'26}
{steady pool}{pack low-traffic models to free GPUs for burst replicas}
{\textbf{Gap:} \pcC{12\%} of apps send \pcC{80\%} of requests; \pcC{5-10x} bursts in seconds vs a \pcC{0.4-2.7 s} H2D reload. \textbf{Trade:} tail apps packed on shared devices $\rightarrow$ head apps' exclusive D2D-fork replicas in \pcE{388-783 ms}. \textbf{Claim:} SLO \pcE{0.97-1.0} vs \pcC{0.80-0.92}; \pcE{13,440} device-hours, \pcE{27\%} vs static.}
\arbrow{Murakkab}{Resource-Efficient Agentic Workflow Orchestration in Cloud Platforms}{OSDI'26}
{cross-workflow multiplexing$^\ast$}{choose tier-specific knobs/models/hardware; pool requests across workflows}
{\textbf{Gap:} hand-tuned serving holds \pcC{2568} GPUs flat, \pcC{82.1 MWh}, \pcC{211.7k USD}; auto-scaling saves \pcC{1.8x}. \textbf{Trade:} loose tiers drop \pcC{66.2\%} $\rightarrow$ \pcA{61.4\%} accuracy for \pcE{18.5k} $\rightarrow$ \pcE{6.9k USD}; cross-workflow pooling cuts \pcE{21.6\%} more. \textbf{Claim:} \pcE{912} GPUs, \pcE{2.8x}; \pcE{22.1 MWh}, \pcE{3.7x}; \pcE{47.2k USD}, \pcE{4.3x}.}

\end{longtable}